\documentclass[12pt]{article}
\usepackage[margin=1in]{geometry}\usepackage[T1]{fontenc}\usepackage{amsmath,amssymb,amsthm,array,booktabs,setspace,graphicx,float}
\usepackage[round,authoryear]{natbib}
\usepackage{xcolor}\usepackage{pgfplots}\pgfplotsset{compat=1.16}\usepgfplotslibrary{groupplots}\usepackage[colorlinks=true,linkcolor=blue,citecolor=blue,urlcolor=blue]{hyperref}
\newtheorem{proposition}{Proposition}\newtheorem{lemma}{Lemma}\newtheorem{corollary}{Corollary}\newtheorem{theorem}{Theorem}
\newcommand{\E}{\mathbb{E}}\newcommand{\CE}{\mathrm{CE}}
\graphicspath{{./}{AI_Bubbles/}}
\title{AI Booms or AI Bubbles:\\ Uncertainty about Who Gains from AI\thanks{Since around 2025, one of the authors (Hirano) has received a growing number of inquiries about whether rising AI stock prices are a boom or a bubble. This paper was written to enable a productive discussion in response to those inquiries. We thank Joseph Stiglitz and Jos\'e Scheinkman for continuous discussions on this topic.}}
\author{Tomohiro Hirano\thanks{University of London, Royal Holloway, and Centre for Macroeconomics, London School of Economics. Email: \mbox{\href{mailto:tomohih@gmail.com}{tomohih@gmail.com}}}\and Keiichi Kishi\thanks{Faculty of Economics, Kansai University. Email: \mbox{\href{mailto:kishi@kansai-u.ac.jp}{kishi@kansai-u.ac.jp}}}}\date{\today}
\begin{document}\maketitle
\begin{abstract}\noindent
Are rising AI stock prices a boom or a bubble? AI is widely regarded as a general-purpose technology, like the steam engine, electricity and information technology, with spreading effects on the entire economy. We construct a dynamic general-equilibrium model of innovation in which it is uncertain who will gain from AI---workers, or capital, in particular the entrepreneurs who create technology---and whether AI replaces or complements labor. We show that, under such uncertainty, the stock price necessarily contains a bubble so long as innovation continues: under certain conditions, the equilibrium is globally unique. As \citet{Greenspan2002} famously remarked, one cannot tell for sure whether there is a bubble until it bursts. Our result implies that, as long as no one can tell whether AI will bring a boom or a bubble, the stock price already contains a bubble. Moreover, the bubble cannot move entirely to other assets: if it did, innovation and economic growth would stop, which would make the emergence of bubbles impossible in the first place. Even an AI boom does not guarantee an economy free of bubbles: if AI replaces labor and capital keeps gaining, land necessarily carries a bubble.
\end{abstract}

\section{Introduction}
An asset price bubble is a situation in which the asset price exceeds its fundamental value, defined as the present value of dividends. Are rising AI stock prices a boom or a bubble? Two issues are central in the debate on AI. The first is who will gain from AI: workers, or capital, in particular the entrepreneurs who create technology, that is, whether AI will raise the labor share (the share of income paid to labor) or the capital share. The second is whether AI replaces or complements labor, that is, whether the elasticity of substitution $\sigma$ between capital and labor is above or below one, on which estimates differ across sectors, periods and methods \citep{KN2014,OR2021,LP2026}. Both concern the future. 

Economists who study advanced AI do not settle who will gain from AI either: \citet{Imas2026} argues that, as AI makes automated goods cheap, spending may shift toward services in which human involvement is valued, yet does not claim that labor's aggregate share must rise and allows that it may fall, depending on how readily consumers substitute AI products for human services; \citet{JI2026} consider scenarios ranging from limited disruption of labor demand to a persistent decline in the labor share. A common view recommends steering AI toward raising workers' productivity \citep{Brynjolfsson2022,AJ2023,AAJ2023,KS2026}, so where the gains go also depends on choices that have yet to be made. 

Taken together, these observations suggest that both issues are inherently uncertain: who will gain from AI, and whether AI replaces or complements labor. Our main result is that, under such uncertainty, the stock price necessarily contains a bubble. \citet{Greenspan2002} famously concluded that ``it was very difficult to definitively identify a bubble until after the fact---that is, when its bursting confirmed its existence.'' Our result implies that, as long as one cannot tell whether rising stock prices are a boom or a bubble, they already contain a bubble.

AI is widely regarded as a general-purpose technology, like the steam engine, electricity and information technology \citep{BT1995,JR2005,EMMR2024}, with spreading effects on the entire economy. We develop a two-sector general-equilibrium model with a Blanchard--Yaari perpetual-youth structure \citep{Blanchard1985,Yaari1965} and Epstein--Zin recursive preferences \citep{EZ1989,Weil1990}. Workers and potential entrepreneurs earn income throughout their lives. Entrepreneurs use their entrepreneurial ability to create technology capital; it pays dividends and, through spillovers, as in standard endogenous growth models \citep{Romer1990}, raises both the quality of capital and the productivity of labor, capturing the key property of a general-purpose technology. Capital services are capital in efficiency units: the technology stock including improvements in its quality. Effective labor is labor in efficiency units: labor input including improvements in labor productivity. An economy initially on a balanced growth path enters an AI regime $A$, in which capital services grow faster than effective labor (Section~\ref{sec:case} presents evidence from the technology industries), and at a random future date it enters $W$ or $C$, which lasts until, at another random date, the AI surge ends and the economy returns to balanced growth. In $W$, accumulated technology raises labor productivity strongly enough that effective labor outgrows capital services; in $C$, capital services keep outgrowing effective labor. Which regime raises the labor share depends on $\sigma$: $W$ if AI replaces labor ($\sigma>1$), $C$ if it complements labor ($\sigma<1$). The two regimes differ only in how strongly accumulated technology raises labor productivity: whether a new technology raises workers' productivity is a central issue for AI, and for technology in general \citep{AR2018,AJ2023,AAJ2023}. The probability per period $\rho$ governs the timing of the resolution of the uncertainty, and $\pi$ is the conditional probability of $W$. Unlike in standard models that converge to a steady state, the economy does not settle down while the surge lasts: income shares keep moving in $A$, $W$ and $C$, so the dynamics of the economy are characterized by unbalanced growth, where capital services and effective labor grow at different rates, and the economy runs along its global transition until the surge ends.

Theorem~\ref{thm:reach} is the main result: as long as it remains uncertain who will gain from AI, today's stock price necessarily contains a bubble in every equilibrium in which innovation continues. Under certain conditions, the equilibrium is globally unique (Proposition~\ref{prop:unique}): no equilibrium without a bubble exists. The theorem holds with even a small chance that AI keeps benefiting workers relatively more, raising the labor share, whatever $\sigma$, whichever way income shares are moving now and, with relative risk aversion $\gamma$ below one, even though the bubble is certain to burst at some future date, when the AI surge ends. The same holds when what is uncertain is whether AI replaces or complements labor, that is, $\sigma$ itself (Corollary~\ref{cor:sigma}): if capital services keep outgrowing effective labor, even a small chance that AI complements labor suffices, and if effective labor outgrows capital services, even a small chance that it replaces labor does. Ruling out the bubble thus requires certainty about both: who will gain from AI, and whether AI replaces or complements labor.

The intuition is that households save out of their labor income as well as the income from their assets. In general equilibrium, aggregate funds (savings) flow into the stock market. Hence, the growth of those funds determines the growth of stock-market capitalization, which, under unbalanced growth, need not equal the growth of dividends, i.e., capital income. When the capital share keeps rising, dividends keep pace with the stock price, and the stock is priced at its fundamental value: an AI boom. By contrast, if the labor share keeps rising, savings grow with labor income, so the stock price, boosted by growing income, grows faster than dividends and inevitably exceeds the present value of dividends, generating a speculative bubble \citep{HT2024}: an AI bubble. It is uncertain which outcome will occur. Under such uncertainty, today's bubble is the discounted expected value of tomorrow's, so a bubble in any future with positive probability, however small, puts a bubble in today's price.

The result is robust in three respects. First, if the AI surge never ends, that is, if the probability $q$ per period that it ends is zero, the rising labor share alone generates the bubble, whatever households' risk aversion. Second, bubble substitution is self-defeating, contrary to the conventional view that another asset can fully replace a bubble (Corollary~\ref{cor:assets}): if other assets absorbed the entire bubble, the stock price would fall, entrepreneurs would eventually lose the incentive to create technology, and innovation and growth would stop; without growth, no bubble could arise in the first place, so part of the bubble must remain in the stock. Third, a safe asset is commonly thought to remove a bubble \citep{Tirole1985}; here it does the opposite: with a safe asset, the bubble is inevitable whatever households' risk aversion, even though the surge is certain to end (Corollary~\ref{cor:assets}).

Even an AI boom, in which the stock is priced at its fundamental value, does not mean that the economy is free of bubbles. If AI replaces labor and the gains keep going to capital, the capital share rises toward one and wealth concentrates among the entrepreneurs who create technology, while the wages of future generations of workers become a vanishing share of output: the path that the economics of artificial general intelligence anticipates \citep{KSuh2024,JI2026}. Along this path, land, a savings vehicle held mainly by wealthy households---in the model, entrepreneurs who have accumulated wealth over long lives---necessarily carries a bubble under certain conditions (Proposition~\ref{prop:land}): the funds generated by AI also flow into land and push its price up faster than its rent. 

\paragraph{Related literature.} The foundations of rational speculative bubble theory are developed in \citet{Samuelson1958}, \citet{Tirole1985}, \citet{ScheinkmanWeiss1986}, \citet{Kocherlakota1992}, \citet{Werner2014} and \citet{GimenezSantos2026}; see \citet{Barlevy2025} for recent developments. For a long time, because the Bubble Impossibility Theorem of \citet{SantosWoodford1997} implies a fundamental difficulty in generating bubbles attached to real assets, the analysis was almost exclusively confined to pure bubbles on assets that pay no dividends, such as fiat money and cryptocurrencies. Only in recent years has it finally become possible not only to analyze bubbles attached to dividend-paying real assets but also to establish a new concept, bubble necessity: under certain conditions, the only possible equilibrium is one that features a bubble, and its emergence is inevitable \citep{HT2024,HT2025,HTLand2025}. This paper belongs to this newly opened line of research on bubbles attached to real assets: the bubble here is attached to the equity of firms that create technology, a dividend-paying asset.\footnote{For a comprehensive survey of pure bubbles on assets that pay no dividends, see \citet{HT2024}.}

\citet{HTLand2025} prove a land overvaluation theorem in economies with aggregate risk, in which unbalanced growth, with different sectors or production factors growing at different rates, plays a key role. There, the direction of unbalanced growth is known, and aggregate risk makes the economy fluctuate around a trend along which land is overvalued; here, the direction itself is uncertain, and this uncertainty already puts a bubble in today's stock price. \citet{AG2008} show that capital deepening combined with differences in factor proportions generates nonbalanced growth along a long transition, but do not study its implications for asset prices. \citet{Sorger2026} shows the inevitable emergence of stock bubbles in deterministic OLG economies. \citet{Olivier2000} shows that, in a deterministic economy, the expectation that stocks paying the identical dividend will have different prices can support a continuum of bubble equilibria attached to individual stocks, whereas we impose the law of one price, as in standard macro-finance models, and the bubble is not one of many equilibria but inevitable. In classic stochastic bubbles, both the emergence and the collapse of the bubble are sunspots unrelated to fundamentals \citep{BlanchardWatson1982}; here, changes in fundamentals generate both: news about who gains from AI, and the end of the surge.

The closest paper is \citet{HKT2026}, from which we take the spreading of a general-purpose technology, unbalanced growth, the necessity of a stock bubble whose collapse is anticipated, and the way the surge ends. We differ in four respects. First, there the economy moves from one regime of unbalanced growth to balanced growth, so the direction of unbalanced growth is known and only the date of the collapse is uncertain. Here the unresolved regime $A$ is followed by either $W$ or $C$: the direction itself is uncertain, and we show that the price that values this undetermined future must already contain a bubble. Second, \citet{HKT2026} do not ask how the distribution of income relates to asset prices. Here, who gains is decisive for asset prices. Third, in their baseline, households live for two periods and have a unit EIS; here, households have lifetime earnings and an EIS above one, and expectations about who will gain also move the current price (Proposition~\ref{prop:price}). Fourth, unlike there, a safe asset makes the bubble inevitable for any risk aversion (Corollary~\ref{cor:assets}).

Learning about profitability can generate high technology valuations without a bubble \citep{PV2006}, and stock prices of innovative firms can rise and then fall as a new technology is adopted, a bubble-like pattern without a bubble \citep{PV2009}. In \citet{Caballero2026}, investors are temporarily optimistic about the return on AI capital; this optimism, not a rational bubble, pushes AI valuations above their rational level and can leave a permanent mark on the real economy. In contrast to both, the stock price here exceeds the present value of dividends even under rational expectations. \citet{KS2019} show that AI changes the distribution of income through innovators' surplus and through factor prices, \citet{KJSCM2026} trace out paths for output, wages and the labor share under alternative scenarios for AI, without modeling asset prices, and \citet{AF2025} study asset-market responses to AI news. Our regimes $W$ and $C$ are analogous to two outcomes of the race between automation and the creation of new tasks in \citet{AR2018}: in $W$, labor-augmenting technology outpaces the growth of capital services; in $C$, it does not. The decisive difference is uncertainty: here it is not known which of the two outcomes will prevail, nor whether AI replaces or complements labor ($\sigma>1$ or $\sigma<1$), and we study what this uncertainty implies for stock prices.

\section{Model}\label{sec:model}
\subsection{Households, earnings and financial markets}
Time is discrete. A household survives to the next period with probability $\omega\in(0,1)$, independently of aggregate risk, and has no bequest motive. Preferences are of the Epstein--Zin form \citep{EZ1989,Weil1990}:
\begin{equation}\label{eq:utility}
 \mathcal U_t=\bigl[(1-\beta\omega)c_t^{\varphi}
       +\beta\omega\,\CE_t(\mathcal U_{t+1})^{\varphi}\bigr]^{1/\varphi},
 \quad \varphi=\frac{\psi-1}{\psi},\quad\beta\omega<1,
\end{equation}
where $\beta$ is the subjective discount factor, $\psi>1$ is the elasticity of intertemporal substitution (EIS), $\gamma>0$ is the coefficient of relative risk aversion, and $\CE_t(X)=(\E_tX^{1-\gamma})^{1/(1-\gamma)}$ is the certainty equivalent conditional on survival, the geometric mean at $\gamma=1$. These preferences separate the willingness to substitute consumption over time from aversion to risk.

Age-specific productivity is $\xi^j$, $0<\xi<1$: a household of age $j$ supplies this fraction of a newborn's efficiency units. A worker earns $\xi^jw_t$. Potential entrepreneurs are identical and have the entrepreneurial ability to start firms that create new technology: each can either work for $\xi^jw_t$ or create $\xi^jaT_t$ units of technology, which it sells at the ex-dividend price $P_t$ and which pay dividends from the following period. Workers remain workers, while potential entrepreneurs choose between employment and innovation in every period.

Each household's earning capacity declines with age, but the economy's total labor in efficiency units stays constant, because new households keep being born. Let $\tilde\omega=\omega\xi$, the probability of surviving times the remaining earning capacity. Newborn masses are $(1-\tilde\omega)N$ for workers and $(1-\tilde\omega)N'$ for potential entrepreneurs. A cohort shrinks by the factor $\omega$ each period, and each survivor's efficiency units fall by the factor $\xi$, so summing over all ages gives $\sum_{j\ge0}(1-\tilde\omega)N\omega^j\xi^j=N$: in the stationary age distribution, workers supply $N$ efficiency units and potential entrepreneurs $N'$. Population shares are $N/(N+N')$ and $N'/(N+N')$. The decline in individual earning capacity creates a life-cycle saving motive: households save while young to finance consumption later, and this saving supports stock prices (Section~\ref{sec:equilibrium}).

Financial markets are complete. Technology equity is the asset in positive net supply, so households' financial wealth adds up to the value of equity. Households can trade contingent claims, in zero net supply, on every regime history, so they can insure against aggregate risk. They can also borrow against future earnings, subject only to the natural borrowing limit: total wealth, financial wealth plus the present value of remaining earnings, must be nonnegative. Actuarially fair annuities insure against mortality risk: the assets and debts of households who die pass to survivors. With these markets, how much aggregate risk a household bears is a matter of choice and does not depend on whether it is a worker or an entrepreneur.

\subsection{Production and spillovers}
Consumption goods are produced competitively from technology capital and labor:
\begin{equation}\label{eq:production}
 Y_t=\left[\alpha(\zeta_tT_t)^{(\sigma-1)/\sigma}
 +(1-\alpha)(\lambda_tM_t)^{(\sigma-1)/\sigma}\right]^{\sigma/(\sigma-1)}.
\end{equation}
Capital services $\zeta_tT_t$ measure capital in efficiency units: the technology stock $T_t$ times capital-augmenting productivity $\zeta_t$, which captures its quality and performance. Effective labor $\lambda_tM_t$ measures labor in efficiency units: labor supply adjusted for age, $M_t$, times labor-augmenting productivity $\lambda_t$. Firms take $\zeta_t$ and $\lambda_t$ as given, so the wage and dividend are private marginal products and $w_tM_t+D_tT_t=Y_t$. The elasticity of substitution is $\sigma>0$, $\sigma\neq1$. With $\sigma>1$, capital and labor are gross substitutes, and AI replaces labor; with $\sigma<1$, they are gross complements, and AI complements labor. We take no stand on which case holds. Capital income $D_tT_t$ is the operating income generated by installed technology; revenue from creating new technology is entrepreneurial earnings.

Let $\eta_t\in[0,1]$ be the fraction of potential entrepreneurs who innovate. Occupational choice is independent of age (Section~\ref{sec:equilibrium}), and
\begin{equation}\label{eq:technology}
 g_t:=\frac{T_{t+1}}{T_t}=1-\delta+N'a\eta_t,
 \qquad M_t=N+N'(1-\eta_t),
\end{equation}
where $\delta\in[0,1)$ is the depreciation rate, so that a fraction $1-\delta$ of existing technology survives. When all potential entrepreneurs innovate, $g_t=G:=1-\delta+N'a$ and $M_t=N$; we assume $N'a>\delta$, so that $G>1$. As in standard endogenous growth models \citep{Romer1990,GH1991,AH1992}, new technology per innovator is proportional to the existing stock, so technology grows at a constant rate while all potential entrepreneurs innovate.

Technology also spreads through the economy: the accumulated stock raises the quality of capital and the productivity of labor. These spillovers act on the level of the technology stock, with elasticities that depend on the current regime $s_t\in\{A,W,C,E\}$:
\begin{equation}\label{eq:spill}
 \zeta_tT_t=\bar\zeta\,T_t^{1+\epsilon_{s_t}},
 \qquad \lambda_t=\bar\lambda\,T_t^{\mu_{s_t}},
 \qquad \epsilon_s,\mu_s\ge0.
\end{equation}
The technology stock is measured relative to its level at AI arrival, $T_0=1$, and $\bar\zeta=\bar\lambda N$, so that capital services and effective labor are equal at arrival when all potential entrepreneurs innovate. The capital spillover $\epsilon_s$ measures how strongly accumulated technology raises the quality of capital, and the labor spillover $\mu_s$ how strongly it raises labor productivity: they are the channels through which a general-purpose technology spreads through the economy. The gap $1+\epsilon_s-\mu_s$ determines relative growth: with employment constant, the log growth rate of capital services exceeds that of effective labor by $(1+\epsilon_s-\mu_s)\log g_t$ within a regime. Unbalanced growth therefore requires growth: if technology stopped growing, $g_t=1$, income shares would stay constant within each regime whatever the spillovers, dividends would keep pace with the economy, and no bubble could arise.

\subsection{AI arrival and the resolution of uncertainty}
Before date 0, the economy is on a balanced growth path, a knife-edge case.\footnote{As Uzawa's growth theorem shows, balanced growth requires a knife-edge restriction on the direction of technical change \citep{Uzawa1961}. In our model, it requires capital services and effective labor to grow at the same rate. Section~\ref{sec:uncertainty} explains why this matters for valuation.} The AI regime $A$ arrives unexpectedly at date 0. In $A$, AI initially benefits capital services more than labor productivity: AI capital, including improvements in its performance, grows faster than effective labor. Eventually the economy learns which of two regimes follows. In $W$, AI's spillovers to labor productivity are stronger for as long as the surge lasts, for example because AI becomes a tool that makes workers more productive, and effective labor outgrows capital services. Labor productivity increases substantially when $W$ arrives: all technology accumulated since AI arrival now raises workers' productivity more. In $C$, these spillovers stay at their level in $A$, for example because innovation keeps improving AI capital itself rather than workers' productivity \citep{AJ2023}; the wage rate $w_t$ still rises, but capital services keep outgrowing effective labor. The letters name technologies, not winners: which of $W$ and $C$ raises the labor share depends on $\sigma$ (Table~\ref{tab:regimes}). Only the labor spillover differs across $A$, $W$ and $C$:
\begin{equation}\label{eq:regime-order}
 \epsilon_A=\epsilon_C=\epsilon_W=\epsilon,
 \qquad \mu_C=\mu_A<1+\epsilon<\mu_W.
\end{equation}
We vary only the labor spillover because what is uncertain is whether AI raises labor productivity \citep{AJ2023,AAJ2023}; holding the capital spillover fixed isolates this channel. The bubble results depend only on the direction of relative growth, not on which spillover produces it (Section~\ref{sec:bubbles}). In each period of $A$, uncertainty is resolved with probability $\rho\in(0,1)$; conditional on resolution, $W$ occurs with probability $\pi\in[0,1]$ and $C$ with probability $1-\pi$:
\[
 \Pr(A\to W)=\rho\pi,\qquad
 \Pr(A\to C)=\rho(1-\pi),\qquad
 \Pr(A\to A)=1-\rho.
\]
News and the regime change arrive together. $W$ and $C$ are persistent and, if $q>0$, not permanent: in each of their periods, the AI surge ends with probability $q\in[0,1)$ (with $q=0$, $W$ and $C$ are absorbing), and the economy enters the balanced growth regime $E$, which is absorbing,
\[
 \Pr(s\to E)=q,\qquad \Pr(s\to s)=1-q,\qquad s\in\{W,C\}.
\]
Let $s^t$ be the regime history through $t$. The probability $\rho$ captures how quickly adoption and organizational change reveal AI's lasting effects on labor productivity, and $\pi$ the probability that these effects are strong.

Write the labor-to-capital income ratio $O_t=w_tM_t/(D_tT_t)$ and the capital share $\kappa_t=D_tT_t/Y_t=1/(1+O_t)$. The CES first-order conditions imply
\begin{equation}\label{eq:income-growth}
 O_t=\frac{1-\alpha}{\alpha}\left(\frac{\lambda_tM_t}{\zeta_tT_t}\right)^{(\sigma-1)/\sigma},\qquad
 \Delta\log O_t=\frac{1-\sigma}{\sigma}
                 \Delta\log\frac{\zeta_tT_t}{\lambda_tM_t}.
\end{equation}
The labor share $1-\kappa_t$ rises exactly when $O_t$ rises, that is, when labor income grows faster than capital income; we say that the labor share keeps rising when labor income outgrows capital income at a positive average rate from some date on until the surge ends; it need not rise at every date, nor forever: if $q>0$, it is anticipated with certainty that the economy will return to balanced growth at some date. With $\sigma>1$, the input whose efficiency units grow faster gains income share, because its relative price falls less than proportionally to the rise in its relative quantity. With $\sigma<1$, the input whose efficiency units grow more slowly gains income share, because its relative price rises more than proportionally to the fall in its relative quantity: it becomes the scarce input. When all potential entrepreneurs innovate, the labor share therefore falls in $A$ and $C$ and rises in $W$ if $\sigma>1$, and rises in $A$ and $C$ and falls in $W$ if $\sigma<1$: in either case, the change in labor spillovers is the source of the future reversal in factor income shares (Table~\ref{tab:regimes}). This is the unbalanced growth that the diffusion of a general-purpose technology generates, and its direction is uncertain. Since capital services are the same in $W$ and $C$ at every date, while effective labor is higher and grows faster in $W$, output is higher and grows faster in $W$ than in $C$ throughout the transition after resolution, for every $\sigma\neq1$. Over time, output growth approaches the growth rate of the input whose income share rises.
\begin{table}[H]\centering\singlespacing
\caption{Who gains from AI in each regime}\label{tab:regimes}
\begin{tabular}{p{.29\linewidth}p{.31\linewidth}p{.31\linewidth}}\toprule
 & $\sigma>1$: AI replaces labor & $\sigma<1$: AI complements labor\\\midrule
$W$: effective labor outgrows capital services, unbalanced growth & Labor share rises: bubble & Capital share rises: fundamental value\\[4pt]
$C$: capital services outgrow effective labor, unbalanced growth & Capital share rises: fundamental value & Labor share rises: bubble\\[4pt]
$E$: the surge ends, the economy returns to balanced growth & Capital share returns to $\bar\kappa$: fundamental value & Capital share returns to $\bar\kappa$: fundamental value\\
\bottomrule\end{tabular}
\end{table}

\subsection{The end of the AI surge}\label{sec:normalization}
No technological surge lasts forever: the spreading effects of a general-purpose technology eventually diminish \citep{HKT2026}. In $E$, AI's spillovers weaken and spread evenly across the entire economy. When $E$ follows $s\in\{W,C\}$,
\begin{equation}\label{eq:end}
 1+\epsilon_E=\mu_E<\min\{1+\epsilon,\mu_s\},\qquad d_s:=\min\{1+\epsilon,\mu_s\}-\mu_E>0,
\end{equation}
so that capital services and effective labor again grow at the same rate, $G^{\mu_E}$, income shares stay constant, and the economy returns to balanced growth. We allow $q$ to be small: nobody knows how long the AI surge will last, and with $q=0.01$ and one period a year, its expected length after resolution is a century. Two features of the end of the surge matter for asset prices.

First, factor shares return to their pre-AI levels: the capital share returns to $\bar\kappa=\alpha$ and stays there. Existing shares keep all capital income: the shares outstanding when the surge ends receive the dividends of $E$.

Second, output falls. This is not an additional assumption: it follows from \eqref{eq:spill} and \eqref{eq:end}. Weakening spillovers lower capital services and effective labor below the levels they had reached: the productivity gains that the spreading of AI had generated partly fade. In economic terms, skills, organizational practices and complementary know-how built around AI become partly obsolete once its spreading effects fade. Let $Y^s_t$ denote output at date $t$ in regime $s$ and $Y^E_t$ output if the surge has ended by $t$. Since $T_t\ge1$ when all potential entrepreneurs innovate, each input in $E$ is below the same input in $s$, and production has constant returns, so
\begin{equation}\label{eq:drop}
 \Theta_t:=\frac{Y^E_t}{Y^s_t}\le T_t^{-d_s}:
\end{equation}
when the surge ends, output falls to a fraction of what it would have been, and this fraction shrinks as the technology stock grows. The longer the surge has lasted, the larger the fall: in the model, the end of the surge is a downturn. Output then grows at the rate $G^{\mu_E}$ from its lower level.

\section{Equilibrium}\label{sec:equilibrium}
\subsection{Optimization and market clearing}
\paragraph{Households.} Each household, a worker or a potential entrepreneur, chooses consumption and a portfolio of equity and contingent claims to maximize utility \eqref{eq:utility}. A potential entrepreneur also chooses, in every period, whether to work or to innovate. Let $\mathcal W^i_t$ be the total wealth of household $i$: financial wealth plus human wealth, the present value of its remaining earnings, wages or innovation revenues, including current earnings. Because markets are complete and earnings can be borrowed against, the budget constraint takes a simple form:
\begin{equation}\label{eq:budget}
 \mathcal W^i_{t+1}=\frac{(\mathcal W^i_t-c^i_t)\widetilde R_{t+1}}{\omega},\qquad \mathcal W^i_t\ge0.
\end{equation}
Here $\widetilde R_{t+1}\ge0$ is the gross return on the household's portfolio, the payoff of a portfolio that costs one unit at equilibrium state prices. Division by $\omega$ adds survivors' annuity income, and $\mathcal W^i_t\ge0$ is the natural borrowing limit. Occupational choice affects only human wealth, and today's choice does not change future earning opportunities. Both incomes are received today, since new technology is sold at its market value $P_t$, so maximizing human wealth means choosing the higher income in each period: because the age profile is common, a potential entrepreneur innovates when $aT_tP_t\ge w_t$, whatever its age.

\paragraph{Market clearing and equilibrium.} At every history four markets clear: consumption goods, so aggregate consumption equals output $Y_t$; labor, so employment equals $M_t=N+N'(1-\eta_t)$; technology equity, so households' equity holdings add up to the stock after new issuance, $T_{t+1}$, at price $P_t$; and contingent claims, in zero net supply. A competitive equilibrium consists of prices, state prices, occupational choices and household plans adapted to the regime history, such that households optimize with finite attained lifetime utility, firms maximize profits, and all markets clear. Initial financial holdings add up to the outstanding equity and satisfy the borrowing limit.

\subsection{Saving, human wealth and stock prices}
Stock prices in this economy are determined by saving: the amount of funds flowing into the stock market determines the aggregate stock value. New technology is created with entrepreneurial ability, so all output of consumption goods is consumed and the number of shares is set by innovation.

Solving the household problem gives the key property of individual behavior: in equilibrium, workers and entrepreneurs differ only in human wealth. Utility \eqref{eq:utility} is homogeneous in consumption, and the budget constraint \eqref{eq:budget} is linear in total wealth with returns common to all households. Every household therefore solves the same problem, scaled by its total wealth. Whatever its age and occupation, it consumes the same fraction $1/(1+u_t)$ of its total wealth and holds the same total-wealth portfolio, where $u_t$, defined below, varies with the regime history. All potential entrepreneurs innovate at every age (Proposition~\ref{prop:unique} below), so an entrepreneur's human wealth is the present value of revenue from new technology and a worker's is that of wages.

Aggregation is then simple. Aggregate total wealth before consumption is financial wealth plus human wealth, $\mathcal W_t=F_t+H_t$. Financial wealth $F_t=(D_t+(1-\delta)P_t)T_t$ is the value of existing equity: current dividends plus the value of the surviving technology. Human wealth $H_t$ is the present value of the remaining earnings of all households alive at $t$, including current earnings. We write ratios to output in lower case, $f_t=F_t/Y_t$ and $h_t=H_t/Y_t$. Because every household consumes the fraction $1/(1+u_t)$ of its total wealth and aggregate consumption equals output, $\mathcal W_t=(1+u_t)Y_t$: $u_tY_t$ is the total wealth carried forward after consumption. Let $\Phi_t=P_tT_{t+1}/Y_t$ denote stock-market capitalization after new issuance relative to output, and put $\iota_t=(1-\delta)/g_t$, the share of next period's technology inherited from the current stock. Aggregate earnings and financial wealth, both relative to output, are
\begin{equation}\label{eq:earnings-payoff}
 e_t=1-\kappa_t+(1-\iota_t)\Phi_t,\qquad f_t=\kappa_t+\iota_t\Phi_t.
\end{equation}
The innovation term $(1-\iota_t)\Phi_t$ is entrepreneurs' revenue from newly created technology. Dividing $\mathcal W_t=F_t+H_t$ by output gives
\begin{equation}\label{eq:age-accounting}
 1+u_t=f_t+h_t,\qquad u_t\ge \Phi_t>0,\qquad
 Z_t=f_t+\tilde\omega h_t=\tilde\omega(1+u_t)+(1-\tilde\omega)f_t.
\end{equation}
Here $Z_t$ is financial wealth $f_t$ plus incumbents' share $\tilde\omega=\omega\xi$ of human wealth, reflecting survival and declining earning capacity; newborns own the rest. Wealth carried forward, $u_tY_t$, has next-period payoff $Z_{t+1}Y_{t+1}$ before annuity income.

Define $\tilde\beta=\beta\omega^{1/\psi}$ and
\[
 \Omega_{t+1}=(1+u_{t+1})^{1/(\psi-1)}Z_{t+1}Y_{t+1}/Y_t,
 \qquad Q_t(v)=\frac{p_t(v)\Omega_{t+1,v}^{1-\gamma}}{\sum_i p_t(i)\Omega_{t+1,i}^{1-\gamma}},
\]
where $p_t(v)$ is the physical probability of next-period state $v$. The variable $\Omega_{t+1}$ combines the payoff on total wealth with next period's wealth--consumption ratio $1+u_{t+1}$, which measures the value of future consumption. The weights $Q_t$ are risk-adjusted probabilities, equal to $p_t$ at $\gamma=1$; $\E_t^Q$ denotes averaging with these weights. With $\gamma<1$, states in which $\Omega_{t+1}$ is low receive less weight than their physical probability, and with $\gamma>1$ more. With full participation (Proposition~\ref{prop:unique}), the capital share and output depend only on the regime history, so household optimality and market clearing reduce to two equations in the two unknowns $u_t$ and $\Phi_t$:
\begin{equation}\label{eq:age-map}
 u_t=\tilde\beta\CE_t(\Omega_{t+1})^{\varphi},\qquad
 \frac{\Phi_t}{u_t}=\E_t^Q\left[\frac{f_{t+1}}{Z_{t+1}}\right].
\end{equation}
The first equation determines how much wealth households carry forward; it is the intertemporal optimality condition for total wealth. Because consumption equals output, $u_t$ is the ratio of wealth carried forward to consumption, the counterpart of the price--consumption ratio in asset-pricing models with recursive preferences \citep{BansalYaron2004}; it is not the national-accounts saving rate. With an EIS above one, the substitution effect dominates: when workers and entrepreneurs expect higher future returns on their total wealth, they save a larger share of it today, so $u_t$ is higher. The second determines how much of that wealth is held in equity: equity's share of wealth carried forward equals its risk-adjusted expected share of next period's payoff, which consists of dividends and the resale value of surviving shares, $f_{t+1}=\kappa_{t+1}+\iota_{t+1}\Phi_{t+1}$. The reason is that every household holds the same total-wealth portfolio, priced by the same stochastic discount factor (SDF): if equity paid a fixed fraction of the total payoff in every state, it would be worth the same fraction of total wealth. Appendix~\ref{app:hh} derives these equations and verifies household optimization and market clearing.

\paragraph{When the surge ends.} In $E$, the capital share and output growth are constant, and \eqref{eq:age-map} has a constant solution $(u_E,\Phi_E)$, which depends only on output growth in $E$. At a history at which the surge ends at $t+1$, shares existing at $t$ pay $f_{t+1}=\bar\kappa+\iota\Phi_E$ relative to output in $E$, and output is the fraction $\Theta_{t+1}$ of what it would have been had the surge continued, by \eqref{eq:drop}. These values enter \eqref{eq:age-map} with probability $q$ at every history of $W$ and $C$. The end of the surge changes output, the dividends of existing shares and the SDF; it does not change the logic of the two equations. Because $\Theta_{t+1}$ shrinks as the surge goes on, the end of the surge becomes a state in which total wealth, and with it $\Omega_{t+1}$, is a smaller and smaller fraction of its value had the surge continued. Its risk-adjusted probability therefore falls toward zero along the surge if $\gamma<1$, stays at $q$ if $\gamma=1$, and rises toward one if $\gamma>1$; this is what determines whether a bubble survives the end of the surge (Section~\ref{sec:uncertainty}).

\paragraph{How stock prices are determined.} Since $\Phi_t=P_tT_{t+1}/Y_t$, the second equation of \eqref{eq:age-map} gives the price of a share:
\begin{equation}\label{eq:price-saving}
 P_t=\frac{u_tY_t\cdot\E_t^Q[f_{t+1}/Z_{t+1}]}{T_{t+1}}.
\end{equation}
The price is the wealth households carry forward, $u_tY_t$, set by the first equation, times the share of it held in equity, set by the second, divided by the number of shares, $T_{t+1}=g_tT_t$, which innovation fixes. Equivalently, by \eqref{eq:earnings-payoff} and \eqref{eq:age-accounting}, $\Phi_t=u_t-(h_t-e_t)$: market capitalization is the wealth carried forward minus the value of households' remaining future earnings. Both $u_t$ and equity's share depend on next period's prices, so today's and future stock prices are determined jointly; the next subsection gives conditions under which this system has a unique solution. This differs from the partial-equilibrium view, in which dividends and the discount rate are given and the stock price is the present value of dividends. In general equilibrium, dividends, the SDF and stock prices are all determined simultaneously, reflecting every possible future of the economy, including both $W$ and $C$.

\subsection{Existence and uniqueness}
The bubble of Section~\ref{sec:bubbles} arises in every equilibrium in which innovation keeps technology growing. We obtain the following proposition.

\begin{proposition}[A unique equilibrium with lifetime earnings]\label{prop:unique}
Let $\sigma\neq1$, $\psi>1$ and $0<\gamma\le1$, with $\gamma<1$ if $q>0$. Suppose the parameter values satisfy three conditions (Appendix~\ref{app:equilibrium}): one bounds household wealth relative to output in $W$, $C$ and $E$ \eqref{eq:cond-wealth}; one keeps stock valuations high enough that innovating pays more than working \eqref{eq:cond-entry}; and one makes the equilibrium maps contractions, both before uncertainty is resolved and before the surge ends \eqref{eq:cond-contraction}. Then an equilibrium in which all potential entrepreneurs innovate at every age and history exists, and:
\begin{enumerate}
\item[(i)] if $\delta=0$, every equilibrium has all potential entrepreneurs innovating at every age and history, so that $g_t=G>1$ and $M_t=N$, and the equilibrium is globally unique: prices and aggregate allocations are uniquely determined at every history of the regime process;
\item[(ii)] if $\delta>0$, the equilibrium is unique among equilibria in which all potential entrepreneurs innovate;
\item[(iii)] in this equilibrium, equity value relative to output, $\Phi_t$, and wealth carried forward relative to output, $u_t$, are bounded away from zero, and bounded above in $W$, $C$ and $E$. In $A$, if $\pi>0$, they are bounded below by a function of the technology stock that grows without bound, because so does the gain in labor productivity that the arrival of $W$ would bring.
\end{enumerate}
Examples in which the three conditions hold, with strict inequalities that survive small parameter perturbations, include an explicit parameterization with no depreciation ($\delta=0$), EIS above one, $\xi=0.95$ and the spillover ordering \eqref{eq:regime-order}, for each $\gamma\in(0,1)$, every $\sigma\ge1/2$ with $\sigma\neq1$, $0<\rho<1$, $\pi\in[0,1]$ and every $q$ in an interval $[0,\bar q_\gamma]$ with $\bar q_\gamma>0$, and for $\gamma=1$ with $q=0$; in these examples the equilibrium is globally unique.
\end{proposition}

\section{Bubbles and stock prices}\label{sec:bubbles}
\subsection{AI booms and AI bubbles}
Let $m_{t+1}$ be the equilibrium SDF that prices asset payoffs. A share is a claim to one unit of depreciating technology, which pays the dividend $D_t$ and sells at the ex-dividend price $P_t$. A share bought at $t$ pays $D_{t+1}$ and leaves $1-\delta$ units, worth $(1-\delta)P_{t+1}$, so household optimization (Appendix~\ref{app:hh}) implies the no-arbitrage condition
\begin{equation}\label{eq:no-arbitrage}
 P_t=\E_t[m_{t+1}(D_{t+1}+(1-\delta)P_{t+1})].
\end{equation}
Iterating it forward $K$ times gives
\[
\begin{aligned}
 P_t={}&\E_t\sum_{k=1}^K(1-\delta)^{k-1}\Big(\prod_{i=1}^k m_{t+i}\Big)D_{t+k}\\
 &+(1-\delta)^K\E_t\Big[\Big(\prod_{i=1}^K m_{t+i}\Big)P_{t+K}\Big].
\end{aligned}
\]
All terms are nonnegative, so as $K\to\infty$ the sum increases to a finite limit, the fundamental value $V_t$, and the last term converges to the bubble $B_t$:
\begin{equation}\label{eq:fundamental}
 V_t=\E_t\sum_{k\ge1}(1-\delta)^{k-1}\left(\prod_{i=1}^k m_{t+i}\right)D_{t+k},
 \qquad B_t=P_t-V_t\ge0.
\end{equation}
The stock is fundamental if $B_t=0$ and contains a bubble if $B_t>0$. By \eqref{eq:no-arbitrage}, $B_t=\E_t[m_{t+1}(1-\delta)B_{t+1}]$.

\begin{proposition}[AI booms and AI bubbles]\label{prop:foresight}
Suppose the conditions of Proposition~\ref{prop:unique} hold and it is known at AI arrival which regime follows $A$ ($\pi\in\{0,1\}$); only the date of resolution and the date at which the surge ends are random.
\begin{enumerate}
\item[(i)] AI boom: if the capital share is known to keep rising from some date on until the surge ends ($C$ if $\sigma>1$, $W$ if $\sigma<1$), the stock price equals its fundamental value at every date.
\item[(ii)] AI bubble: if the labor share is known to keep rising from some date on until the surge ends ($W$ if $\sigma>1$, $C$ if $\sigma<1$), the stock carries a bubble at every date from AI arrival until the surge ends, before and after that date, although the surge ends with probability one if $q>0$.
\end{enumerate}
In either case the stock is priced at fundamental value once the surge has ended.
\end{proposition}

The intuition is the one given in the introduction: saving flowing into the stock market determines the stock price, and as long as the labor share keeps rising, the price grows faster than dividends. Appendix~\ref{app:bubble} gives the formal criterion and the conditions.

\subsection{Uncertainty about who gains from AI}\label{sec:uncertainty}

\begin{theorem}[Uncertainty about who gains from AI makes a bubble inevitable]\label{thm:reach}
Let $\sigma\neq1$, and suppose condition \eqref{eq:cond-wealth}, which bounds household wealth relative to output, holds. Consider any equilibrium in which innovation continues and technology keeps growing at a positive exponential rate in $W$ and $C$ until the surge ends (Appendix~\ref{app:variable}). Let $s^*$ be the regime in which the labor share rises: $W$ if $\sigma>1$, $C$ if $\sigma<1$.
\begin{enumerate}
\item[(i)] The surge never ends ($q=0$). Then the economy never returns to balanced growth and runs along its global transition forever, and, whatever the degree of risk aversion $\gamma>0$, the stock carries a bubble at every history before uncertainty is resolved, whichever way income shares are moving now, if $s^*$ has positive probability. The bubble persists at every history of $s^*$ and disappears completely when the other regime is revealed. If $s^*$ has probability zero and either $\sigma>1$ or $\gamma\le1$, the stock carries no bubble at any history.
\item[(ii)] The surge ends with probability $q\in(0,1)$ in each period of $W$ and $C$. If relative risk aversion is below one, $\gamma<1$, the conclusion of part (i) holds, except that the bubble persists in $s^*$ only until the surge ends, when it bursts. If $\gamma\ge1$, no such equilibrium exists when $s^*$ has positive probability.
\end{enumerate}
In particular, if the economy may enter both $W$, in which effective labor outgrows capital services, and $C$, in which capital services outgrow effective labor, each with positive probability, then, for every $\sigma\neq1$, the stock carries a bubble before resolution in every such equilibrium if $q=0$ or $\gamma<1$: a bubble is inevitable, even though, if $q>0$, the surge is expected to end, and the bubble to burst, with probability one.
\end{theorem}

Asset prices are forward looking. Today's price includes the discounted value of tomorrow's price in every state that can follow, so a bubble in a state that may arrive tomorrow is already priced today. Before resolution, the regime in which the labor share rises arrives next period with positive probability, $\rho\pi$ if $\sigma>1$ and $\rho(1-\pi)$ if $\sigma<1$. Because the bubble in that regime and the state price of entering it are both positive, the recursion $B_t=\E_t[m_{t+1}(1-\delta)B_{t+1}]$ makes the bubble positive at every date before resolution. Equivalently, as long as the regime in which the labor share rises has positive probability, pricing the stock at its fundamental value is incompatible with continued innovation. The equilibria to which the theorem applies exist: under the conditions of Proposition~\ref{prop:unique}, the equilibrium in which all potential entrepreneurs innovate exists and satisfies the conditions of the theorem. With $\delta=0$, moreover, innovation continues in every equilibrium (Proposition~\ref{prop:unique}(i)), so there the theorem applies to every equilibrium: at the same parameter values, no equilibrium prices the stock at fundamental value.

\paragraph{Two stages: the rising labor share, and the end of the surge.} Part (i) identifies the source of the bubble: if the surge never ends, the rising labor share alone makes the bubble inevitable, whatever households' risk aversion. Saving keeps market value growing with labor income, free entry keeps it from falling behind, and dividends fall behind both. Part (ii) asks whether the bubble survives the certain end of the surge. Once the surge ends, the economy returns to balanced growth: the stock price and dividends grow at the same rate, and the stock price equals its fundamental value. If households valued the dividends after the end of the surge highly enough, they would tie today's price to dividends, and no bubble could form. How much they value them depends on risk aversion, because the end of the surge is a state in which output, and with it households' wealth, falls to the fraction $\Theta$ of what it would have been, a fraction that shrinks as the surge goes on, by \eqref{eq:drop}. With $\gamma<1$, marginal utility in this state does not rise enough to offset the fall in output, so the state loses weight in the risk-adjusted probabilities that price existing shares, and the price is sustained by what future savers pay while the surge lasts, as in \citet{HKT2026}. With $\gamma\ge1$, the state keeps enough weight to drag the certainty-equivalent return on wealth toward zero, so households carry forward too little wealth, market value falls below the floor that free entry requires, and innovation cannot continue (Appendix~\ref{app:bubble}). A safe asset removes the need for $\gamma<1$ (Corollary~\ref{cor:assets}). What supports the bubble is thus not the probability that the surge lasts forever, which is zero, but the price that future savers pay while it lasts. Part (ii) uses only that the end of the surge loses weight fast enough, so any end of the surge with this property gives the same conclusion (Appendix~\ref{app:moved}).

\paragraph{The labor share need not rise at every date.} Theorem~\ref{thm:reach} concerns where income shares are heading, not how they move from year to year. Before resolution, $\mu_A$ may be arbitrarily close to $1+\epsilon$: income shares then stay nearly constant for as long as $A$ lasts, so that the economy looks as if it were on a balanced growth path, and the stock still carries a bubble. Nor need the labor share rise at every date after resolution. In any equilibrium in which innovation continues, the stock carries a bubble today as long as, with positive probability, the economy reaches a date from which labor income outgrows capital income at a positive average rate until the surge ends, however late that date and however small that rate; until then, income shares may rise and fall (Lemma~\ref{lem:reach} in Appendix~\ref{app:variable}; see also Appendix~\ref{app:moved}). Stable income shares in the data therefore do not rule out a bubble.

\paragraph{Uncertainty about $\sigma$ itself.} The same logic applies when what is uncertain is the elasticity of substitution (Appendix~\ref{app:moved}).

\begin{corollary}[Uncertainty about $\sigma$ makes a bubble inevitable]\label{cor:sigma}
Let resolution reveal the elasticity of substitution that governs production from then on, $\sigma_s\neq1$, together with the labor spillover $\mu_s\neq1+\epsilon$, and consider any equilibrium that satisfies the conditions of Theorem~\ref{thm:reach} in every state $s$ that may follow resolution, with $q=0$ or $\gamma<1$. Then:
\begin{enumerate}
\item[(i)] General condition: if the state revealed satisfies $(\sigma_s-1)(\mu_s-1-\epsilon)>0$ with positive probability, so that the labor share keeps rising in it, the stock carries a bubble at every history before resolution.
\item[(ii)] Uncertainty about $\sigma$ alone: suppose the path of technology is known. If capital services keep outgrowing effective labor, $\mu_s<1+\epsilon$ in every state, as in $C$, the stock carries a bubble at every history before resolution whenever $\sigma_s<1$ with positive probability, however small. If effective labor keeps outgrowing capital services, $\mu_s>1+\epsilon$ in every state, as in $W$, the same holds whenever $\sigma_s>1$ with positive probability, however small. In both cases the elasticity before resolution does not matter.
\end{enumerate}
\end{corollary}

Such equilibria also exist. Suppose that learning $\sigma_s$ changes neither output nor income shares at the date of resolution, only how they respond to the growth of inputs from then on, and that labor spillovers do not weaken at resolution, $\mu_s\ge\mu_A$. Then, under the conditions of Proposition~\ref{prop:unique} applied to all states, an equilibrium in which all potential entrepreneurs innovate exists, and with $\delta=0$ it is the only equilibrium, so the corollary applies to every equilibrium (Appendix~\ref{app:moved}, Lemma~\ref{lem:sigma-exist}). Uncertainty about whether AI replaces or complements labor is therefore enough by itself to make a bubble inevitable, even if the path of technology is known.

\paragraph{What it takes to rule out a bubble.} Theorem~\ref{thm:reach} and Corollary~\ref{cor:sigma} reverse the usual burden of proof. A bubble is not an anomaly that requires special conditions; it is the fundamental price that does. To price the stock at the present value of dividends before resolution, households must assign probability zero to every state in which the labor share keeps rising (Corollary~\ref{cor:sigma}(i)). Ruling out a bubble therefore requires certainty about who gains. Households must be sure that capital keeps gaining in every possible future: that AI replaces labor if capital services keep outgrowing effective labor, and that it complements labor if effective labor keeps outgrowing capital services. Data on the present cannot establish such certainty, whether the labor share is falling or stable, and existing estimates of $\sigma$ do not provide it \citep{KN2014,OR2021,LP2026}. The alternative is balanced growth from AI arrival on, in which income shares stay constant, but it is a knife-edge case: either the elasticity of substitution is exactly one, $\sigma=1$, or capital services and effective labor grow at exactly the same rate, $\mu=1+\epsilon$ \citep{Uzawa1961}. Standard macroeconomic models, following Uzawa's steady-state growth theorem, impose one of these two cases, and thereby rule out such a bubble from the outset. If AI complements labor, the outcome that makes the bubble inevitable is not exotic: in $C$, labor spillovers merely stay at their level in $A$, so AI keeps improving capital faster than labor productivity, labor becomes the scarce factor, and its income share rises, much as activities with slow productivity growth gain expenditure shares when goods are complements \citep{Baumol1967}. Theories of directed technical change, of endogenous skill formation and of task creation identify forces that restore balanced growth in the long run \citep{Acemoglu2003,GHOS2017,AR2018}. In our model, such forces take effect when the surge ends: the economy then returns to balanced growth, and the bubble bursts.

\subsection{Why other assets cannot absorb the bubble}\label{sec:assets}
Propositions~\ref{prop:unique} and~\ref{prop:foresight} use technology equity as the asset in positive net supply. Even if households can also save in other assets, including safe ones, the inevitability of the stock bubble does not change; with a safe asset, it holds whatever households' risk aversion.

\begin{corollary}[Bubble substitution and safe assets]\label{cor:assets}
Suppose households can also trade other assets in positive net supply, such as land or safe capital: a technology that turns one unit of goods at $t$ into $\bar R>0$ units at $t+1$ in every state. Production, occupational choice and the pricing of technology equity by a strictly positive SDF are as in the baseline economy. Consider any equilibrium in which innovation continues and technology keeps growing at a positive exponential rate in the regime in which the labor share rises ($W$ if $\sigma>1$, $C$ if $\sigma<1$) until the surge ends.
\begin{enumerate}
\item[(i)] Bubble substitution is incomplete, even without uncertainty: if the surge never ends ($q=0$), so that the future is known from any history of that regime on, technology equity carries a bubble at every date in that regime, whatever other assets households hold. Other assets may also carry bubbles, but they cannot absorb the entire bubble.
\item[(ii)] With uncertainty about when the surge ends, a safe asset makes the bubble inevitable for any risk aversion: if the surge ends with probability $q\in(0,1)$ in each period of that regime and, after it ends, stock-market capitalization relative to output, $\Phi_t$, stays below a fixed bound, so that the stock carries no bubble in $E$, then, whatever $\gamma>0$, technology equity carries a bubble at every history in that regime before the surge ends.
\end{enumerate}
With uncertainty about who gains from AI, both conclusions extend to dates before resolution: if resolution reveals that regime with positive probability ($\pi>0$ if $\sigma>1$, $\pi<1$ if $\sigma<1$), technology equity also carries a bubble at every history in $A$.
\end{corollary}

Two intuitions lie behind Corollary~\ref{cor:assets}. First, bubble substitution is self-defeating. New technology is created only if its market value covers the wage the entrepreneur gives up, so while innovation continues, the market value of technology equity cannot fall below a fixed fraction of labor income, whatever other assets households hold. If other assets absorbed the entire bubble, the stock price would fall to the present value of dividends, which falls behind wages when the labor share rises. The value of new technology would then eventually fall below the wage, innovation and growth would stop, and, since unbalanced growth requires growth (Section~\ref{sec:model}), the rising labor share that creates the bubble would disappear: complete substitution removes its own cause, so part of the bubble must remain in the stock. This argument uses no uncertainty: it holds even when it is known that the labor share will keep rising. This contrasts with models in which another asset can fully replace a bubble \citep{Tirole1985,HTHousing2025}. Second, safe capital supports the bubble rather than removing it: it is a cushion against the end of the surge. It pays $\bar R$ in every state, including the state in which the surge ends and output falls, so households can provide for that state with safe capital, and no claim to goods in that state can cost more than $1/\bar R$ per unit. Since output falls when the surge ends, what existing shares earn then is a shrinking fraction of their value while the surge lasts, so the end of the surge loses weight in their price whatever households' risk aversion, and the price is sustained by what future savers will pay. Without safe capital, nothing protects households' wealth against the fall in output when the surge ends; with relative risk aversion of at least one, they then save too little to keep stock prices high enough for innovation to pay, and innovation stops (Theorem~\ref{thm:reach}(ii)).\footnote{Appendix~\ref{app:numerical} confirms numerically that equilibria with safe capital in which innovation continues exist for relative risk aversion of one and of two, values at which no such equilibrium exists without safe capital.}

\subsection{Bubbles that burst}\label{sec:burst}
The surge ends with probability one if $q>0$, and when it ends, the labor share stops rising, the capital share recovers and output falls. Every bubble therefore bursts. What keeps it alive until then, if relative risk aversion is below one, is the fall in output when the surge ends.

\begin{proposition}[The end of the surge bursts the bubble]\label{prop:burst}
Suppose the conditions of Proposition~\ref{prop:unique} hold and $0<q<1$, so that $\gamma<1$. Let $s^*$ be the regime in which the labor share rises ($W$ if $\sigma>1$, $C$ if $\sigma<1$).
\begin{enumerate}
\item[(i)] Every bubble bursts: the surge ends with probability one, and the stock is priced at fundamental value in $E$ and in the regime in which the capital share rises.
\item[(ii)] The bubble lasts until the surge ends. Under level spillovers \eqref{eq:drop}, $\Theta_t$ falls at an exponential rate along $s^*$, and the stock carries a bubble at every history of $s^*$ before the surge ends.
\item[(iii)] The collapse grows with the length of the surge. Along continued $s^*$, the price--dividend ratio rises without bound and the bubble's share of the price tends to one, whereas when the surge ends the price--dividend ratio jumps to that of $E$, which does not depend on when the surge ends. The fall in the price--dividend ratio when the surge ends therefore tends to 100 percent as the surge lengthens. In the regime in which the capital share rises, the price--dividend ratio stays bounded.
\end{enumerate}
\end{proposition}

Part (ii) holds because the longer the surge, the larger the fall in output when it ends, so the dividends that existing shares would receive after the surge make up a smaller and smaller part of their price, meaning that capital gains account for the majority of equity returns. Part (iii) gives the familiar shape of a bubble: the longer the surge lasts, the higher the price relative to dividends and the larger its collapse. Appendix~\ref{app:bubble} gives the proof.

\subsection{Expectations and the current stock price}
Whether the stock carries a bubble is a different question from how high its price is. Future labor spillovers change output, saving and the SDF, and hence both $V_t$ and $B_t$. Because the equilibrium is unique, there is no bubbleless equilibrium with the same parameter values to compare with. We therefore compare economies that differ in the prospect of $W$: $\pi>0$ with $\pi=0$ (Proposition~\ref{prop:price}), and the economies of Proposition~\ref{prop:foresight}, in which it is known which regime follows $A$.

\begin{proposition}[Future labor spillovers raise current valuation]\label{prop:price}
Compare economies with the same initial technology, dividends and capital share that differ only in the probability $\pi$ of $W$. For each $0<\rho<1$ and $0<\pi<1$, there is a nonempty set of parameter values satisfying the conditions of Proposition~\ref{prop:unique}, with EIS above one, relative risk aversion below one, values of $\sigma$ on both sides of one and a positive probability $q$ that the surge ends, at which the current stock price is higher with the prospect of $W$: $P_0(\pi)>P_0(0)$.
\end{proposition}

These parameter values include the parameterization of Proposition~\ref{prop:unique} with $\sigma$ close to one, on either side: the comparison holds at the Cobb--Douglas limit, where the capital share equals $\alpha=0.4$, and extends by continuity to a neighborhood of $\sigma=1$ (Appendix~\ref{app:price}). The comparison also holds in the computed equilibria well away from this limit (Tables~\ref{tab:price-grid} and~\ref{tab:price-grid-low} in Appendix~\ref{app:price}).

The intuition is that the prospect of $W$ raises the return to saving. When $W$ arrives, labor productivity increases substantially, because all accumulated technology now raises it more; output is then higher and grows faster than in $C$ throughout the transition, and remains higher after the surge ends (Section~\ref{sec:model}). This raises households' human wealth and the certainty-equivalent return on their saving. With an EIS above one, households then save more, and equity absorbs this saving, so the current stock price rises whether AI replaces or complements labor. Appendix~\ref{app:price} gives the proof and the computed equilibria at other parameter values.

\section{Evidence from the technology industries}\label{sec:case}
\begin{figure}[tbp]\centering\includegraphics[width=.92\linewidth]{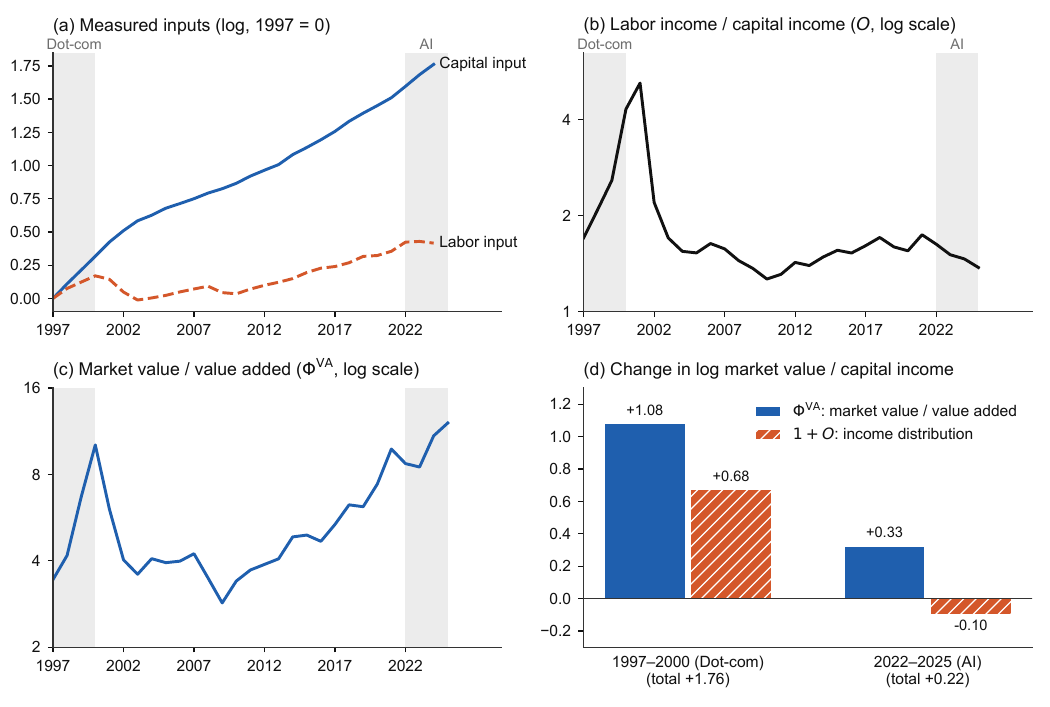}
\caption{Technology industries in the dot-com era and the AI era}\label{fig:evidence}
\par\vspace{2pt}\begin{minipage}{.94\linewidth}\singlespacing\footnotesize\emph{Notes.} Shaded: 1997--2000, the dot-com era, and 2022--2025, since generative AI became publicly available. (a) Cumulative log growth of measured capital and labor input. (b) Compensation over gross operating surplus, $O$; the values around 2000 partly reflect negative operating surplus in two of the four industries (Appendix~\ref{app:accounting}). (c) Market value of the technology-stock portfolio over value added, $\Phi^{\mathrm{VA}}$. (d) Log changes of $\Phi^{\mathrm{VA}}$ and $1+O$, which sum to the log change of market value relative to capital income. Sources: \citet{BEA2026}, \citet{BEABLS2026}, \citet{FrenchData}; own calculations.\end{minipage}
\end{figure}

This section asks what recent data say about the two unknowns in our analysis: whether AI replaces or complements labor, and where its gains are going. We look at the technology industries---computer and electronic products, publishing including software, data processing and internet services, and computer systems design---where AI capital is produced and first used, taken together. Figure~\ref{fig:evidence} compares two episodes: the dot-com era of the late 1990s and the AI era (Appendix~\ref{app:accounting} describes the data). In both, measured capital input grew faster than labor input (panel a), and market value rose relative to value added (panels c and d). What differs is labor income relative to capital income, $O$: it rose in the dot-com era and has fallen in the AI era, from 1.74 in 2021 to 1.38 in 2025 (panel b).

Growth accounting suggests that, within these industries, the most recent years are consistent with substitution and the dot-com era with complementarity. Capital services are measured capital input times capital-augmenting productivity, and effective labor is measured labor input times labor-augmenting productivity; with a CES technology, $O$ rises with the growth of effective labor relative to capital services if $\sigma>1$ and falls if $\sigma<1$, by \eqref{eq:income-growth}. In 2021--2024, the last years of the production accounts, capital input grew 8.4 percent a year, labor input 2.0 percent, and real value added 7.6 percent. Under complementarity, the fall in $O$ would require effective labor to outgrow capital services, and value added, a share-weighted average of the two, would then grow at least as fast as capital services. Since value added grew more slowly than measured capital input, capital-augmenting productivity would have had to fall, by at least 0.8 percent a year. Ruling out such a decline leaves substitution. The same accounting admits only complementarity in 1997--2000 (Appendix~\ref{app:accounting}).

The elasticity in our model is an aggregate one: it governs substitution between technology capital and labor in producing the economy's output, and the economy as a whole does not yet show the input growth of these industries. The contrast between the two eras nonetheless shows why a result that does not depend on $\sigma$ is useful: whether a technology replaces or complements labor may differ across technologies and is hard to establish while it is spreading. Whichever case holds, the falling labor share does not rule out a bubble (Section~\ref{sec:uncertainty}). Rising valuations are consistent with improved expectations (Proposition~\ref{prop:price}), but high valuations alone cannot reveal a bubble. In the dot-com era, labor income rose relative to capital income, which in the model is the direction that puts a bubble in the stock price.

\section{Numerical illustration}\label{sec:scenarios}
This section illustrates the results for two economies that are identical except for the elasticity of substitution: $\sigma=2$, in which AI replaces labor, and $\sigma=1/2$, in which AI complements labor. Because the economy does not settle into a steady state until the surge ends, we compute its global transition itself, from the pre-AI balanced growth path through AI arrival, the resolution of uncertainty and the end of the surge. One period is a year. The EIS is $\psi=1.5$, relative risk aversion is $\gamma=0.5$, as Theorem~\ref{thm:reach}(ii) requires when the surge may end, and $\beta=0.998$. In each year of $A$, uncertainty is resolved with probability 0.15, and $W$ and $C$ are equally likely; in each year of $W$ and $C$, the surge ends with probability 0.01. Before AI, capital services and effective labor both grow at 2.0 percent a year. After arrival, capital services grow at 3.0 percent a year, and effective labor at 2.0 percent in $A$ and $C$ and 4.5 percent in $W$, so the labor share rises in $W$ if $\sigma=2$ and in $A$ and $C$ if $\sigma=1/2$. Appendix~\ref{app:numerical} lists all parameter values, explains how they are chosen, describes the transition in detail and reports how the results vary with the parameters.

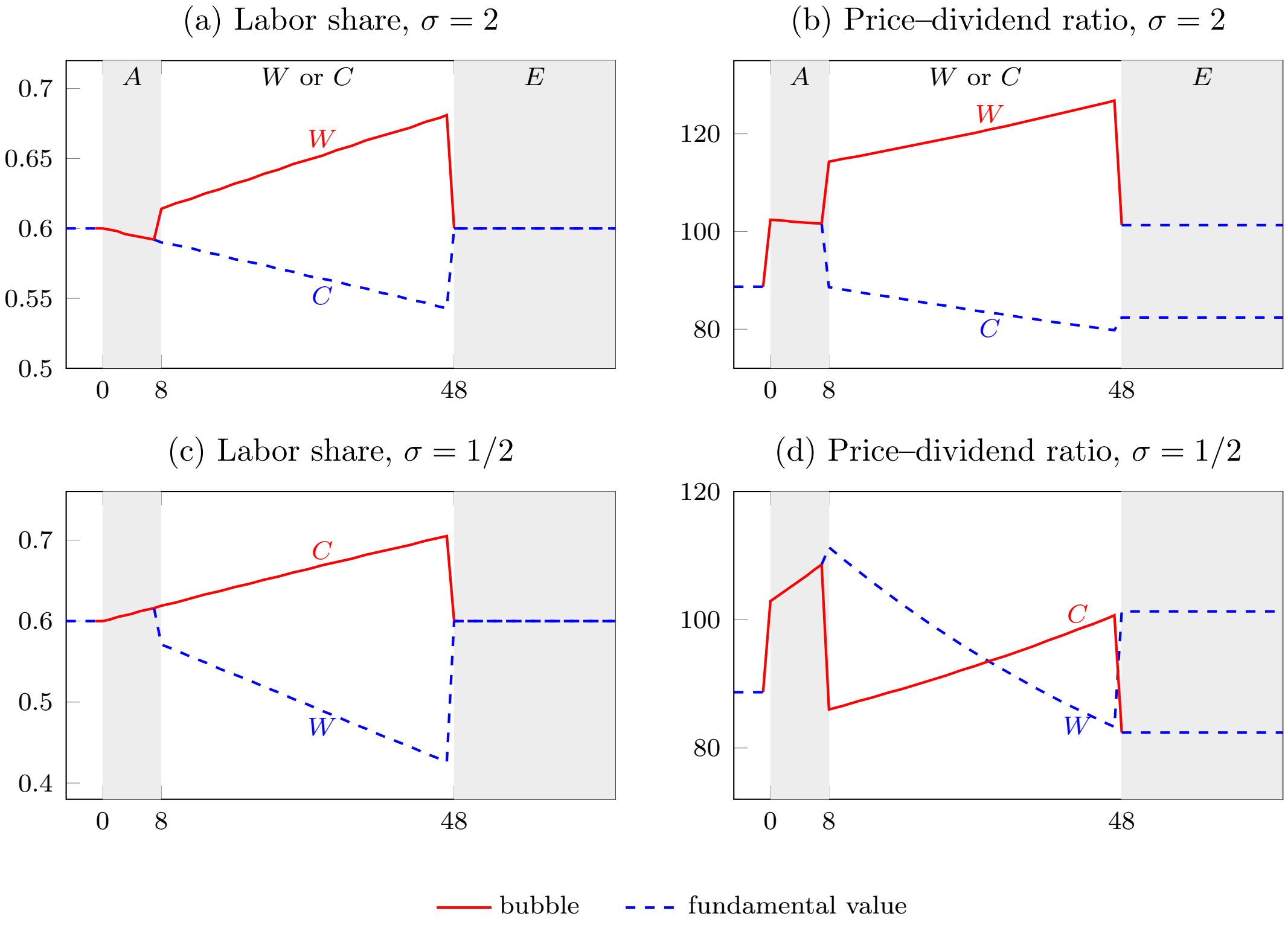
\begin{figure}[H]\centering
\pgfplotstableread{
t lsW lsC pdW pdC
-5 0.600 0.600 88.7 88.7
-1 0.600 0.600 88.7 88.7
0 0.600 0.600 102.4 102.4
1 0.599 0.599 102.3 102.3
2 0.598 0.598 102.2 102.2
3 0.596 0.596 102.0 102.0
4 0.595 0.595 101.9 101.9
5 0.594 0.594 101.8 101.8
6 0.593 0.593 101.7 101.7
7 0.592 0.592 101.6 101.6
8 0.614 0.590 114.3 88.6
10 0.618 0.588 114.9 88.1
12 0.621 0.586 115.4 87.6
14 0.625 0.583 116.0 87.1
16 0.628 0.581 116.6 86.7
18 0.632 0.578 117.2 86.2
20 0.635 0.576 117.8 85.7
22 0.639 0.574 118.4 85.2
24 0.642 0.571 119.0 84.8
26 0.646 0.569 119.6 84.3
28 0.649 0.566 120.2 83.8
30 0.652 0.564 120.9 83.4
32 0.656 0.562 121.5 83.0
34 0.659 0.559 122.2 82.5
36 0.663 0.557 122.9 82.1
38 0.666 0.554 123.6 81.6
40 0.669 0.552 124.3 81.2
42 0.672 0.549 125.0 80.8
44 0.676 0.547 125.7 80.4
46 0.679 0.544 126.4 80.0
47 0.681 0.543 126.8 79.8
48 0.600 0.600 101.3 82.4
70 0.600 0.600 101.3 82.4
}\figdataA
\pgfplotstableread{
x pdW pdC valW valC outW outC
1 -11.4 -7.0 -15.5 -13.9 -7.3 -4.5
2 -11.6 -6.8 -16.4 -14.6 -8.5 -5.2
3 -11.8 -6.5 -17.3 -15.2 -9.7 -5.9
4 -12.0 -6.2 -18.2 -15.9 -10.9 -6.7
5 -12.2 -6.0 -19.1 -16.6 -12.0 -7.4
6 -12.5 -5.7 -19.9 -17.2 -13.2 -8.1
7 -12.7 -5.4 -20.8 -17.9 -14.3 -8.8
8 -12.9 -5.2 -21.7 -18.5 -15.4 -9.6
9 -13.1 -4.9 -22.5 -19.2 -16.5 -10.3
10 -13.3 -4.6 -23.4 -19.8 -17.6 -11.0
11 -13.5 -4.4 -24.2 -20.5 -18.7 -11.7
12 -13.8 -4.1 -25.0 -21.1 -19.7 -12.4
13 -14.0 -3.8 -25.8 -21.7 -20.8 -13.1
14 -14.2 -3.6 -26.7 -22.3 -21.8 -13.7
15 -14.4 -3.3 -27.5 -23.0 -22.9 -14.4
16 -14.6 -3.0 -28.3 -23.6 -23.9 -15.1
17 -14.9 -2.8 -29.1 -24.2 -24.9 -15.8
18 -15.1 -2.5 -29.8 -24.8 -25.9 -16.4
19 -15.3 -2.2 -30.6 -25.4 -26.9 -17.1
20 -15.5 -2.0 -31.4 -26.0 -27.9 -17.8
21 -15.8 -1.7 -32.2 -26.6 -28.8 -18.4
22 -16.0 -1.5 -32.9 -27.2 -29.8 -19.1
23 -16.2 -1.2 -33.7 -27.8 -30.7 -19.7
24 -16.4 -0.9 -34.4 -28.4 -31.6 -20.4
25 -16.7 -0.7 -35.2 -29.0 -32.6 -21.0
26 -16.9 -0.4 -35.9 -29.5 -33.5 -21.7
27 -17.1 -0.1 -36.6 -30.1 -34.4 -22.3
28 -17.3 0.1 -37.3 -30.7 -35.2 -22.9
29 -17.6 0.4 -38.1 -31.3 -36.1 -23.5
30 -17.8 0.7 -38.8 -31.8 -37.0 -24.2
31 -18.0 0.9 -39.5 -32.4 -37.8 -24.8
32 -18.2 1.2 -40.2 -32.9 -38.7 -25.4
33 -18.5 1.5 -40.8 -33.5 -39.5 -26.0
34 -18.7 1.7 -41.5 -34.0 -40.3 -26.6
35 -18.9 2.0 -42.2 -34.6 -41.2 -27.2
36 -19.2 2.2 -42.9 -35.1 -42.0 -27.8
37 -19.4 2.5 -43.5 -35.7 -42.8 -28.4
38 -19.6 2.8 -44.2 -36.2 -43.6 -29.0
39 -19.9 3.0 -44.8 -36.7 -44.3 -29.5
40 -20.1 3.3 -45.5 -37.3 -45.1 -30.1
41 -20.3 3.6 -46.1 -37.8 -45.9 -30.7
42 -20.6 3.8 -46.7 -38.3 -46.6 -31.3
43 -20.8 4.1 -47.4 -38.8 -47.3 -31.8
44 -21.0 4.3 -48.0 -39.3 -48.1 -32.4
45 -21.3 4.6 -48.6 -39.9 -48.8 -33.0
46 -21.5 4.9 -49.2 -40.4 -49.5 -33.5
47 -21.7 5.1 -49.8 -40.9 -50.2 -34.1
48 -22.0 5.4 -50.4 -41.4 -50.9 -34.6
49 -22.2 5.7 -51.0 -41.9 -51.6 -35.2
50 -22.5 5.9 -51.6 -42.4 -52.3 -35.7
51 -22.7 6.2 -52.2 -42.9 -53.0 -36.2
52 -22.9 6.4 -52.7 -43.3 -53.6 -36.8
53 -23.2 6.7 -53.3 -43.8 -54.3 -37.3
54 -23.4 7.0 -53.9 -44.3 -54.9 -37.8
55 -23.6 7.2 -54.4 -44.8 -55.6 -38.3
56 -23.9 7.5 -55.0 -45.3 -56.2 -38.9
57 -24.1 7.7 -55.5 -45.7 -56.8 -39.4
58 -24.4 8.0 -56.1 -46.2 -57.4 -39.9
59 -24.6 8.3 -56.6 -46.7 -58.0 -40.4
60 -24.8 8.5 -57.1 -47.1 -58.6 -40.9
61 -25.1 8.8 -57.6 -47.6 -59.2 -41.4
62 -25.3 9.0 -58.2 -48.0 -59.8 -41.9
63 -25.6 9.3 -58.7 -48.5 -60.4 -42.4
64 -25.8 9.5 -59.2 -48.9 -60.9 -42.9
65 -26.1 9.8 -59.7 -49.4 -61.5 -43.4
66 -26.3 10.1 -60.2 -49.8 -62.1 -43.8
67 -26.5 10.3 -60.7 -50.2 -62.6 -44.3
68 -26.8 10.6 -61.2 -50.7 -63.1 -44.8
69 -27.0 10.8 -61.6 -51.1 -63.7 -45.3
70 -27.3 11.1 -62.1 -51.5 -64.2 -45.7
71 -27.5 11.3 -62.6 -52.0 -64.7 -46.2
72 -27.8 11.6 -63.1 -52.4 -65.2 -46.7
73 -28.0 11.9 -63.5 -52.8 -65.7 -47.1
74 -28.2 12.1 -64.0 -53.2 -66.2 -47.6
75 -28.5 12.4 -64.4 -53.6 -66.7 -48.0
76 -28.7 12.6 -64.9 -54.1 -67.2 -48.5
77 -29.0 12.9 -65.3 -54.5 -67.7 -48.9
78 -29.2 13.1 -65.8 -54.9 -68.2 -49.4
79 -29.5 13.4 -66.2 -55.3 -68.6 -49.8
80 -29.7 13.6 -66.6 -55.7 -69.1 -50.3
81 -30.0 13.9 -67.0 -56.1 -69.6 -50.7
82 -30.2 14.1 -67.5 -56.5 -70.0 -51.1
83 -30.5 14.4 -67.9 -56.8 -70.5 -51.5
84 -30.7 14.6 -68.3 -57.2 -70.9 -52.0
85 -30.9 14.9 -68.7 -57.6 -71.3 -52.4
86 -31.2 15.1 -69.1 -58.0 -71.7 -52.8
87 -31.4 15.4 -69.5 -58.4 -72.2 -53.2
88 -31.7 15.6 -69.9 -58.7 -72.6 -53.6
89 -31.9 15.9 -70.3 -59.1 -73.0 -54.0
90 -32.2 16.1 -70.7 -59.5 -73.4 -54.4
91 -32.4 16.4 -71.0 -59.9 -73.8 -54.8
92 -32.7 16.6 -71.4 -60.2 -74.2 -55.2
93 -32.9 16.9 -71.8 -60.6 -74.6 -55.6
94 -33.2 17.1 -72.1 -60.9 -74.9 -56.0
95 -33.4 17.4 -72.5 -61.3 -75.3 -56.4
96 -33.7 17.6 -72.9 -61.7 -75.7 -56.8
97 -33.9 17.9 -73.2 -62.0 -76.1 -57.2
98 -34.2 18.1 -73.6 -62.4 -76.4 -57.6
99 -34.4 18.4 -73.9 -62.7 -76.8 -58.0
100 -34.6 18.6 -74.3 -63.0 -77.1 -58.3
}\figdataEA
\pgfplotstableread{
t lsW lsC pdW pdC
-5 0.600 0.600 88.7 88.7
-1 0.600 0.600 88.7 88.7
0 0.600 0.600 102.9 102.9
1 0.602 0.602 103.7 103.7
2 0.605 0.605 104.5 104.5
3 0.607 0.607 105.3 105.3
4 0.609 0.609 106.1 106.1
5 0.612 0.612 106.9 106.9
6 0.614 0.614 107.8 107.8
7 0.616 0.616 108.6 108.6
8 0.571 0.619 111.3 86.0
10 0.564 0.623 109.4 86.6
12 0.556 0.628 107.6 87.3
14 0.549 0.633 105.8 87.9
16 0.541 0.637 104.1 88.6
18 0.534 0.642 102.4 89.2
20 0.527 0.646 100.8 89.9
22 0.519 0.651 99.2 90.6
24 0.512 0.655 97.7 91.3
26 0.504 0.660 96.2 92.1
28 0.497 0.664 94.8 92.8
30 0.489 0.669 93.4 93.6
32 0.482 0.673 92.1 94.3
34 0.474 0.677 90.8 95.1
36 0.467 0.682 89.5 95.9
38 0.459 0.686 88.3 96.8
40 0.452 0.690 87.1 97.6
42 0.445 0.694 86.0 98.5
44 0.437 0.699 84.9 99.3
46 0.430 0.703 83.8 100.2
47 0.426 0.705 83.3 100.7
48 0.600 0.600 101.3 82.4
70 0.600 0.600 101.3 82.4
}\figdataB
\pgfplotstableread{
x pdW pdC valW valC outW outC
1 -9.0 -4.2 -21.8 -4.6 -7.1 -4.4
2 -8.2 -4.5 -22.7 -5.0 -8.2 -5.1
3 -7.4 -4.9 -23.7 -5.5 -9.4 -5.8
4 -6.6 -5.2 -24.6 -6.0 -10.4 -6.5
5 -5.8 -5.6 -25.5 -6.4 -11.5 -7.2
6 -5.1 -5.9 -26.4 -6.9 -12.6 -7.9
7 -4.3 -6.3 -27.2 -7.3 -13.6 -8.5
8 -3.5 -6.6 -28.1 -7.8 -14.6 -9.2
9 -2.7 -6.9 -28.9 -8.2 -15.6 -9.9
10 -1.9 -7.3 -29.8 -8.6 -16.6 -10.5
11 -1.1 -7.6 -30.6 -9.1 -17.6 -11.2
12 -0.3 -8.0 -31.4 -9.5 -18.6 -11.8
13 0.5 -8.3 -32.2 -9.9 -19.5 -12.4
14 1.3 -8.7 -32.9 -10.3 -20.4 -13.1
15 2.1 -9.1 -33.7 -10.7 -21.3 -13.7
16 2.9 -9.4 -34.5 -11.2 -22.2 -14.3
17 3.7 -9.8 -35.2 -11.6 -23.1 -14.9
18 4.5 -10.1 -35.9 -12.0 -24.0 -15.5
19 5.2 -10.5 -36.7 -12.4 -24.8 -16.1
20 6.0 -10.8 -37.4 -12.8 -25.7 -16.7
21 6.8 -11.2 -38.1 -13.2 -26.5 -17.3
22 7.6 -11.6 -38.8 -13.6 -27.3 -17.9
23 8.4 -11.9 -39.4 -14.0 -28.1 -18.5
24 9.2 -12.3 -40.1 -14.3 -28.9 -19.0
25 10.0 -12.6 -40.8 -14.7 -29.7 -19.6
26 10.8 -13.0 -41.4 -15.1 -30.5 -20.2
27 11.6 -13.4 -42.0 -15.5 -31.2 -20.7
28 12.3 -13.7 -42.7 -15.9 -31.9 -21.3
29 13.1 -14.1 -43.3 -16.2 -32.7 -21.8
30 13.9 -14.5 -43.9 -16.6 -33.4 -22.3
31 14.7 -14.8 -44.5 -17.0 -34.1 -22.9
32 15.5 -15.2 -45.1 -17.3 -34.8 -23.4
33 16.2 -15.6 -45.7 -17.7 -35.5 -23.9
34 17.0 -15.9 -46.2 -18.0 -36.1 -24.4
35 17.8 -16.3 -46.8 -18.4 -36.8 -24.9
36 18.6 -16.7 -47.3 -18.7 -37.4 -25.4
37 19.3 -17.0 -47.9 -19.1 -38.1 -25.9
38 20.1 -17.4 -48.4 -19.4 -38.7 -26.4
39 20.9 -17.8 -48.9 -19.8 -39.3 -26.9
40 21.6 -18.2 -49.5 -20.1 -40.0 -27.4
41 22.4 -18.5 -50.0 -20.4 -40.6 -27.9
42 23.1 -18.9 -50.5 -20.8 -41.1 -28.4
43 23.9 -19.3 -51.0 -21.1 -41.7 -28.8
44 24.7 -19.6 -51.5 -21.4 -42.3 -29.3
45 25.4 -20.0 -51.9 -21.8 -42.9 -29.8
46 26.2 -20.4 -52.4 -22.1 -43.4 -30.2
47 26.9 -20.8 -52.9 -22.4 -44.0 -30.7
48 27.6 -21.1 -53.4 -22.7 -44.5 -31.1
49 28.4 -21.5 -53.8 -23.0 -45.1 -31.6
50 29.1 -21.9 -54.3 -23.3 -45.6 -32.0
51 29.9 -22.3 -54.7 -23.7 -46.1 -32.4
52 30.6 -22.6 -55.1 -24.0 -46.6 -32.9
53 31.3 -23.0 -55.6 -24.3 -47.1 -33.3
54 32.1 -23.4 -56.0 -24.6 -47.6 -33.7
55 32.8 -23.8 -56.4 -24.9 -48.1 -34.2
56 33.5 -24.1 -56.8 -25.2 -48.6 -34.6
57 34.2 -24.5 -57.2 -25.5 -49.0 -35.0
58 34.9 -24.9 -57.6 -25.8 -49.5 -35.4
59 35.6 -25.2 -58.0 -26.1 -50.0 -35.8
60 36.3 -25.6 -58.4 -26.4 -50.4 -36.2
61 37.1 -26.0 -58.7 -26.6 -50.9 -36.6
62 37.8 -26.4 -59.1 -26.9 -51.3 -37.0
63 38.5 -26.7 -59.5 -27.2 -51.7 -37.4
64 39.1 -27.1 -59.9 -27.5 -52.2 -37.8
65 39.8 -27.5 -60.2 -27.8 -52.6 -38.2
66 40.5 -27.9 -60.6 -28.1 -53.0 -38.5
67 41.2 -28.2 -60.9 -28.3 -53.4 -38.9
68 41.9 -28.6 -61.3 -28.6 -53.8 -39.3
69 42.6 -29.0 -61.6 -28.9 -54.2 -39.7
70 43.2 -29.4 -61.9 -29.2 -54.6 -40.0
71 43.9 -29.7 -62.3 -29.4 -55.0 -40.4
72 44.6 -30.1 -62.6 -29.7 -55.4 -40.7
73 45.2 -30.5 -62.9 -30.0 -55.7 -41.1
74 45.9 -30.8 -63.2 -30.2 -56.1 -41.5
75 46.5 -31.2 -63.5 -30.5 -56.5 -41.8
76 47.2 -31.6 -63.8 -30.7 -56.8 -42.2
77 47.8 -32.0 -64.1 -31.0 -57.2 -42.5
78 48.5 -32.3 -64.4 -31.3 -57.5 -42.8
79 49.1 -32.7 -64.7 -31.5 -57.9 -43.2
80 49.7 -33.1 -65.0 -31.8 -58.2 -43.5
81 50.4 -33.4 -65.3 -32.0 -58.5 -43.8
82 51.0 -33.8 -65.6 -32.3 -58.9 -44.2
83 51.6 -34.2 -65.8 -32.5 -59.2 -44.5
84 52.2 -34.5 -66.1 -32.8 -59.5 -44.8
85 52.9 -34.9 -66.4 -33.0 -59.8 -45.1
86 53.5 -35.3 -66.7 -33.3 -60.2 -45.5
87 54.1 -35.6 -66.9 -33.5 -60.5 -45.8
88 54.7 -36.0 -67.2 -33.7 -60.8 -46.1
89 55.3 -36.4 -67.4 -34.0 -61.1 -46.4
90 55.9 -36.7 -67.7 -34.2 -61.4 -46.7
91 56.4 -37.1 -67.9 -34.4 -61.7 -47.0
92 57.0 -37.4 -68.2 -34.7 -61.9 -47.3
93 57.6 -37.8 -68.4 -34.9 -62.2 -47.6
94 58.2 -38.2 -68.7 -35.1 -62.5 -47.9
95 58.7 -38.5 -68.9 -35.4 -62.8 -48.2
96 59.3 -38.9 -69.1 -35.6 -63.1 -48.5
97 59.9 -39.2 -69.4 -35.8 -63.3 -48.8
98 60.4 -39.6 -69.6 -36.1 -63.6 -49.1
99 61.0 -40.0 -69.8 -36.3 -63.9 -49.4
100 61.5 -40.3 -70.0 -36.5 -64.1 -49.6
}\figdataEB
\newcommand{\figtwobands}{\fill[black!7] ({axis cs:0,0}|-{rel axis cs:0,0}) rectangle ({axis cs:8,0}|-{rel axis cs:0,1}); \fill[black!7] ({axis cs:48,0}|-{rel axis cs:0,0}) rectangle ({axis cs:70,0}|-{rel axis cs:0,1});}
\newcommand{\figtwophases}{\node[font=\scriptsize, anchor=north, inner sep=2pt] at ({axis cs:4,0}|-{rel axis cs:0,1}) {$A$}; \node[font=\scriptsize, anchor=north, inner sep=2pt] at ({axis cs:28,0}|-{rel axis cs:0,1}) {$W$ or $C$}; \node[font=\scriptsize, anchor=north, inner sep=2pt] at ({axis cs:59,0}|-{rel axis cs:0,1}) {$E$};}
\begin{tikzpicture}
\begin{groupplot}[group style={group size=2 by 2, horizontal sep=1.3cm, vertical sep=1.35cm},
 width=0.46\linewidth, height=0.3\linewidth, xmin=-5, xmax=70, xtick={0,8,48},
 tick label style={font=\scriptsize}, label style={font=\scriptsize}, title style={font=\footnotesize, yshift=-3pt}, every axis plot/.append style={thick, mark=none}]
\nextgroupplot[title={(a) Labor share, $\sigma=2$}, ymin=0.5, ymax=0.72, legend to name=figtwoleg, legend columns=2, legend style={font=\scriptsize, draw=none, /tikz/every even column/.append style={column sep=12pt}}]
\figtwobands\figtwophases
\addplot[red, restrict x to domain=-1:7] table[x=t,y=lsW]{\figdataA};
\addplot[blue, dashed, restrict x to domain=7:70] table[x=t,y=lsC]{\figdataA};
\addplot[blue, dashed, forget plot, restrict x to domain=-5:-1] table[x=t,y=lsW]{\figdataA};
\addplot[red, forget plot, restrict x to domain=7:48] table[x=t,y=lsW]{\figdataA};
\addplot[blue, dashed, forget plot, restrict x to domain=48:70] table[x=t,y=lsW]{\figdataA};
\node[font=\scriptsize, text=red, anchor=south, inner sep=1pt] at (axis cs:30,0.655) {$W$};
\node[font=\scriptsize, text=blue, anchor=north, inner sep=1pt] at (axis cs:30,0.561) {$C$};
\legend{bubble, fundamental value}
\nextgroupplot[title={(b) Price--dividend ratio, $\sigma=2$}, ymin=72, ymax=135]
\figtwobands\figtwophases
\addplot[red, restrict x to domain=-1:7] table[x=t,y=pdW]{\figdataA};
\addplot[blue, dashed, restrict x to domain=7:70] table[x=t,y=pdC]{\figdataA};
\addplot[blue, dashed, forget plot, restrict x to domain=-5:-1] table[x=t,y=pdW]{\figdataA};
\addplot[red, forget plot, restrict x to domain=7:48] table[x=t,y=pdW]{\figdataA};
\addplot[blue, dashed, forget plot, restrict x to domain=48:70] table[x=t,y=pdW]{\figdataA};
\node[font=\scriptsize, text=red, anchor=south, inner sep=1pt] at (axis cs:30,121.5) {$W$};
\node[font=\scriptsize, text=blue, anchor=north, inner sep=1pt] at (axis cs:30,82.8) {$C$};
\nextgroupplot[title={(c) Labor share, $\sigma=1/2$}, ymin=0.38, ymax=0.76]
\figtwobands
\addplot[red, restrict x to domain=-1:7] table[x=t,y=lsW]{\figdataB};
\addplot[blue, dashed, restrict x to domain=7:70] table[x=t,y=lsW]{\figdataB};
\addplot[blue, dashed, forget plot, restrict x to domain=-5:-1] table[x=t,y=lsW]{\figdataB};
\addplot[red, forget plot, restrict x to domain=7:48] table[x=t,y=lsC]{\figdataB};
\addplot[blue, dashed, forget plot, restrict x to domain=48:70] table[x=t,y=lsC]{\figdataB};
\node[font=\scriptsize, text=red, anchor=south, inner sep=1pt] at (axis cs:30,0.672) {$C$};
\node[font=\scriptsize, text=blue, anchor=north, inner sep=1pt] at (axis cs:30,0.485) {$W$};
\nextgroupplot[title={(d) Price--dividend ratio, $\sigma=1/2$}, ymin=72, ymax=120]
\figtwobands
\addplot[red, restrict x to domain=-1:7] table[x=t,y=pdW]{\figdataB};
\addplot[blue, dashed, restrict x to domain=7:70] table[x=t,y=pdW]{\figdataB};
\addplot[blue, dashed, forget plot, restrict x to domain=-5:-1] table[x=t,y=pdW]{\figdataB};
\addplot[red, forget plot, restrict x to domain=7:48] table[x=t,y=pdC]{\figdataB};
\addplot[blue, dashed, forget plot, restrict x to domain=48:70] table[x=t,y=pdC]{\figdataB};
\node[font=\scriptsize, text=red, anchor=south, inner sep=1pt] at (axis cs:42,99) {$C$};
\node[font=\scriptsize, text=blue, anchor=north, inner sep=1pt] at (axis cs:42,85.5) {$W$};
\end{groupplot}
\path (group c1r2.south) -- (group c2r2.south) node[midway, anchor=north, yshift=-22pt] {\pgfplotslegendfromname{figtwoleg}};
\end{tikzpicture}
\caption{When the stock carries a bubble: from AI arrival until uncertainty is resolved, whether AI replaces or complements labor, and then in the regime in which the labor share rises, until the surge ends}\label{fig:scenarios}
\par\smallskip\begin{minipage}{.97\linewidth}\singlespacing
\footnotesize\emph{Notes.} All series use the parameter values listed in Appendix~\ref{app:numerical}; the top row has $\sigma=2$ and the bottom row $\sigma=1/2$. Solid red lines mark dates at which the stock carries a bubble, and dashed blue lines dates at which it is priced at fundamental value. Shading marks $A$, from AI arrival in year 0 until uncertainty is resolved, and $E$, after the surge ends in year 48 and the economy returns to balanced growth. In between, the labor share rises in $W$ in the top row and in $C$ in the bottom row. Panels (a) and (c) show the labor share, and panels (b) and (d) the price--dividend ratio of existing shares.\end{minipage}
\end{figure}

\paragraph{Before and after resolution.} Under uncertainty, the stock carries a bubble whether AI replaces or complements labor, at AI arrival and at every date before resolution, although $W$ is no more likely than $C$ (Theorem~\ref{thm:reach}). The prospect of $W$ also raises the current price (Proposition~\ref{prop:price}). At arrival, the price--dividend ratio jumps from 88.7 to 102.4 if $\sigma=2$ and to 102.9 if $\sigma=1/2$. Once $W$ or $C$ begins in year 8, the same news has opposite effects: if AI complements labor, news of $W$ bursts the bubble even as the value of existing shares jumps, by 28.8 percent, so a soaring price does not imply a bubble. Conversely, news of $C$ lowers the value of existing shares, by 21.4 percent, although the bubble remains: the prospect of $W$, with its higher output and faster growth, disappears. In the regime with a bubble, the labor share rises only gradually, yet the price--dividend ratio rises with it at every date until the surge ends; in the regime priced at fundamental value, it falls instead (Figure~\ref{fig:scenarios}). Output is higher and grows faster in $W$ than in $C$ whatever $\sigma$, so what matters for the bubble is not growth but the direction of the labor share.

\paragraph{The end of the surge.} In Figure~\ref{fig:scenarios}, the surge ends in year 48, after $W$ or $C$ has lasted 40 years. Output then falls, and existing shares lose value in both regimes. In the regime with a bubble, the bubble bursts and the price--dividend ratio collapses, the more the longer the surge (Proposition~\ref{prop:burst}): if $\sigma=2$, it falls by 15.5 percent if $W$ ends after 20 years and by 34.6 percent after a century. In the regime priced at fundamental value, the stock price falls because dividends fall, with output and the capital share. By Theorem~\ref{thm:reach} and Corollary~\ref{cor:assets}, the stock carries a bubble at every parameter value considered in Appendix~\ref{app:numerical}.

\section{Discussion}\label{sec:discussion}
\paragraph{Learning and more than two outcomes.} Theorem~\ref{thm:reach} does not depend on the regime being revealed all at once. If households also learn about it from news before resolution, updating their beliefs by Bayes' rule, the stock still carries a bubble at every history before resolution as long as the news does not rule out the regime in which the labor share rises, since the argument uses only a positive probability of entering that regime in the next period. Nor does it depend on resolution having only two outcomes: if resolution could also lead to the knife-edge regime with $\mu_s=1+\epsilon$, in which income shares stay constant and the stock carries no bubble (Lemma~\ref{lem:nobubble}), the bubble before resolution would remain positive as long as the regime in which the labor share rises has positive probability, however small.

\paragraph{Job losses.} AI is often expected to cause job losses. Job losses enter our analysis through employed effective labor: if only the fraction $T_t^{-\chi_s}$ of labor is employed after resolution, the economy behaves as if the labor spillover were $\mu_s-\chi_s$, provided households can insure against their own unemployment (Appendix~\ref{app:moved}). For those who lose their jobs, such insurance can also be read as a public scheme that lets them hold capital, such as universal basic capital \citep{JI2026}. What matters for the bubble is therefore still whether the labor share keeps rising, not employment as such. If AI replaces labor, $\sigma>1$, job losses large enough that capital services outgrow employed effective labor make the capital share rise, and the stock is priced at fundamental value: job losses then point to an AI boom, not a stock bubble. If AI complements labor, $\sigma<1$, job losses make labor scarcer and raise its income share, so they point to a bubble.

\paragraph{Land on the path of a rising capital share.} If AI replaces labor and capital services outgrow effective labor, the capital share rises toward one and the labor share falls toward zero, and the stock is priced at its fundamental value (Theorem~\ref{thm:reach}). Along this path, entrepreneurs who create new technology receive a growing share of income and wealth, while the wages of future generations of workers become a vanishing share of output. This is the path that the economics of artificial general intelligence anticipates, in which AI performs nearly all work and income accrues to the owners of capital \citep{KSuh2024,JI2026}. Suppose that households can also save in land, in unit supply, which they trade like equity at prices set by the same SDF, and whose rent grows with the technology stock but more slowly than capital services: $D^L_t=\bar d\,T_t^{\epsilon_L}$ with $\bar d>0$ and $0\le\epsilon_L<1+\epsilon_C$. Output of consumption goods is then $\mathcal Y_t=Y_t+D^L_t$. Land, real estate and housing are savings vehicles held mainly by wealthy households; in the model, too, when all households hold stocks and land in the same proportions, land is held mainly by entrepreneurs who have accumulated wealth over long lives: entrepreneurs come to own almost all of the wealth (Proposition~\ref{prop:land}(i)), and in the examples of Appendix~\ref{app:land} a household's wealth grows faster than output as it ages. Let $y_C=G^{1+\epsilon_C}$ be the long-run growth factor of output in $C$, and $R_C$ the long-run interest rate in $C$ without land (Appendix~\ref{app:land}).

\begin{proposition}[Land bubbles on the path of a rising capital share]\label{prop:land}
Let $\sigma>1$, $1+\epsilon_C>\mu_C$, $q=0$ and $\tilde\beta y_C^{\varphi}<1$,\footnote{The condition $\tilde\beta y_C^{\varphi}<1$ keeps lifetime utility finite when output grows by the factor $y_C$; it is the counterpart of condition \eqref{eq:cond-wealth} of Proposition~\ref{prop:unique}.} and consider continued $C$ with all potential entrepreneurs innovating, in equilibria in which $u_t$ is bounded. Then:
\begin{enumerate}
\item[(i)] the capital share rises to one, and the present value of the lifetime earnings of a newborn worker, relative both to output and to that of a newborn entrepreneur, tends to zero: the consumption of an entrepreneur relative to that of a worker born at the same date grows without bound across cohorts, and the share of wealth held by workers tends to zero;
\item[(ii)] the stock carries no bubble at any date, with or without land, so the bubble in land in (iii) does not replace a bubble in the stock;
\item[(iii)] if $R_C<G^{\epsilon_L}<y_C$, the ratio of land value to output stays bounded away from zero and land carries a bubble at every date in every such equilibrium, whether or not wealth ratios converge;
\item[(iv)] if $R_C<G^{\epsilon_L}<y_C$, the equilibrium conditions have exactly one solution in which wealth ratios converge, and it is an equilibrium if innovating pays at every date along it \eqref{eq:cond-land}.
\end{enumerate}
\end{proposition}

In (iii), rent grows faster than the long-run interest rate in the economy without land but more slowly than output. This is the ordering in the bubble necessity theorem of \citet{HT2025}. If land became negligible relative to output, the interest rate would fall below rent growth and the present value of rents would be infinite. Thus land carries a bubble while technology equity trades at fundamental value (see also \citealp{HTLand2025}). If this path has positive probability, the land bubble is already present before resolution. Appendix~\ref{app:land} gives the proof and examples.

\section{Concluding remarks}
AI is widely regarded as a general-purpose technology with spreading effects on the entire economy. We have constructed a dynamic general-equilibrium model of innovation in which it is uncertain who will gain from AI---workers, or capital, in particular the entrepreneurs who create technology---and whether AI replaces or complements labor. We have shown that, under such uncertainty, the stock price necessarily contains a bubble in every equilibrium in which innovation continues, even though the bubble is anticipated to burst when AI's spreading effects fade. Under certain conditions, the equilibrium is globally unique: no equilibrium without a bubble exists. As \citet{Greenspan2002} famously remarked, one cannot tell for sure whether there is a bubble until it bursts. Our result implies that, as long as no one can tell whether AI will bring a boom or a bubble, the stock price already contains a bubble.

The intuition is that households save out of their labor income as well as the income from their assets, and aggregate savings flow into the stock market. Hence, the growth of savings determines the growth of stock-market capitalization, which, under unbalanced growth, need not equal the growth of dividends. When the capital share keeps rising, dividends keep pace with the stock price, and the stock is priced at its fundamental value: an AI boom. By contrast, if the labor share keeps rising, savings grow with labor income, so the stock price grows faster than dividends and inevitably exceeds the present value of dividends: an AI bubble. It is uncertain which outcome will occur. Under such uncertainty, even a small chance that the labor share keeps rising puts a bubble in today's stock price. Ruling out the bubble thus requires certainty about both: who will gain from AI, and whether AI replaces or complements labor.

Moreover, the bubble cannot move entirely to other assets: if it did, innovation and economic growth would stop, which would make the emergence of bubbles impossible in the first place. Even an AI boom does not guarantee an economy free of bubbles: if AI replaces labor and capital keeps gaining, the path that the economics of artificial general intelligence anticipates, land necessarily carries a bubble under certain conditions (Proposition~\ref{prop:land}). Our analysis applies to any technology whose effects on the distribution of income are uncertain.

A natural next step is to extend the model to the case in which AI replaces labor and workers cannot insure against the resulting job losses, and to study how economic growth and the concentration of wealth evolve. Building on the scenarios of \citet{KJSCM2026} and the policy analysis of \citet{JI2026}, such an extension would also allow us to examine the role of government policy, such as universal basic capital.

\appendix

\section{Household optimization and aggregation}\label{app:hh}
This appendix derives \eqref{eq:age-map} with earnings throughout life. Lifetime utility \eqref{eq:utility} is the limit of finite-horizon utility with zero terminal utility. A household's total wealth $\mathcal W^i_t$, with earnings at their fundamental value, evolves according to \eqref{eq:budget}. Complete contingent markets and pledgeable earnings convert the household problem into a homogeneous total-wealth problem: a feasible portfolio return $\widetilde R_{t+1}\ge0$, before annuity income, satisfies $\E_t[m_{t+1}\widetilde R_{t+1}]=1$.
Define $\ell_t=(1-\beta\omega)^{1/\varphi}(1+u_t)^{1/(\psi-1)}$. The equilibrium total-wealth return and SDF are
\begin{equation}\label{eq:total-sdf}
 R_{t+1}=\frac{Z_{t+1}Y_{t+1}}{u_tY_t},\qquad
 m_{t+1}=\frac{\ell_{t+1}^{1-\gamma}R_{t+1}^{-\gamma}}
 {\E_t[(\ell_{t+1}R_{t+1})^{1-\gamma}]}.
\end{equation}
Equivalently, $p_t(v)m_{t+1,v}R_{t+1,v}=Q_t(v)$, with $Q_t$ defined in the main text.

\begin{lemma}\label{lem:verify}
Suppose bounded positive $(u_t,\Phi_t)$ satisfy \eqref{eq:age-map}, earnings are priced fundamentally, and occupational choice is optimal. Then $c^i_t=\mathcal W^i_t/(1+u_t)$ and the total-wealth portfolio with return $R_{t+1}$ are optimal. Utility is $\ell_t\mathcal W^i_t$, consumption and financial markets clear, and the lifetime utility limit is attained. Conversely, every equilibrium in the class of Proposition~\ref{prop:unique} satisfies \eqref{eq:age-map}.
\end{lemma}
\begin{proof}
For $\gamma>0$, the certainty equivalent $\mathcal F(\widetilde R)=\CE_t(\ell_{t+1}\widetilde R)$ is concave and homogeneous. At $R$ its gradient is $\mathcal F(R)p_t(v)m_{t+1,v}$, so $\mathcal F(\widetilde R)\le \mathcal F(R)$ for every feasible payoff. The optimal consumption share maximizes
\[
 (1-\beta\omega)\widehat c^{\varphi}
 +\beta\omega(1-\widehat c)^{\varphi}[\mathcal F(R)/\omega]^{\varphi}.
\]
Its first-order condition gives $\widehat c=1/(1+u_t)$ with
$u_t=(\beta\omega/(1-\beta\omega))^{\psi}[\mathcal F(R)/\omega]^{\psi-1}$.
Substitution of \eqref{eq:total-sdf} and $\ell_{t+1}$ yields the first equation of \eqref{eq:age-map}. The equity Euler equation, divided by that for the total portfolio, gives its second equation. The maximized value is $(\ell_t\mathcal W^i_t)^{\varphi}$.

The Bellman inequality bounds every finite-horizon plan by $\ell_t\mathcal W^i_t$. Under the candidate plan, if $v_t^{(k)}=\mathcal U_t^{(k)}/(\ell_t\mathcal W^i_t)$ is its $k$-period utility ratio, the recursion gives
\[
 (v_t^{(k)})^{\varphi}=\frac1{1+u_t}
 +\frac{u_t}{1+u_t}
 \left[\frac{\CE_t(\ell_{t+1}R_{t+1}v_{t+1}^{(k-1)})}
 {\CE_t(\ell_{t+1}R_{t+1})}\right]^{\varphi}.
\]
Thus $u_t\le \bar u<\infty$ implies $1-\inf_t(v_t^{(k)})^{\varphi}\le[\bar u/(1+\bar u)]^k$. The proposed plan attains the lifetime value and is optimal.

For necessity, homogeneity and the common opportunity set imply a common consumption share and total-wealth payoff. Strict concavity in consumption and state payoffs gives these choices for all positive-wealth households. Aggregate financial wealth is $F_t=f_tY_t$ and human wealth is $H_t=h_tY_t$, so aggregate total wealth is $\mathcal W_t=(1+u_t)Y_t$. Consumption clearing gives the share $1/(1+u_t)$. The value coefficient is consequently $\ell_t$, and aggregate total wealth after consumption is $u_tY_t$. The future equity payoff plus the value of incumbent households' earnings is $(f_{t+1}+\tilde\omega h_{t+1})Y_{t+1}=Z_{t+1}Y_{t+1}$. This determines $R$ and the two equations. Household attainment is part of the stated equilibrium class.

Finally, earnings satisfy
\[
 h_t=e_t+\tilde\omega\E_t[m_{t+1}(Y_{t+1}/Y_t)h_{t+1}].
\]
The construction below verifies that this is their fundamental value. Households implement the optimal total-wealth payoff by holding financial claims net of their future earnings. Summing these portfolios leaves the outstanding equity; contingent claims have zero net supply. Aggregate consumption is $Y_t$.
\end{proof}

\section{Existence and uniqueness}\label{app:equilibrium}
\paragraph{Sufficient conditions.} Write $\theta_t=\Phi_t/u_t$ for equity's share of wealth carried forward and $\iota=(1-\delta)/G$. Let $\Gamma$ be the largest one-period growth factor of output in $W$, $C$ and $E$ under full participation, which is at most $G^{\max\{1+\epsilon,\mu_W\}}$, and let $y_-=(1-\delta)^{\max\{1+\epsilon,\mu_W\}}/(1+N'/N)$ bound from below the growth factor of output from one date to the next when the surge does not end, whatever the participation in innovation, as long as the technology stock does not fall below its level at AI arrival, $T_t\ge T_0=1$: within a regime, both inputs grow by at least this factor, and the arrival of $W$ or $C$ does not lower either input, since $\mu_W>\mu_C=\mu_A$ and $T_t\ge1$. The condition $T_t\ge1$ holds in every equilibrium with full participation, where $T_t=G^t$, and, if $\delta=0$, in every equilibrium, since then $g_t\ge1$. Put
\[
 c_{\tilde\omega}=\tilde\beta\bigl[(1-q)^{1/(1-\gamma)}\tilde\omega y_-\bigr]^{\varphi},\quad
 u_0=\frac{c_{\tilde\omega}}{1-c_{\tilde\omega}},\quad
 r_0=\frac{\tilde\omega}{\iota c_{\tilde\omega}},\quad
 \theta_0=\frac{1-r_0}{1-\tilde\omega},
\]
with $(1-q)^{1/(1-\gamma)}$ replaced by one if $q=0$. The three conditions of Proposition~\ref{prop:unique} are
\begin{gather}
 \tilde\beta\Gamma^\varphi<1,\label{eq:cond-wealth}\\
 r_0e^{\lambda}<1,\qquad u_0\theta_0>\frac{GN'}{[G-(1-\delta)]N},\label{eq:cond-entry}\\
 \text{the maps in $A$, $W$ and $C$ are contractions on the domains below.}\label{eq:cond-contraction}
\end{gather}
Here $\lambda\ge0$ is the largest annual rate at which the a priori lower bound on $\theta_t$ in the proof below can fall; it depends only on parameters. The first bounds total wealth relative to output in $W$, $C$ and $E$. The second gives a lower bound on valuations that makes innovation more profitable than employment, so the equilibrium with full participation exists and, if $\delta=0$, participation is full in every equilibrium. The third holds when \eqref{eq:age-risk-bound} below holds and, before the surge ends, $q$ is small enough (paragraph \emph{The end of the surge}). The argument below proves Proposition~\ref{prop:unique} under these conditions and verifies them for an explicit parameterization; for the numerical vector, we check uniqueness numerically.

\paragraph{An explicit parameterization.} For any fixed $\gamma\in(0,1]$, define
\begin{align}
 m_\gamma&=1+|1-\gamma|,\quad e_\gamma=0.005/m_\gamma,\quad
 \omega=0.98,\quad \xi=0.95,\quad\psi=2,\quad N=1,\quad N'=e_\gamma/2,\nonumber\\
 \delta&=0,\quad G=1+e_\gamma,\quad \iota=1/G=1/(1+e_\gamma),
 \quad a=[G-(1-\delta)]/N',\nonumber\\
 c&=0.03,\quad \Delta=e_\gamma/2,\quad v_-=1-3e_\gamma,\quad
 \beta=\left\{\frac{v_-}{\omega[\iota\exp(c-2\Delta)]^{\psi-1}}\right\}^{1/\psi}.
 \label{eq:age-family}
\end{align}
Under full participation, capital services have log growth $c$ in $A$, $W$ and $C$. Effective labor has log growth $c-\Delta$ in $A$ and $C$ and $c+\Delta$ in $W$. Implement these rates through $1+\epsilon=c/\log G$, $\mu_A=\mu_C=(c-\Delta)/\log G$ and $\mu_W=(c+\Delta)/\log G$ in \eqref{eq:spill}, and let spillovers weaken by $d_s=\Delta/\log G$ when the surge ends, so that in $E$ both inputs grow at $c-\Delta$ after $W$ and at $c-2\Delta$ after $C$. All growth rates lie in $[c-2\Delta,c+\Delta]$, and all exponents are nonnegative. Set $\alpha=0.4$, so $\kappa_0=0.4$. Fix $0<\rho<1$ and $\pi\in[0,1]$.

\begin{lemma}\label{lem:age-global}
For \eqref{eq:age-family}, there is $\bar q_\gamma>0$ such that, for every $q\in[0,\bar q_\gamma]$ if $\gamma<1$ and for $q=0$ if $\gamma=1$, equilibrium exists and is unique in the class of Proposition~\ref{prop:unique} for every $\sigma\ge1/2$ with $\sigma\neq1$. All potential entrepreneurs innovate at every age and history. If $\sigma>1$ and $\pi>0$, the bubble is positive in $A$ and in $W$ before the surge ends, is zero in $C$ and in $E$, and satisfies $B_W/P_W\to1$ along continued $W$; if $\sigma>1$ and $\pi=0$, $B_A=0$. If $\sigma<1$ and $\pi<1$, the bubble is positive in $A$ and in $C$ before the surge ends, is zero in $W$ and in $E$, and satisfies $B_C/P_C\to1$ along continued $C$; if $\sigma<1$ and $\pi=1$, $B_A=0$.
\end{lemma}

\paragraph{Bounds.} The bounds below hold in every equilibrium in which $T_t\ge1$ at every date and history: in every equilibrium with full participation, whatever $\delta$, and in every equilibrium if $\delta=0$. Before full participation is established, $1-\delta\le g_t\le G$ and $N\le M_t\le N+N'$. \emph{Upper bounds.} Along any history from a date in $W$, $C$ or $E$, output over $k$ periods grows by at most $(1+N'/N)\Gamma^k$, since spillovers act on the level of a technology stock that grows by at most $G$ a year and the end of the surge only lowers output. Since $Z\le1+u$, an optimal household's consumption growth conditional on survival is at most this quantity divided by $\omega^k$. Monotonicity of finite-horizon utility followed by attainment of lifetime utility gives a finite uniform upper bound $\bar u$ on $u$ in $W$, $C$ and $E$ when $\tilde\beta\Gamma^\varphi<1$. In $A$, output at a later date is at most output in $W$ at that date, so the same argument bounds $u_t$ by $\bar u\tilde J_t^{\varphi}$, where $\tilde J_t=Y^W_t/Y^A_t$ is the factor by which output would jump if $W$ arrived at $t$; $\tilde J_t$ grows with the technology stock. If $\pi=0$, $u$ is bounded in $A$ as well. For \eqref{eq:age-family}, $\Gamma=e^{c+\Delta}$ and
\[
 (\tilde\beta\Gamma^\varphi)^{\psi}=v_-\Bigl(\frac{\Gamma}{\iota e^{c-2\Delta}}\Bigr)^{\psi-1}=(1-3e_\gamma)(1+e_\gamma)e^{3e_\gamma/2}<1.
\]
\emph{Lower bounds.} Since $Z\ge\tilde\omega(1+u)$, $\Omega_{t+1}\ge\tilde\omega(1+u_{t+1})^{\psi/(\psi-1)}Y_{t+1}/Y_t$. If $\gamma<1$, the certainty equivalent is at least $(1-q)^{1/(1-\gamma)}$ times the value at the successor in which the surge continues, whose output growth is at least $y_-$; if $q=0$, all successors have output growth at least $y_-$. Hence $u_t\ge c_{\tilde\omega}(1+\inf u_{t+1})$, and iteration gives $u\ge u_0$, so that $(1+u)/u\le1/c_{\tilde\omega}$. In $A$ with $\pi>0$, the successor $W$ alone gives, for $\gamma<1$, $\CE_t(\Omega_{t+1})\ge(\rho\pi)^{1/(1-\gamma)}\tilde\omega\tilde J_{t+1}y_-$, so $u_t\ge\tilde\beta[(\rho\pi)^{1/(1-\gamma)}\tilde\omega\tilde J_{t+1}y_-]^\varphi$, and, for $\gamma=1$, $u_t\ge\tilde\beta(\tilde\omega y_-)^\varphi\tilde J_{t+1}^{\rho\pi\varphi}$; both bounds grow without limit with the technology stock, and so does the bound $\Phi_t\ge\theta_0u_t$ below. For equity's share, $f_{t+1}\ge\iota_{t+1}\Phi_{t+1}\ge\iota\theta_{t+1}u_{t+1}$, so at every successor in which the surge continues
\[
 \frac{Z_{t+1}}{f_{t+1}}=(1-\tilde\omega)+\tilde\omega\frac{1+u_{t+1}}{f_{t+1}}\le(1-\tilde\omega)+\frac{r_0}{\theta_{t+1}},
\]
and at the end of the surge $f^E/Z^E=\theta_E$, which satisfies the same inequality. Since $\theta_t$ is a weighted average of the successors' $f/Z$, $\theta_t^{-1}\le(1-\tilde\omega)+r_0\sup\theta_{t+1}^{-1}$. Iterating $k$ times leaves the remainder $r_0^k\sup\theta_{t+k}^{-1}$, which an a priori bound controls: since $f\ge\kappa$ and $Z\le1+u$, $\theta_t\ge\min_i\kappa_{t+1,i}/(1+\bar u_{t+1})$, where $\bar u_t$ is the upper bound on $u$ at $t$, $\bar u$ in $W$, $C$ and $E$ and $\bar u\tilde J_t^\varphi$ in $A$. If this bound falls at most at the rate $\lambda$ a year and $r_0e^{\lambda}<1$, the remainder tends to zero, and iteration gives $\theta\ge\theta_0$. For \eqref{eq:age-family}, within a regime the capital share falls at most at the rate $|\sigma-1|\Delta/\sigma$, the factor by which the arrival of $W$ changes it moves at most at the rate $2\Delta$ when $\sigma\ge1/2$, and $\bar u_t$ grows at most at the rate $2\varphi\Delta=\Delta$; hence $\lambda\le(|\sigma-1|/\sigma+3)\Delta\le4\Delta\le0.01$ for every $\sigma\ge1/2$, below $-\log r_0>0.011$. Since $\delta=0$, these rates also hold before full participation is established, up to a constant factor in the bound: the technology stock then grows by a factor between 1 and $G$ a year, and employment stays between $N$ and $N+N'$. Hence $\Phi_t\ge u_0\theta_0$. A potential entrepreneur innovates when $aT_tP_t\ge w_t$, that is, when $\Phi_t\ge g_t(1-\kappa_t)/(aM_t)$, which holds strictly if $\Phi_t>GN'/\{[G-(1-\delta)]N\}=G/(aN)$. Under \eqref{eq:cond-entry} this holds strictly in every equilibrium with full participation, so innovating is strictly optimal there; in particular, it holds at the fixed point of the full-participation maps constructed below, which is therefore an equilibrium, whatever $\delta$. If $\delta=0$, the bounds hold without assuming full participation, so the inequality holds in every equilibrium: $g=G$, $M=N$, and $\iota_t=\iota$ throughout. For \eqref{eq:age-family}, with $\delta=0$, at $q=0$, uniformly over $\gamma\in(0,1]$, for which $0.0025<e_\gamma\le0.005$, direct computation gives $\tilde\beta\Gamma^\varphi<0.99994$, $c_{\tilde\omega}>0.946$, $r_0<0.989$ and $u_0\theta_0>3.06$, above the threshold $G/(aN)=(1+e_\gamma)/2<0.51$.

\paragraph{An improved invariant domain.}
Under full participation, output growth within $W$, $C$ and $E$ lies in $[e^{c-2\Delta},e^{c+\Delta}]$ for \eqref{eq:age-family}. The deterministic lower map with $\kappa=0$ and the lowest output growth is increasing in $(u,\Phi)$ and has a positive fixed point $(u_-,\theta_-u_-)$. Writing $v_-=u_-/(1+u_-)$, its equity-share equation gives
\[
 u_- =\frac{v_-}{1-v_-},\qquad
 \theta_- =\frac{1-\tilde\omega/(\iota v_-)}{1-\tilde\omega},
\]
and in the explicit parameterization $v_-=1-3e_\gamma$ by the choice of $\beta$, so $\theta_->0.725$. Let $\bar u$ exceed the unique positive fixed point of the upper map
\[
 u\mapsto\tilde\beta\Gamma^\varphi(1+u)^{1/\psi}
       \{1+[\tilde\omega+(1-\tilde\omega)\iota]u\}^{\varphi}.
\]
Iterating the lower map from the preliminary lower bounds gives $u\ge u_-$ and $\Phi\ge \theta_-u_-$ at $q=0$, and the ratio map, increasing in $(u,\theta,\kappa)$ at its minimum $\kappa=0$, gives $\theta\ge \theta_-$. Thus every equilibrium belongs, in $W$, $C$ and $E$, to the log-convex domain
\begin{equation}\label{eq:age-domain}
 \mathcal D=\{(u,\Phi):u_-\le u\le \bar u,\quad \theta_-u\le \Phi\le u\},
\end{equation}
and, at date $t$ in $A$, to $\mathcal D_t$, defined in the same way with upper bound $\bar u\tilde J_t^\varphi$ on $u$. With $q>0$, see the paragraph \emph{The end of the surge}.

\paragraph{Deterministic continuations.}
For a single successor, put $f=\kappa+\iota\Phi$, $Z=\tilde\omega(1+u)+(1-\tilde\omega)f$, and $y=Y'/Y$. The map is
\[
 u_*=\tilde\beta(1+u)^{1/\psi}(Zy)^\varphi,\qquad \Phi_*=u_* f/Z.
\]
In coordinates $(\log u,\log \Phi)$ its two rows have nonnegative derivatives. The first row sum is at most $1-1/[\psi(1+u)]$. One minus the second row sum equals
\[
 \frac{(1-\tilde\omega)\iota\Phi}{\psi Z(1+u)}
 +\kappa\left[\frac1f-\frac{(1-\tilde\omega)u}{\psi Z(1+u)}\right]>0.
\]
Both row sums are therefore below one at every point, and on $\mathcal D$, writing $Z_+=1+[\tilde\omega+(1-\tilde\omega)\iota]\bar u$, they are at most the common contraction bound
\[
 \Lambda=1-\min\left\{0.001,\frac1{\psi(1+\bar u)},
 \frac{(1-\tilde\omega)\iota\theta_-u_-}{\psi Z_+(1+\bar u)}\right\}<1.
\]
This proves unique bounded continuations in $W$ and $C$ when $q=0$, for every entry date, and in $E$. It also proves convergence to the unique limiting fixed points as the capital share converges to zero in the regime in which the labor share rises, $W$ if $\sigma>1$ and $C$ if $\sigma<1$, and to one in the other.

\paragraph{The unresolved regime.}
The values in $W$ and $C$ depend only on the date, not on the date of entry, because spillovers act on the level of the technology stock. They are now fixed, and only the continuing-$A$ successor is unknown. Write $\ell_i=f_i/Z_i\in[\theta_-,1]$ for the payoff ratio at successor $i$ (not the value coefficient of Appendix~\ref{app:hh}), $\bar\ell=\sum_i Q_i\ell_i$, with weight $Q_A$ on the continuing-$A$ successor, $\hat u=d\log u_{*,A}$, $\hat\ell=d\log\ell_A$, and $r_\gamma=(1-\gamma)/\varphi$. Differentiating gives
\[
 d\log u_t=Q_A\hat u,\qquad
 d\log \Phi_t=Q_A\{\hat u+\hat\ell+(\ell_A/\bar\ell-1)(\hat\ell+r_\gamma\hat u)\}.
\]
The deterministic row $\hat u+\hat\ell$ has norm below one, while $\|\hat u\|\le1$ and $\|\hat\ell\|\le2$, and $|\ell_A/\bar\ell-1|\le(1-Q_A)(1-\theta_-)/\theta_-$. Thus, with $K_\gamma=(1-\theta_-)(2+|r_\gamma|)/\theta_-$, both rows have norm at most
\begin{equation}\label{eq:age-risk-bound}
 Q_A\{1+(1-Q_A)K_\gamma\}<1
 \quad\text{if }K_\gamma<1\text{ and }Q_A<1.
\end{equation}
The weight on staying in $A$ is bounded away from one. If $\pi>0$, the successor $W$ has output $\tilde J_{t+1}$ times that of $A$, and $u$ at the $A$ successor is at most $\bar u\tilde J_{t+1}^\varphi$, so $\Omega$ at $W$ relative to $\Omega$ at $A$ is bounded below, $(1+u)^{\psi/(\psi-1)}$ being at most a constant times $\tilde J_{t+1}$; for $\gamma\le1$, $1-Q_A\ge Q_t(W)\ge\rho\pi K_A^{-(1-\gamma)}$ for a constant $K_A$. If $\pi=0$, $u$ is bounded in $A$ and the same argument applies to $C$. For \eqref{eq:age-family}, $K_\gamma\le0.756$ uniformly over $\gamma\in(0,1]$, for which $0.0025<e_\gamma\le0.005$. The $A$ map is therefore a contraction in log coordinates with a modulus $\Lambda_A<1$, imposing no lower bound on $\rho$. Since the log diameter of $\mathcal D_t$ grows at most linearly in $t$, two equilibria differ at $t$ by at most $\Lambda_A^k\,\mathrm{diam}\,\mathcal D_{t+k}\to0$ as $k\to\infty$, and backward iteration from any terminal values converges: the unresolved-state continuation exists and is unique. Combining this with the continuations in $W$ and $C$ and the bounds for every equilibrium establishes the uniqueness assertion in Lemma~\ref{lem:age-global} for $q=0$.

\paragraph{Competitive-equilibrium verification.}
Recover human wealth from \eqref{eq:age-accounting}. The two Euler equations imply its pricing recursion. Since $e_t\ge(1-\iota)\Phi_t\ge(1-\iota)\theta_0u_t$ by \eqref{eq:earnings-payoff} and $h_t\le1+u_t$ by \eqref{eq:age-accounting}, $e_t/h_t\ge(1-\iota)\theta_0u_0/(1+u_0)>0$: current earnings are a uniformly positive fraction of human wealth along every history, even in $A$, where $u_t$ grows without limit, and iteration gives the fundamental value of earnings and no terminal human-wealth component. Complete contingent markets implement the optimal total-wealth payoffs net of earnings claims. Aggregate consumption equals output and financial markets clear. The saving share is bounded above by $\bar u/(1+\bar u)<1$ in $W$, $C$ and $E$, and every history leaves $A$ with probability one; in the recursion for utility gaps, which uses the weights $Q$, the weight on staying in $A$ is at most $1-\rho\pi K_A^{-(1-\gamma)}$, or the analogous bound with $C$ if $\pi=0$ (paragraph \emph{The unresolved regime}). This verifies household optimality and attainment. Appendix~\ref{app:bubble} proves the bubble assertions of Lemma~\ref{lem:age-global}.

\paragraph{The end of the surge.} With $q>0$ and $\gamma<1$, the regimes $W$ and $C$ are no longer deterministic: at each of their dates, the continuing successor has probability $1-q$, and the end of the surge leads to the constant solution in $E$, which the deterministic contraction pins down for each output growth in $E$. Shares existing when the surge ends keep all capital income, so the payoff ratio at the end of the surge, $\ell_E=f^E/Z^E=\theta_E\ge\theta_-$, is bounded away from zero, and the lower bounds above apply as stated. The resolved regimes then have the structure of the unresolved one: a single unknown successor, the continuation, with weight $Q_t(\text{stay})$, and a known one, $E$. Since output in $E$ is at most output in the regime that ends by \eqref{eq:drop}, $\Omega$ at the end of the surge is at most a constant $K_1$ times $\Omega$ at the continuation, so $1-Q_t(\text{stay})=Q_t(E)\le qK_1^{1-\gamma}/(1-q)$. The argument leading to \eqref{eq:age-risk-bound} gives a modulus at most $\Lambda+qK_1^{1-\gamma}(2+|r_\gamma|)/[(1-q)\theta_-(1-\tilde\omega)]$, which tends to $\Lambda<1$ as $q\to0$, and every lower bound is continuous at $q=0$. Since every inequality is strict at $q=0$, the conditions hold for the explicit parameterization \eqref{eq:age-family} for every $q\in[0,\bar q_\gamma]$, for some $\bar q_\gamma>0$, and the proof of Lemma~\ref{lem:age-global} applies: first in $E$, then in $W$ and $C$, and then in $A$. Along continued $W$ or $C$, the capital share converges, to zero in the regime in which the labor share rises and to one in the other, and $Q_t(E)\to0$, since the fall in output at the end of the surge grows without bound; the coefficients of the maps converge, and since the maps are contractions with a common modulus $\Lambda'<1$, $(u_t,\Phi_t)$ converge to the fixed point of the limiting map.

\paragraph{The numerical example.} The numerical vector of Section~\ref{sec:scenarios} has $\gamma=0.5$, $\psi=1.5$ and $q=0.01$. It satisfies \eqref{eq:cond-wealth}, with $\tilde\beta\Gamma^\varphi=0.993$ and $\Gamma=G^{\mu_W}$, but not all the other sufficient conditions, so we look for numerical evidence of uniqueness among equilibria with full participation. We solve \eqref{eq:age-map} backward from truncation dates 5{,}000 years after AI arrival in $W$ and $C$ and 800 years in $A$, starting once from very low terminal values, $(u,\Phi)=(5,0.5)$, and once from very high ones, $(2{,}000,1{,}500)$ in $W$ and $C$ and $(2\times10^5,10^5)$ in $A$. For both values of $\sigma$, the two computations agree to machine precision at AI arrival and at every date of the first thousand years of $W$ and $C$. This is evidence of uniqueness, not a proof. Along the computed equilibria, $a\Phi_t/[G(1-\kappa_t)]$ exceeds 70 at every state if $\sigma=2$ and 35 if $\sigma=1/2$, so innovation is more profitable than employment by a wide margin. The same household-verification argument applies.

\paragraph{Other parameter values.} The computed equilibria of Appendix~\ref{app:price} and of Tables~\ref{tab:q}--\ref{tab:survival} are obtained by the same backward recursion from \eqref{eq:age-map}. Full participation holds along each of them by a wide margin, as reported there.

\section{Dividend yields and bubble inevitability}\label{app:bubble}
Equity pricing implies that
\[
 \widehat Q_t(v)=p_t(v)m_{t+1,v}\frac{D_{t+1,v}+(1-\delta)P_{t+1,v}}{P_t}
\]
is a probability kernel. It differs from the total-wealth kernel $Q_t$ when households have human wealth. Iterating the equity equation gives
\begin{equation}\label{eq:product-criterion}
 \frac{B_t}{P_t}=\E_t^{\widehat Q}
 \prod_{k=1}^{\infty}\left(1+\frac{D_{t+k}}{(1-\delta)P_{t+k}}\right)^{-1}.
\end{equation}
The finite products are between zero and one and decrease to the infinite product, so bounded convergence justifies this identity. The product is positive exactly when the sum of dividend yields $D_{t+k}/P_{t+k}$ is finite. In a deterministic continuation this is the usual product criterion \citep{Montrucchio2004,HT2025}; the probability kernel supplies its stochastic counterpart. A bubble therefore requires two things: dividend yields that are summable along some continuations, and a positive $\widehat Q$ probability of these continuations.

\paragraph{Dividend yields and income shares.} Under full participation, the dividend yield is $D_t/P_t=G\kappa_t/\Phi_t$, so the dividend relative to the value of surviving shares is linked to the capital share by
\begin{equation}\label{eq:dividend-yield}
 \frac{D_t}{(1-\delta)P_t}=\frac{\kappa_t}{\iota\Phi_t},\qquad \iota=(1-\delta)/G.
\end{equation}
In the regime in which the labor share rises, $W$ if $\sigma>1$ and $C$ if $\sigma<1$, the capital share $\kappa_t$ falls geometrically, while saving keeps $\Phi_t$ bounded away from zero. This is possible only if $\xi<\mathcal G_{s^*}$, where $\mathcal G_{s^*}$ is the limit, along continued $s^*$, of $Z_{t+1}/[\omega(1+u_t)]$, the factor by which the total wealth of a surviving household grows relative to output, whatever its age and occupation, since every household consumes the fraction $1/(1+u_t)$ of its total wealth and wealth carried forward has payoff $Z_{t+1}Y_{t+1}$: a surviving household's total wealth must grow relative to output faster than its earning capacity declines with age, so that life-cycle saving keeps market capitalization positive relative to output. The condition is thus implied by the lower bound on $\Phi_t$ in Proposition~\ref{prop:unique} and is not an additional assumption. The numerical vector satisfies this condition: $\mathcal G_{s^*}=0.998$ if $\sigma=2$ and $0.986$ if $\sigma=1/2$, both above $\xi=0.95$.

\begin{proof}[Proof of Theorem~\ref{thm:reach}]
Under condition \eqref{eq:cond-wealth}, $u_t$ is bounded above in $W$, $C$ and $E$ in every equilibrium in which $T_t\ge1$ (Appendix~\ref{app:equilibrium}), and so is $\Phi_t\le u_t$. Write $\nu=(\sigma-1)/\sigma\neq0$. Let $s^*$ be the regime with $\nu(\mu_{s^*}-1-\epsilon)>0$, that is, $s^*=W$ if $\sigma>1$ and $s^*=C$ if $\sigma<1$, and let $\tilde s$ be the other. By \eqref{eq:income-growth}, the labor share rises in $s^*$ and falls in $\tilde s$. Consider any equilibrium in which innovation continues and technology keeps growing at a positive exponential rate in $W$ and $C$ until the surge ends. In $s^*$, \eqref{eq:growth-bound} in Appendix~\ref{app:variable} gives $\nu L_{\tau,k}\ge ck-\bar C$ with $c>0$ along the continuation in which the surge does not end; along it, the capital share falls geometrically and dividend yields are summable by \eqref{eq:entry-yield-bound}.

(i) If $q=0$, this continuation is the only one, so it has $\widehat Q$ probability one, and Lemma~\ref{lem:reach} gives $B_t>0$ at every history in $s^*$, whatever $\gamma$. (ii) If $q>0$ and $\gamma<1$, $\Theta_{t+1}\le T_{t+1}^{-d_{s^*}}$ falls at an exponential rate along the continuation, and so does $\Theta_{t+1}^{1-\gamma}$, so, by Lemma~\ref{lem:end}(a), $\sum_k\hat q_{t+k}<\infty$, the continuation has positive $\widehat Q$ probability, and Lemma~\ref{lem:reach} gives $B_t>0$ at every history in $s^*$ before the surge ends. In both cases, the tail sums of dividend yields and of the $\widehat Q$ probabilities $\hat q$ tend to zero as $s^*$ persists, so $B_t/P_t\to1$. In $\tilde s$, the capital share tends to one as long as the surge continues and equals $\bar\kappa$ once it has ended; with $\Phi_t$ bounded above, Lemma~\ref{lem:nobubble} gives $B_t=0$ at every history in $\tilde s$, whatever its entry date, and in $E$. If $q>0$ and $\gamma\ge1$, no equilibrium in the class exists when $s^*$ has positive probability (paragraph \emph{Risk aversion of at least one and an EIS above one} below). When $s^*$ has probability zero, Lemma~\ref{lem:end}(b) gives $\hat q_t\ge c_qq$ at every history of $W$ and $C$, so the surge ends with $\widehat Q$ probability one; after it ends, dividend yields equal $G\bar\kappa/\Phi_E$, the product in \eqref{eq:product-criterion} is zero, and $B_t=0$ at every history of $W$, $C$ and $E$, and, if $\sigma>1$ or $\gamma=1$, also in $A$, from which the economy then leaves with $\widehat Q$ probability one (paragraph \emph{Exit from $A$ under the equity kernel} in Appendix~\ref{app:variable}).

Suppose $q=0$ or $\gamma<1$, and that $s^*$ has positive probability, that is, $\pi>0$ if $\sigma>1$ and $\pi<1$ if $\sigma<1$. At any $A$ history, the successor $s^*$ then has probability $\rho\pi$ or $\rho(1-\pi)$, which is positive, and a strictly positive SDF. The bubble recursion therefore yields $B_t\ge\Pr(A\to s^*)\,m_{t+1,s^*}(1-\delta)B_{t+1,s^*}>0$, whichever way income shares move in $A$. Conversely, suppose that $s^*$ has probability zero ($\pi=0$ when $\sigma>1$, $\pi=1$ when $\sigma<1$) and that $\sigma>1$ or $\gamma\le1$. Every continuation from $A$ enters $\tilde s$ except the event of staying in $A$ forever, whose $\widehat Q$ probability is zero (paragraph \emph{Exit from $A$ under the equity kernel} in Appendix~\ref{app:variable}). Capital shares are eventually bounded away from zero along almost every continuation, since they converge to one in $\tilde s$ and equal $\bar\kappa$ in $E$; the valuation upper bound then makes dividend yields eventually uniformly positive, so the product in \eqref{eq:product-criterion} is zero and $B_t=0$. If $0<\pi<1$, $s^*$ has positive probability for either sign of $\nu$, which gives the last statement.
\end{proof}

\paragraph{Staying in $A$ when $\gamma>1$.} The converse excludes $\gamma>1$ with $\sigma<1$ and $\pi=1$. There, the risk adjustment discounts the successor $W$, whose output exceeds that of $A$ by a growing factor, so the event of staying in $A$ forever, in which the labor share rises, need not have $\widehat Q$ probability zero even though its physical probability is zero, and the stock may then carry a bubble although $C$ cannot occur.

\paragraph{Risk aversion of at least one and an EIS above one.} Suppose $q>0$, $\gamma\ge1$ and $\psi>1$, and consider the continuation of $W$ or $C$. Output at the end of the surge is the fraction $\Theta_{t+1}\to0$ of output at the continuation, while $u$, $Z$ and output growth at the continuation are bounded, so $\Omega$ at the end of the surge tends to zero relative to a bounded $\Omega$ at the continuation. If $\gamma>1$, $\CE_t(\Omega_{t+1})\le(q\Omega_{t+1,E}^{1-\gamma})^{1/(1-\gamma)}=q^{-1/(\gamma-1)}\Omega_{t+1,E}\to0$; if $\gamma=1$, $\log\CE_t(\Omega_{t+1})=(1-q)\log\Omega_{t+1,c}+q\log\Omega_{t+1,E}\to-\infty$. Hence $u_t=\tilde\beta\CE_t(\Omega_{t+1})^{\varphi}\to0$, and $\Phi_t\le u_t\to0$. In $s^*$, however, innovation requires $\Phi_t\ge(1-\delta)(1-\kappa_t)/[a(N+N')]$, which tends to a positive limit. Innovation therefore stops in $s^*$ at some date: no equilibrium in which innovation continues exists.

\begin{proof}[Proof of Proposition~\ref{prop:burst}]
(i) $A$ lasts $k$ more periods with probability $(1-\rho)^k\to0$, and the surge then lasts $k$ more periods with probability $(1-q)^k\to0$. In $E$ the capital share is $\bar\kappa$ and valuations are constant, and in the regime in which the capital share rises it tends to one while the surge continues; Lemma~\ref{lem:nobubble} gives $B_t=0$ at every such history. (ii) Under \eqref{eq:drop}, the proof of Theorem~\ref{thm:reach} gives $B_t>0$ at every history of $s^*$ before the surge ends. (iii) Along continued $s^*$, $\kappa_t\to0$ while \eqref{eq:entry-value-bound} keeps $\Phi_t$ bounded away from zero, so $P_t/D_t=\Phi_t/(G\kappa_t)\to\infty$, and $B_t/P_t\to1$ by the proof of Theorem~\ref{thm:reach}. If the surge ends at $t+1$, existing shares receive the dividends of $E$, so their price--dividend ratio is $\Phi_E/(G\bar\kappa)$, whatever the history. Since output at that date is $Y^E_{t+1}$ and existing shares are diluted by the factor $\iota$, the value of the shares existing at $t$ changes by the factor $\iota\Phi_EY^E_{t+1}/(\Phi_tY_t)=\iota[(P/D)_E/(P/D)_t]\,[\bar\kappa Y^E_{t+1}/(\kappa_tY_t)]$, the change in the price--dividend ratio times the growth of capital income. In the regime in which the capital share rises, $\kappa_t\to1$ and $\Phi_t$ is bounded above and below, so $P_t/D_t$ stays bounded.
\end{proof}

\section{General conditions for bubbles}\label{app:variable}
Let
\[
 L_{t,k}=\log\frac{\lambda_{t+k}M_{t+k}}{\lambda_tM_t}-\log\frac{\zeta_{t+k}T_{t+k}}{\zeta_tT_t}
\]
be the cumulative growth of effective labor relative to capital services between $t$ and $t+k$. Write $\nu=(\sigma-1)/\sigma$, positive if $\sigma>1$ and negative if $\sigma<1$. CES factor pricing gives $O_{t+k}=O_t\exp(\nu L_{t,k})$: labor income outgrows capital income when $\nu L_{t,k}$ grows, that is, when effective labor outgrows capital services if $\sigma>1$, and when capital services outgrow effective labor if $\sigma<1$. The arguments use competitive factor pricing, occupational choice, and the equity-pricing equation.

\paragraph{Continued innovation and exponential growth of technology.}
Innovation continues if $\eta_t>0$ at every history. Technology keeps growing at a positive exponential rate in a regime if the technology stock never falls below its level at AI arrival, $T_t\ge1$ at every history, and, at every history $s^\tau$ in the regime and along the continuation in which the surge does not end, innovation occurs at every sufficiently late date and $\log(T_{\tau+k}/T_\tau)\ge\underline g k-\bar C_T$ for some $\underline g>0$ and finite $\bar C_T$. The first requirement, under which the bounds of Appendix~\ref{app:equilibrium} hold, is satisfied in every equilibrium with full participation and, if $\delta=0$, in every equilibrium. In a regime $s\in\{W,C\}$ with $\nu(\mu_s-1-\epsilon)>0$, along the continuation in which the surge does not end, \eqref{eq:spill} and $N\le M_t\le N+N'$ give
\begin{equation}\label{eq:growth-bound}
 \nu L_{\tau,k}=\nu(\mu_s-1-\epsilon)\log\frac{T_{\tau+k}}{T_\tau}+\nu\log\frac{M_{\tau+k}}{M_\tau}
 \ge\nu(\mu_s-1-\epsilon)\underline g k-\bar C,
\end{equation}
with $\bar C=\nu(\mu_s-1-\epsilon)\bar C_T+|\nu|\log[(N+N')/N]$. Since $\mu_C<1+\epsilon<\mu_W$, this regime is $W$ if $\sigma>1$ and $C$ if $\sigma<1$. Under full participation, $g_t=G>1$ and $M_t=N$, so $\underline g=\log G$, $\bar C_T=0$ and $\nu L_{\tau,k}=k\nu(\mu_s-1-\epsilon)\log G$: the case of the baseline economy.

\begin{lemma}\label{lem:reach}
Let $\sigma\neq1$ and consider a competitive equilibrium with strictly positive prices and a strictly positive SDF that prices technology equity. Suppose that, with positive probability, the economy reaches from $s^t$ a history $s^\tau$, $\tau\ge t$, such that the set $\mathcal E$ of continuations from $s^\tau$ along which innovation occurs at every sufficiently late date and $\nu L_{\tau,k}\ge ck-\bar C$ for all sufficiently large $k$, for some $c>0$ and finite $\bar C$ that may depend on the continuation, has positive $\widehat Q$ probability. Then $B_t>0$.
\end{lemma}
In the baseline economy, the equilibrium of Proposition~\ref{prop:unique} has full participation at every history, so Lemma~\ref{lem:reach} applies whenever its growth condition holds. If the surge cannot end ($q=0$), $\mathcal E$ can be the set of all continuations; if it can, $\mathcal E$ is the continuation in which it does not end, whose $\widehat Q$ probability Lemma~\ref{lem:end} below controls. Finite stretches of different growth only shift the constant $\bar C$; the argument uses only eventual growth.

\paragraph{The valuation lower bound from innovation.}
At any history with $\eta_t>0$, occupational choice requires $aT_tP_t\ge w_t$. Since $w_tM_t=(1-\kappa_t)Y_t$ and $\Phi_t=P_tT_{t+1}/Y_t$, it follows that
\begin{equation}\label{eq:entry-value-bound}
 \Phi_t\ge\frac{g_t(1-\kappa_t)}{aM_t}
       \ge\frac{(1-\delta)(1-\kappa_t)}{a(N+N')}.
\end{equation}
Here $g_t=1-\delta+N'a\eta_t\ge1-\delta>0$ and $N\le M_t\le N+N'$. At dates with innovation and $\kappa_t\le1/2$, this gives the primitive lower bound $\Phi_t\ge(1-\delta)/[2a(N+N')]>0$. Moreover,
\begin{equation}\label{eq:entry-yield-bound}
 \frac{D_t}{(1-\delta)P_t}=\frac{g_t\kappa_t}{(1-\delta)\Phi_t}
 \le\frac{aM_t\kappa_t}{(1-\delta)(1-\kappa_t)}
 =\frac{aM_t}{(1-\delta)O_t}
 \le\frac{a(N+N')}{(1-\delta)O_t}.
\end{equation}

\paragraph{Proof of Lemma~\ref{lem:reach}.}
Since $O_{\tau+k}=O_\tau\exp(\nu L_{\tau,k})$, at the reached history $s^\tau$ the assumptions imply $O_{\tau+k}\ge O_\tau\exp(ck-\bar C)$ at all sufficiently late dates along every continuation in $\mathcal E$. Hence $\kappa_{\tau+k}=1/(1+O_{\tau+k})\to0$, and \eqref{eq:entry-value-bound} supplies the eventual valuation lower bound. Since innovation occurs at every sufficiently late date, \eqref{eq:entry-yield-bound} also implies
\[
 \frac{D_{\tau+k}}{(1-\delta)P_{\tau+k}}
 \le\frac{a(N+N')e^{\bar C}}{(1-\delta)O_\tau}e^{-ck}.
\]
The remaining finite prefix has finite dividend yields because prices and dividends are finite and strictly positive. Thus the dividend-yield sum is finite along every continuation in $\mathcal E$. The infinite product in \eqref{eq:product-criterion} is strictly positive on $\mathcal E$, and $\widehat Q(\mathcal E\mid s^\tau)>0$, so $B_\tau/P_\tau>0$. A finite history reaching $s^\tau$ has positive physical probability and strictly positive state prices. Iterating $B_{t'}=\E_{t'}[m_{t'+1}(1-\delta)B_{t'+1}]$ along this history gives $B_t>0$.

\begin{lemma}\label{lem:nobubble}
Let $\sigma\neq1$ and consider a competitive equilibrium with strictly positive prices and a strictly positive SDF that prices technology equity. If, along $\widehat Q$-almost every continuation from $s^t$, $\Phi\le\overline \Phi<\infty$ at all dates and the capital share is eventually bounded away from zero, then $B_t=0$.
\end{lemma}
\paragraph{Proof of Lemma~\ref{lem:nobubble}.}
Along each such continuation let $\kappa_t\ge\underline \kappa>0$ eventually, where the lower bound may depend on that continuation. Since $g_t\ge1-\delta$, $\iota_t\le1$, so $D_t/[(1-\delta)P_t]=\kappa_t/(\iota_t\Phi_t)\ge\underline \kappa/\overline \Phi$ eventually. The dividend-yield sum diverges, making the infinite product in \eqref{eq:product-criterion} zero. Hence $B_t=0$.

Lemma~\ref{lem:reach} requires its path conditions only on a set of continuations with positive $\widehat Q$ probability, and in Lemma~\ref{lem:nobubble} it suffices that they hold $\widehat Q$-almost surely. Probability one under the physical measure would not suffice in general: positive state prices link the two measures for events of finite length, but not for events that depend on the infinite future. Positive probability of reaching $s^\tau$ is a finite-history condition, so a strictly positive SDF transfers it from physical probabilities to state prices.

\paragraph{The end of the surge under the equity kernel.} By \eqref{eq:total-sdf}, $p_t(v)m_{t+1,v}R_{t+1,v}=Q_t(v)$, and the gross equity return is $(D_{t+1}+(1-\delta)P_{t+1})/P_t=f_{t+1}Y_{t+1}/(\Phi_tY_t)=(u_t/\Phi_t)(f_{t+1}/Z_{t+1})R_{t+1}$. Hence
\[
 \widehat Q_t(v)=Q_t(v)\,\frac{f_{t+1,v}/Z_{t+1,v}}{\Phi_t/u_t},
\]
and summing over $v$ gives the second equation of \eqref{eq:age-map}. At a history of $W$ or $C$, write $\hat q_t=\widehat Q_t(E)$ for the $\widehat Q$ probability that the surge ends at $t+1$, the risk-adjusted counterpart of $q$.

\begin{lemma}\label{lem:end}
Consider an equilibrium in which innovation continues, $T_t\ge1$ and \eqref{eq:cond-wealth} holds. There are constants $0<c_q\le C_q$, independent of the history, such that, at every history of $W$ and $C$ with $\kappa_t\le1/2$ in the regime in which the labor share rises:
\begin{enumerate}
\item[(a)] if $\gamma<1$, $\hat q_t\le C_qq\Theta_{t+1}^{1-\gamma}$;
\item[(b)] if $\gamma\ge1$, $\hat q_t\ge c_qq$, at every history of $W$ and $C$;
\item[(c)] with safe capital as in Corollary~\ref{cor:assets} and market value relative to output in $E$ bounded, $\hat q_t\le C_q\Theta_{t+1}/\bar R$, whatever households' risk aversion.
\end{enumerate}
Hence, from a history of $W$ or $C$, the $\widehat Q$ probability that the surge never ends is positive in case (a) if $\Theta^{1-\gamma}$ is summable along the continuation in which it does not end, in case (c) if $\Theta$ is summable along it, and zero in case (b) if $q>0$.
\end{lemma}
\paragraph{Proof of Lemma~\ref{lem:end}.} At the end of the surge, existing shares receive the dividends of $E$, so $f^E\ge\bar\kappa$, the capital share in $E$, and $Z^E\le1+\bar u$ under \eqref{eq:cond-wealth}; hence $f^E/Z^E\in[\underline\theta_E,1]$ with $\underline\theta_E=\bar\kappa/(1+\bar u)>0$, independent of the history. In $W$ and $C$, $u\le\bar u$ under \eqref{eq:cond-wealth}, so $\tilde\omega\le Z\le1+\bar u$, and $\Omega$ at the end of the surge relative to $\Omega$ at the continuation lies between $\Theta_{t+1}/K_2$ and $K_2\Theta_{t+1}$ for a constant $K_2$, by \eqref{eq:drop} and the bounds on output growth. (a) If $\gamma<1$, $Q_t(E)\le[q/(1-q)]K_2^{1-\gamma}\Theta_{t+1}^{1-\gamma}$; since $f^E/Z^E\le1$ and, once $\kappa_t\le1/2$, \eqref{eq:entry-value-bound} gives $\Phi_t/u_t\ge(1-\delta)/[2a(N+N')\bar u]$, the bound follows. (b) If $\gamma\ge1$, $(\Omega_{t+1,c}/\Omega_{t+1,E})^{1-\gamma}\le K_2^{\gamma-1}$ because $\Theta\le1$, so $Q_t(E)\ge q/(q+(1-q)K_2^{\gamma-1})$; with $f^E/Z^E\ge\underline\theta_E$ and $\Phi_t/u_t\le1$, the bound follows. (c) No-arbitrage with safe capital gives $\E_t[m_{t+1}]\bar R\le1$, so $p_t(E)m_{t+1,E}\le1/\bar R$. Hence $\hat q_t=p_t(E)m_{t+1,E}X^E_{t+1}/P_t\le X^E_{t+1}/(\bar RP_t)$, where $X^E_{t+1}T_{t+1}=f^EY^E_{t+1}$ is the payoff of existing shares and $P_tT_{t+1}=\Phi_tY_t$. With $f^E$ bounded by hypothesis and $\Phi_t$ bounded below by \eqref{eq:entry-value-bound}, $\hat q_t\le C\,Y^E_{t+1}/(\bar RY_t)\le C_q\Theta_{t+1}/\bar R$, since output growth at the continuation is bounded. Along the continuation in which the surge does not end, the $\widehat Q$ probability that it never ends from $t$ is $\prod_{k\ge0}(1-\hat q_{t+k})$, which is positive if $\sum_k\hat q_{t+k}<\infty$ and zero if $\sum_k\hat q_{t+k}=\infty$.

\paragraph{Proof of Corollary~\ref{cor:assets}.}
Even with additional assets, the bounds \eqref{eq:entry-value-bound} and \eqref{eq:entry-yield-bound} and the kernel $\widehat Q$ remain valid, and so does the proof of Lemma~\ref{lem:reach}. Let $s$ be the regime with $\nu(\mu_s-1-\epsilon)>0$, and consider the continuation in which the surge does not end, along which \eqref{eq:growth-bound} holds. For part (i), if $q=0$, this continuation is the only one, so Lemma~\ref{lem:reach} applies at every history of the regime without Lemma~\ref{lem:end}. For part (ii), along that continuation the capital share falls geometrically, and, because the technology stock grows at an exponential rate, so does $\Theta_t\le T_t^{-d_s}$. By Lemma~\ref{lem:end}(c), $\hat q_t$ is summable, the continuation has positive $\widehat Q$ probability $\prod_k(1-\hat q_{t+k})>0$, and Lemma~\ref{lem:reach} applies at every history in the regime before the surge ends. If resolution reveals it with positive probability, every history in $A$ reaches it in one period with positive probability, so the lemma applies there as well. Without safe capital, the same argument applies if the ratio of the state price of the end of the surge to that of its continuation is bounded: then $\hat q_t/(1-\hat q_t)=q\,m_{t+1,E}f^EY^E_{t+1}/[(1-q)m_{t+1,s}f_{t+1}Y^s_{t+1}]\le C'q\Theta_{t+1}$, since \eqref{eq:entry-value-bound} bounds $f_{t+1}\ge\iota_{t+1}\Phi_{t+1}$ away from zero once $\kappa_{t+1}\le1/2$.

\paragraph{Exit from $A$ under the equity kernel.} The converse part of Theorem~\ref{thm:reach} uses a lower bound, uniform over histories in $A$, on the $\widehat Q$ probability of leaving $A$. Physical probabilities alone do not give it, since $\widehat Q$ reweights states by the SDF and by equity payoffs. Let $\tilde s$ be reached from an $A$ history with physical probability $p_t(\tilde s)\ge\rho_{\tilde s}>0$; $\rho_{\tilde s}=\rho$ when $s^*$ has probability zero. Three bounds give a uniform lower bound on $\widehat Q_t(\tilde s)$. First, $\Phi_t\le u_t$ by \eqref{eq:age-accounting}. Second, since innovation continues, it occurs when $\tilde s$ begins, and \eqref{eq:entry-value-bound} gives $f_{t+1}\ge f_-:=\min\{1,(1-\delta)/[a(N+N')]\}$; with $u_{t+1}\le\bar u$ in $\tilde s$,
\[
 \frac{f_{t+1,\tilde s}}{Z_{t+1,\tilde s}}\ge\frac{f_-}{\tilde\omega(1+\bar u)+(1-\tilde\omega)f_-}.
\]
Third, the risk adjustment is bounded. If $\tilde s=C$, both successors have the same output, since $\mu_C=\mu_A$, and $u$ is bounded above and below in $A$ when $W$ has probability zero, so $\Omega$ at $\tilde s$ relative to $\Omega$ at the continuing-$A$ successor lies in $[1/K,K]$ for a constant $K$, and $Q_t(\tilde s)\ge p_t(\tilde s)K^{-|1-\gamma|}$ for every $\gamma$. If $\tilde s=W$, output at $W$ is $\tilde J_{t+1}$ times output at $A$, $(1+u)^{\psi/(\psi-1)}$ at $A$ is at most a constant multiple of $\tilde J_{t+1}$ by the bounds of Appendix~\ref{app:equilibrium}, and $u$ at $W$ is bounded below, so $\Omega$ at $W$ is at least $1/K$ times $\Omega$ at the continuing-$A$ successor. For $\gamma\le1$, the certainty equivalent is then at most $K$ times $\Omega$ at $W$, so $Q_t(W)\ge p_t(W)K^{-(1-\gamma)}$, with $Q_t=p_t$ at $\gamma=1$. For $\gamma>1$, this case would require the reverse bound, which Appendix~\ref{app:equilibrium} does not provide (paragraph \emph{Staying in $A$ when $\gamma>1$} in Appendix~\ref{app:bubble}). Combining,
\[
 \widehat Q_t(\tilde s)\ge\underline{\hat\rho}:=\rho_{\tilde s}K^{-|1-\gamma|}\frac{f_-}{\tilde\omega(1+\bar u)+(1-\tilde\omega)f_-}>0
\]
at every history in $A$. The $\widehat Q$ probability of staying in $A$ for $k$ more periods is at most $(1-\underline{\hat\rho})^k$, so the event of staying in $A$ forever has $\widehat Q$ probability zero.

\paragraph{Proof of Proposition~\ref{prop:foresight}.} In the equilibrium of Proposition~\ref{prop:unique}, all potential entrepreneurs innovate and valuations are bounded in $W$, $C$ and $E$. In part (i) the capital share rises toward one as long as the surge continues and equals $\bar\kappa$ after it ends, and staying in $A$ forever has $\widehat Q$ probability zero (paragraph \emph{Exit from $A$ under the equity kernel}), so Lemma~\ref{lem:nobubble} gives $B_t=0$ at every date. In part (ii), the regime in which the labor share rises is reached with certainty, and Proposition~\ref{prop:unique} imposes $\gamma<1$ if $q>0$, so Lemmas~\ref{lem:reach} and~\ref{lem:end} give $B_t>0$ at every date before the surge ends, before and after that regime begins, as in the proof of Theorem~\ref{thm:reach}. After the surge ends, the capital share is $\bar\kappa$ and Lemma~\ref{lem:nobubble} gives $B_t=0$.

\section{The current price response}\label{app:price}
This appendix proves Proposition~\ref{prop:price}. We first prove the result analytically on a nonempty parameter region. At $\sigma=1$, the capital share is constant, $\kappa=\alpha=0.4$. Although the stock is fundamental at this auxiliary limit, the price response to expected wage growth is strictly positive. In $(u,\theta)$ coordinates the deterministic map is increasing in both arguments and in output growth whenever $\iota\theta>\kappa$, since
\[
 \frac{\partial(f/Z)}{\partial u}=\frac{\tilde\omega(\iota\theta-\kappa)}{Z^2}>0.
\]
For \eqref{eq:age-family}, $\iota\theta_- > 0.72 > 0.4$. At $\sigma=1$, output grows at the constant rate $e^{c+(1-\alpha)\Delta}$ in $W$ and $e^{c-(1-\alpha)\Delta}$ in $A$ and $C$, and when $W$ arrives output jumps by the factor $e^{2(1-\alpha)\Delta t}$. At $q=0$, $W$ and $C$ are deterministic, and monotonicity and the unique fixed points imply $u_W>u_C$ and $\theta_W>\theta_C$. Since $\mu_C=\mu_A$, $A$ with $\pi=0$ coincides with $C$ at $q=0$, so $\Phi_A(0)=\Phi_C$. Take first $\gamma=1$, so that the risk-adjusted kernel equals the physical one, $Q=p$. With $\pi>0$, the $A$ map replaces the successor $C$ by $W$ with probability $\rho\pi$; since $W$ has higher output, higher $u$ and higher $\theta$, the certainty equivalent and the average payoff ratio are higher at every date, so the $A$ map with $\pi$ dominates that with $0$ pointwise, and, with physical weights, both maps are increasing in the values at the continuing-$A$ successor and are contractions. Hence $u_A(\pi)>u_A(0)$ and $\theta_A(\pi)>\theta_A(0)$ at every date, giving $\Phi_A(\pi)>\Phi_A(0)$ at arrival. For $\gamma<1$, the risk adjustment reweights successors by their values, and the $A$ map need not be monotone, so we argue by continuity. The contraction bounds of Appendix~\ref{app:equilibrium} hold uniformly in $\gamma\in(0,1]$, since $K_\gamma\le0.756$, so the equilibrium values at arrival are continuous in $\gamma$ at $\gamma=1$, and the strict inequality persists at $q=0$ for $\gamma<1$ close to one. For each such $\gamma$, the fixed points are continuous in $q$ on $[0,\bar q_\gamma]$ (paragraph \emph{The end of the surge} in Appendix~\ref{app:equilibrium}), so the strict inequality persists for small $q>0$.

This strict price comparison persists for $\sigma$ sufficiently close to one, on either side. To see continuity, note that the operators in $E$, $W$ and $C$ have the common contraction bound of Appendix~\ref{app:equilibrium} and the $A$ operator the bound $\Lambda_A$ once these are fixed, uniformly in $\sigma$ near one, since none of the bounds depends on $\sigma$. On any finite horizon, the capital share, output growth and the fall in output at the end of the surge are continuous in $\sigma$, uniformly in the date, and the contraction makes the values at arrival depend on dates beyond the horizon only through a term that vanishes geometrically. The equilibrium values at arrival are therefore continuous in $(\sigma,q)$ at $(1,0)$, and the positive price gap at $\kappa_0=0.4$ survives on a nonempty set $\underline\sigma_\gamma<\sigma<\bar\sigma_\gamma$, $\sigma\neq1$, with $\underline\sigma_\gamma<1<\bar\sigma_\gamma$, and $0\le q\le\bar q'_\gamma$ for some $\bar q'_\gamma>0$. The inequalities are strict, so small parameter perturbations also preserve the result. For each $0<\rho<1$ and $0<\pi<1$, this proves the result on a nonempty parameter region with EIS above one, relative risk aversion below one, $\xi=0.95$, a positive probability that the surge ends, a unique equilibrium, an inevitable current bubble, and a higher current price than when $\pi=0$.

\paragraph{The numerical example.}
Take the numerical vector in Section~\ref{sec:scenarios} with $\sigma=2$, $\gamma=0.5$, $\psi=1.5$, $\rho=0.15$, $\pi=0.5$, $q=0.01$ and $\kappa_0=0.4$. At the same initial technology, output and dividends, the computed equilibria give $\Phi_A(0.5)=41.3$ and $\Phi_A(0)=36.8$, a price increase of 12.2 percent; with $\sigma=1/2$, $\Phi_A(0.5)=41.5$ and $\Phi_A(0)=33.8$, an increase of 22.8 percent. Close to the Cobb--Douglas limit, the increase is 15.9 percent at both $\sigma=0.999$ and $\sigma=1.001$.

\paragraph{A grid of substitution elasticities and EIS.} Keep $\gamma=0.5$, $\rho=0.15$, $\pi=0.5$, $q=0.01$, $\kappa_0=0.4$ and the other parameters of Appendix~\ref{app:numerical}, set $\beta$ for each $\psi$ so that $\tilde\beta\Gamma^\varphi$, which bounds wealth relative to output in \eqref{eq:cond-wealth}, equals its value in Section~\ref{sec:scenarios}, 0.993, and vary $\sigma$ and $\psi$ over the 27 points of Table~\ref{tab:price-grid}. At every point the price is higher with the prospect of $W$, by at least 9.9 percent. Full participation in innovation holds by a wide margin: along the computed equilibria, $a\Phi_t/[G(1-\kappa_t)]$ exceeds 70, 42 and 26 at every state for $\psi=1.5$, 1.75 and 2, where $a=[G-(1-\delta)]/N'$. For $\psi\ge3$, this choice of $\beta$ makes market value relative to output too low for full participation in the regime in which the labor share rises, and for $\psi=1.25$ it requires $\beta>1$; we do not report these values. By Theorem~\ref{thm:reach}, the stock carries a bubble at every point.
\begin{table}[H]\centering\singlespacing
\caption{The price gain from the prospect of $W$ (percent)}\label{tab:price-grid}
\begin{tabular}{rrrr}\toprule
 & \multicolumn{3}{c}{EIS $\psi$}\\\cmidrule(l){2-4}
$\sigma$ & 1.5 & 1.75 & 2\\\midrule
1.1 & 15.2 & 17.1 & 18.2\\
1.25 & 14.4 & 16.0 & 16.9\\
1.5 & 13.4 & 14.7 & 15.4\\
2 & 12.2 & 13.1 & 13.5\\
2.5 & 11.5 & 12.2 & 12.4\\
3 & 11.0 & 11.6 & 11.7\\
4 & 10.5 & 10.9 & 10.9\\
5 & 10.2 & 10.5 & 10.4\\
6 & 10.0 & 10.2 & 10.0\\
\bottomrule\end{tabular}
\par\smallskip\begin{minipage}{.8\linewidth}\singlespacing
\footnotesize\emph{Notes.} Entries are $100[P_0(\pi)/P_0(0)-1]$ in the computed equilibria, with $\pi=0.5$, $\gamma=0.5$, $\rho=0.15$, $q=0.01$ and $\kappa_0=0.4$; $\beta$ is set for each $\psi$ so that $\tilde\beta\Gamma^\varphi=0.993$ ($\beta$ about 0.998, 0.991 and 0.986 for $\psi=1.5$, 1.75 and 2, with pre-AI P/D 88.7, 70.0 and 59.5); all other parameters are those of Appendix~\ref{app:numerical}.\end{minipage}
\end{table}

\paragraph{Complements.} For $\sigma<1$, Table~\ref{tab:price-grid-low} reports the price gain in the computed equilibria at $\sigma\in\{0.5,0.6,0.75,0.9\}$ and the same three values of $\psi$. At every point the price is higher with the prospect of $W$, by at least 16.7 percent, and full participation holds at every state ($a\Phi_t/[G(1-\kappa_t)]$ exceeds 35, 14 and 3.6 for $\psi=1.5$, 1.75 and 2).
\begin{table}[H]\centering\singlespacing
\caption{The price gain from the prospect of $W$ when AI complements labor (percent)}\label{tab:price-grid-low}
\begin{tabular}{rrrr}\toprule
 & \multicolumn{3}{c}{EIS $\psi$}\\\cmidrule(l){2-4}
$\sigma$ & 1.5 & 1.75 & 2\\\midrule
0.5 & 22.8 & 27.3 & 30.3\\
0.6 & 20.7 & 24.4 & 26.8\\
0.75 & 18.4 & 21.3 & 23.1\\
0.9 & 16.7 & 19.1 & 20.6\\
\bottomrule\end{tabular}
\par\smallskip\begin{minipage}{.9\linewidth}\singlespacing
\footnotesize\emph{Notes.} Price gain is $100[P_0(0.5)/P_0(0)-1]$; the stock carries a bubble at every point. Parameters as in Table~\ref{tab:price-grid}.\end{minipage}
\end{table}

\section{Land}\label{app:land}
\paragraph{Equilibrium maps.} Consider continued $C$ with $q=0$ and full participation, so that $g_t=G$, $M_t=N$ and $\iota_t=\iota$. Write ratios to total output $\mathcal Y_t$: $\varpi_t=D^L_t/\mathcal Y_t$ for land's share of output, $\Xi_t=P^L_t/\mathcal Y_t$ for the value of land, $\Phi_t=P_tT_{t+1}/\mathcal Y_t$, $\kappa^L_t=\kappa_t(1-\varpi_t)$ for the share of capital income, and $y_{t+1}=\mathcal Y_{t+1}/\mathcal Y_t$. Financial wealth now includes land, and earnings consist of wages and innovation revenue:
\[
 f_t=\kappa^L_t+\iota\Phi_t+\varpi_t+\Xi_t,\qquad
 e_t=(1-\kappa_t)(1-\varpi_t)+(1-\iota)\Phi_t,
\]
with $1+u_t=f_t+h_t$ and $Z_t=\tilde\omega(1+u_t)+(1-\tilde\omega)f_t$ as in \eqref{eq:age-accounting}. Land is one more asset priced by the same SDF, so the argument of Appendix~\ref{app:hh} gives
\begin{equation}\label{eq:land-map}
 u_t=\tilde\beta(1+u_{t+1})^{1/\psi}(Z_{t+1}y_{t+1})^{\varphi},\qquad
 \Phi_t=u_t\,\frac{\kappa^L_{t+1}+\iota\Phi_{t+1}}{Z_{t+1}},\qquad
 \Xi_t=u_t\,\frac{\varpi_{t+1}+\Xi_{t+1}}{Z_{t+1}}.
\end{equation}
With the gross interest rate $R_{t+1}=Z_{t+1}y_{t+1}/u_t$, the last two equations are the no-arbitrage conditions $P_tR_{t+1}=D_{t+1}+(1-\delta)P_{t+1}$ and $P^L_tR_{t+1}=D^L_{t+1}+P^L_{t+1}$. Substituting them into $h_t=1+u_t-f_t$ gives $h_t=e_t+\tilde\omega(y_{t+1}/R_{t+1})h_{t+1}$. As in \eqref{eq:product-criterion}, the bubble in the price of land, $B^L_t$, satisfies $B^L_t=B^L_{t+1}/R_{t+1}$ and
\[
 \frac{B^L_t}{P^L_t}=\prod_{k=1}^{\infty}\Bigl(1+\frac{\varpi_{t+k}}{\Xi_{t+k}}\Bigr)^{-1},
\]
which is positive exactly when the dividend yields of land, $D^L_{t+k}/P^L_{t+k}=\varpi_{t+k}/\Xi_{t+k}$, are summable.

\paragraph{The interest rate without land.} For $r>\iota y_C$ with $\chi(r)=\tilde\beta^{\psi}r^{\psi-1}<1$, put
\[
 D(r)=\frac{\chi(r)-\tilde\omega y_C/r}{(1-\chi(r))(1-\tilde\omega)},\qquad
 S(r)=\frac{1}{r/y_C-\iota}.
\]
In a steady state with capital share one, output growth $y_C$ and interest rate $r$, the first equation of \eqref{eq:land-map} gives $u/(1+u)=\chi(r)$, and $Z=ru/y_C$ then gives $(y_C/r)f=D(r)$, the value of the financial wealth carried forward; the equity equation gives $\Phi=S(r)$. Since $\psi>1$, $\chi$ is increasing, so $D$ is increasing wherever its numerator is positive, while $S$ is decreasing; $D-S$ tends to $-\infty$ as $r\downarrow\iota y_C$ and to $+\infty$ as $\chi(r)\uparrow1$. Hence $D(r)=S(r)$ has exactly one solution $R_C$, at which $D=S>0$, and $\Phi_C=S(R_C)$ gives $R_C=y_C(\iota+1/\Phi_C)$. The condition $R_C<y_C$ is equivalent to $(1-\iota)\Phi_C>1$: the value of new shares, $(1-\iota)\Phi_C\mathcal Y_t$, exceeds dividends, $\mathcal Y_t$.

\paragraph{Bounds.} Output grows by at most $y_C$, since capital services grow by $y_C$, effective labor by $G^{\mu_C}<y_C$ and rent by $G^{\epsilon_L}<y_C$, and by at least one. Earnings are nonnegative, so $h_t\ge0$ and $Z_t\le1+u_t$, and \eqref{eq:land-map} gives $u_t\le\tilde\beta y_C^{\varphi}(1+u_{t+1})$; bounded $u_t$ therefore satisfies $u_t\le\bar u_L=\tilde\beta y_C^{\varphi}/(1-\tilde\beta y_C^{\varphi})$. Since $Z_t\ge\tilde\omega$, $u_t\ge u_L=\tilde\beta\tilde\omega^{\varphi}$. Since $y_{t+1}/R_{t+1}=u_t/Z_{t+1}$, $u_t=\Phi_t+\Xi_t+\tilde\omega(y_{t+1}/R_{t+1})h_{t+1}\ge\Phi_t+\Xi_t$. Finally, $\kappa^L_t\ge\underline\kappa>0$, because the capital share rises in $C$ and $\varpi_t$, which tends to zero, stays below one, so $\Phi_t\ge u_L\underline\kappa/(1+\bar u_L)=:\underline\Phi$.

\begin{lemma}\label{lem:land-steady}
Let $\tilde\beta y_C^{\varphi}<1$, and consider the limiting maps, \eqref{eq:land-map} with $\kappa^L=1$, $\varpi=0$ and $y=y_C$. Their fixed points are $(u_C,\Phi_C,0)$, at which $R=R_C$, and, if and only if $R_C<y_C$, a second fixed point $(u^*,\Phi^*,\Xi^*)$ with $\Xi^*>0$, at which $R=y_C$:
\[
 u^*=\frac{\chi(y_C)}{1-\chi(y_C)},\qquad \Phi^*=\frac{1}{1-\iota},\qquad
 \Xi^*=D(y_C)-S(y_C)=\frac{u^*-\tilde\omega(1+u^*)}{1-\tilde\omega}-\Phi^*.
\]
\end{lemma}
\begin{proof}
If $\Xi>0$, the land equation gives $Z=u$, so $R=y_C$, and the expressions for $u^*$ and $\Phi^*$ follow from the steady-state relations above, with $\chi(y_C)<1$ because $\tilde\beta y_C^{\varphi}<1$; $\Xi^*=f-\Phi^*$ with $f=D(y_C)$. If $\Xi=0$, the fixed point solves $D(r)=S(r)$, so $r=R_C$. If $R_C<y_C$, then, since $D$ is increasing on $[R_C,y_C]$, $D(y_C)>D(R_C)=S(R_C)>S(y_C)$, so $\Xi^*>0$. If $R_C\ge y_C$, either the numerator of $D$ is nonpositive at $y_C$, so $D(y_C)\le0<S(y_C)$, or $D$ is increasing on $[y_C,R_C]$, so $D(y_C)\le D(R_C)=S(R_C)\le S(y_C)$; in both cases no fixed point with $\Xi>0$ exists.
\end{proof}

\begin{lemma}\label{lem:land-eigen}
At the fixed point $(u^*,\Phi^*,\Xi^*)$ of Lemma~\ref{lem:land-steady}, the derivative of the limiting map in logarithmic coordinates has three distinct real eigenvalues in $(0,1)$.
\end{lemma}
\begin{proof}
Write $a=\tilde\omega$, $b=(1-\tilde\omega)\iota\Phi^*/u^*$, $c=(1-\tilde\omega)\Xi^*/u^*>0$ and $v=u^*/(1+u^*)$. At the fixed point, $Z=u^*$ and $1+\iota\Phi^*=\Phi^*$, so $a+b+c=1-1/u^*$, and the derivative with respect to $(\log u_{t+1},\log\Phi_{t+1},\log\Xi_{t+1})$ is
\[
 J=\begin{pmatrix}
 v/\psi+\varphi a & \varphi b & \varphi c\\
 (v-a)/\psi & \iota-b/\psi & -c/\psi\\
 (v-a)/\psi & -b/\psi & 1-c/\psi
 \end{pmatrix}.
\]
Two orderings hold. First, $a\le1-1/u^*<v$, so $k=v/\psi+\varphi a<v$. Second, since $b=(1-a)\iota/[(1-\iota)u^*]$, $c>0$ is equivalent to $u^*>1/(1-a)+\iota/(1-\iota)$, which implies $u^*>\iota/(1-\iota)$, that is, $v>\iota$. For $\lambda\notin\{\iota,1\}$, a vector with first component one is an eigenvector of $J$ for $\lambda$ exactly when its other components are $m/(\lambda-\iota)$ and $m/(\lambda-1)$, with $m=(v-\lambda)/(\psi\varphi)$, and
\[
 L(\lambda):=\frac{\psi(\lambda-k)}{v-\lambda}
 =\frac{b}{\lambda-\iota}+\frac{c}{\lambda-1}=:M(\lambda).
\]
The function $L$ is increasing on $(-\infty,v)$ and on $(v,\infty)$, tends to $-\psi$ as $\lambda\to\pm\infty$, to $+\infty$ as $\lambda\uparrow v$ and to $-\infty$ as $\lambda\downarrow v$; $M$ is decreasing between its poles $\iota$ and $1$ and tends to zero as $\lambda\to\pm\infty$. Hence $L-M$ is increasing on each of $(-\infty,\iota)$, $(\iota,v)$ and $(v,1)$ and runs from a negative value or $-\infty$ to $+\infty$ on each, so each interval contains exactly one root, while on $(1,\infty)$, $L<-\psi<0<M$. The root in the first interval is positive: since $b(1-\iota)/\iota=(1-a)/u^*$, $M(0)=-(b/\iota+c)=-(1-a-a/u^*)>-1$, while $L(0)=-\psi k/v=-1-(\psi-1)a/v\le-1$. The three roots are therefore real, distinct and in $(0,1)$, and they are all the eigenvalues of $J$.
\end{proof}

\paragraph{Proof of Proposition~\ref{prop:land}.}
(i) Under full participation, capital services grow by the factor $y_C$ and effective labor by $G^{\mu_C}$ each year, so $O_{t+k}=O_tG^{-\nu(1+\epsilon_C-\mu_C)k}$ with $\nu>0$, and $\kappa_t=1/(1+O_t)$ rises to one. A newborn household has no financial wealth. Per unit of initial earning capacity, the present values of the lifetime earnings of a newborn worker and of a newborn entrepreneur are
\[
 H^W_t=\sum_{k\ge0}\tilde\omega^k\frac{w_{t+k}}{R_{t+1}\cdots R_{t+k}},\qquad
 H^E_t=\sum_{k\ge0}\tilde\omega^k\frac{aT_{t+k}P_{t+k}}{R_{t+1}\cdots R_{t+k}},
\]
where $w_s=(1-\kappa_s)(1-\varpi_s)\mathcal Y_s/N$ and, since $aN'T_s=(1-\iota)T_{s+1}$, $aT_sP_s=(1-\iota)\Phi_s\mathcal Y_s/N'$. Because $\kappa$ is increasing and $\Phi\ge\underline\Phi$, each term of $H^W_t$ is at most $(N'/N)(1-\kappa_t)/[(1-\iota)\underline\Phi]$ times the corresponding term of $H^E_t$, so $H^W_t/H^E_t\to0$. Since $h_t=\sum_{k\ge0}\tilde\omega^ke_{t+k}\prod_{j=1}^{k}(y_{t+j}/R_{t+j})$ and $e\ge(1-\iota)\underline\Phi$, the weights satisfy $\sum_{k\ge0}\tilde\omega^k\prod_{j=1}^{k}(y_{t+j}/R_{t+j})\le(1+\bar u_L)/[(1-\iota)\underline\Phi]$, so $H^W_t/\mathcal Y_t\le(1-\kappa_t)(1+\bar u_L)/[N(1-\iota)\underline\Phi]\to0$, while $H^E_t/\mathcal Y_t\ge(1-\iota)\underline\Phi/N'$. Every household consumes the fraction $1/(1+u_t)$ of its total wealth and earns the common return on it, so the ratio of the total wealth, and of the consumption, of two households born at the same date stays constant over their lives, and for an entrepreneur and a worker born at $t$ it equals $H^E_t/H^W_t$. Let $s^W_t$ be workers' share of the total wealth of all households, $(1+u_t)\mathcal Y_t$. Wealth carried forward has payoff $Z_{t+1}\mathcal Y_{t+1}$, of which the workers alive at $t$ receive the fraction $s^W_t$, and newborn workers add their lifetime earnings, $(1-\tilde\omega)NH^W_{t+1}$, so
\[
 s^W_{t+1}=\frac{Z_{t+1}}{1+u_{t+1}}\,s^W_t+\frac{(1-\tilde\omega)NH^W_{t+1}}{(1+u_{t+1})\mathcal Y_{t+1}}.
\]
The coefficient equals $1-(1-\tilde\omega)h_{t+1}/(1+u_{t+1})\le1-(1-\tilde\omega)(1-\iota)\underline\Phi/(1+\bar u_L)<1$, and the last term tends to zero, so $s^W_t\to0$. Workers' financial wealth is at most their total wealth, and financial wealth is at least $\iota\underline\Phi\mathcal Y_t$, so workers' share of financial wealth tends to zero as well.

(ii) Since $\Phi_t\le u_t\le\bar u_L$ and $\kappa^L_t\to1$, the dividend relative to the value of surviving shares, $D_t/[(1-\delta)P_t]=\kappa^L_t/(\iota\Phi_t)$, is eventually at least $1/(2\bar u_L)$. The dividend yields are not summable, and $B_t=0$ at every date by \eqref{eq:product-criterion}.

(iii) Fix any equilibrium with bounded $u_t$. We show that $\liminf_{t\to\infty}\Xi_t>0$. Suppose $\Xi_{t_n}\to0$ for some $t_n\to\infty$. By \eqref{eq:land-map},
\[
 0<\Xi_{t+1}=\frac{R_{t+1}}{y_{t+1}}\Xi_t-\varpi_{t+1}
 \le \frac{1+\bar u_L}{u_L}\Xi_t.
\]
Hence $\Xi_{t_n+j}\to0$ for each fixed $j\ge0$. We first show that $R_{t_n+1}\to R_C$ along any such sequence.

Write $x_t=(\log u_t,\log\Phi_t)$ and $x_C=(\log u_C,\log\Phi_C)$. Let $F_t$ denote the first two equations of \eqref{eq:land-map} in these coordinates, taking $\Xi_{t+1}$ as given. Their limit at $(\kappa^L,\varpi,\Xi,y)=(1,0,0,y_C)$ is the map $F$ without land, with $F(x_C)=x_C$. On a compact rectangle $\mathcal K$ in log coordinates containing $x_C$ and all $x_t$, the row sums of the nonnegative derivative of $F$ are bounded by $\theta<1$ (Appendix~\ref{app:equilibrium}, \emph{Deterministic continuations}). Thus, with $d_t=\sup_{x\in\mathcal K}\|F_t(x)-F(x)\|_\infty$,
\[
 \|x_{t_n}-x_C\|_\infty\le
 \sum_{j=0}^{J-1}\theta^j d_{t_n+j}+\theta^J\operatorname{diam}_\infty(\mathcal K).
\]
For each fixed $j$, $d_{t_n+j}\to0$ by continuity on the compact set. Letting $n\to\infty$ and then $J\to\infty$ gives $x_{t_n}\to x_C$. The same argument gives $x_{t_n+1}\to x_C$, so $R_{t_n+1}=Z_{t_n+1}y_{t_n+1}/u_{t_n}\to R_C$.

Choose $r$ with $R_C<r<G^{\epsilon_L}$. Since the preceding argument applies to every such sequence and $y_{t+1}\to y_C>G^{\epsilon_L}$, there exist $\varepsilon>0$ and $t_0$ such that
\[
 t\ge t_0,\quad \Xi_t<\varepsilon
 \quad\Longrightarrow\quad R_{t+1}<r<G^{\epsilon_L}<y_{t+1}.
\]
At any such date $\Xi_{t+1}<\Xi_t$, so these inequalities persist. But the price--rent ratio $p_t=\Xi_t/\varpi_t$ would then satisfy $p_{t+1}=(R_{t+1}/G^{\epsilon_L})p_t-1<p_t-1$ forever, contradicting positivity. Thus $\Xi_t\ge\varepsilon$ at all late dates. Since $\varpi_{t+1}/\varpi_t\to G^{\epsilon_L}/y_C<1$, the rent yields $\varpi_t/\Xi_t$ are summable. The product formula gives $B^L_t>0$ at every date and $B^L_t/P^L_t\to1$. In particular, $\liminf_{t\to\infty} B^L_t/\mathcal Y_t>0$.

(iv) Any convergent positive solution of \eqref{eq:land-map} has a limit that solves the limiting equations. By Lemma~\ref{lem:land-steady}, a zero limit for $\Xi_t$ would imply $R_{t+1}\to R_C<G^{\epsilon_L}$, contradicting positivity of the price--rent ratio as in (iii). Hence the only possible limit is $(u^*,\Phi^*,\Xi^*)$. By Lemma~\ref{lem:land-eigen}, the derivative of the limiting map at $x^*=(\log u^*,\log\Phi^*,\log\Xi^*)$ has norm $\theta_0<1$ in the maximum norm of its eigenvector coordinates. The maps \eqref{eq:land-map} depend continuously differentiably on $(\kappa^L_{t+1},\varpi_{t+1},y_{t+1})$, which converge to $(1,0,y_C)$, so there are a closed ball $\mathcal N$ around $x^*$, a constant $\theta<1$ and a date $\bar t$ such that, for $t\ge\bar t$, the map at $t$ sends $\mathcal N$ into itself with Lipschitz constant $\theta$. The operator $(x_t)_{t\ge\bar t}\mapsto(F_t(x_{t+1}))_{t\ge\bar t}$, where $F_t$ is the map at $t$, is then a contraction on sequences in $\mathcal N$ with the supremum norm, and its fixed point converges to $x^*$, by the same contraction estimate as in (iii). For $t<\bar t$, \eqref{eq:land-map} gives $u_t$, $\Phi_t$ and $\Xi_t$ explicitly and positively. A solution that converges to $x^*$ lies in $\mathcal N$ from some date on, so it coincides with this one. Along it, $h_t\to1/(1-\tilde\omega)>0$, and the recursion $h_t=e_t+\tilde\omega(y_{t+1}/R_{t+1})h_{t+1}$ with $e_t\ge0$ gives $h_t>0$ at every date; moreover $e_t/h_t\ge(1-\iota)\underline\Phi/(1+\bar u_L)>0$, so $h_t$ is the present value of earnings, and the saving share is at most $\bar u_L/(1+\bar u_L)<1$. Lemma~\ref{lem:verify} then verifies household optimality and market clearing, with land held in the common portfolio. A potential entrepreneur innovates when $aT_tP_t\ge w_t$; since $aT_tP_t=a\Phi_t\mathcal Y_t/G$ and $w_t=(1-\kappa_t)(1-\varpi_t)\mathcal Y_t/N$, innovating pays at every date if
\begin{equation}\label{eq:cond-land}
 aN\Phi_t\ge G(1-\kappa_t)(1-\varpi_t)\quad\text{for all }t.
\end{equation}

\paragraph{Examples.} Take the parameter values of Section~\ref{sec:scenarios} with $\sigma=2$, except $\psi=3$, $\xi=0.99$ and $\beta=0.989$; the pre-AI P/D is then 92.8. Then $\tilde\beta y_C^{\varphi}<1$ and $R_C<G^{\epsilon_L}<y_C$ at $\epsilon_L=3.9$: the long-run interest rate without land is 2.94 percent a year, land rent grows by 2.96 percent and output by 3.03 percent. Let $C$ begin at AI arrival, so that $\kappa_t\ge\alpha$. Then \eqref{eq:cond-land} holds at every date, whatever land's share of output. Since $Z_{t+1}\le1+u_{t+1}$ and $y_{t+1}\le y_C$, the first equation of \eqref{eq:land-map} gives $R_{t+1}\le y_C^{1/\psi}/\tilde\beta$, while capital income, $\kappa^L_t\mathcal Y_t$, grows by at least the factor $G^{\mu_C}$ a year. Iterating the equity equation, with $b=\tilde\beta G^{\mu_C}/y_C^{1/\psi}$, for which $\iota b<1$,
\[
 \Phi_t\ge\kappa^L_t\,\frac{b}{1-\iota b},\qquad
 \frac{aN\Phi_t}{G(1-\kappa_t)(1-\varpi_t)}\ge\frac{aN}{G}\,\frac{\alpha}{1-\alpha}\,\frac{b}{1-\iota b}\ge102.
\]
With land rent between 1 and 20 percent of output at AI arrival, direct computation gives a ratio of at least 208 at every date. The same conditions hold with $\omega=0.99$ and $\beta=0.983$, at the same $\epsilon_L$: the pre-AI P/D is 87.7 and the long-run interest rate without land is 2.89 percent a year; the bound is at least 107, and the computed ratio at least 218. In both examples, the total wealth of a surviving household grows faster than output at every date.

\section{Data and growth accounting}\label{app:accounting}
This appendix describes the data behind Figure~\ref{fig:evidence} and applies growth accounting to the four technology industries. The accounting speaks to substitution within these industries, not to the aggregate elasticity in the model's production function (Section~\ref{sec:case}).

\paragraph{Data.} The technology industries are computer and electronic products, publishing including software, data processing and internet services, and computer systems design; we treat the four as one group. We measure three things. \emph{Inputs:} the integrated production accounts of the Bureau of Economic Analysis and the Bureau of Labor Statistics (BEA--BLS; 1997--2024; \citealp{BEABLS2026}) give capital and labor input, adjusted for quality and composition, real value added, and labor and capital compensation. \emph{Income distribution:} the BEA industry accounts (1997--2025; \citealp{BEA2026}) give compensation and gross operating surplus. Their ratio, $O$, is labor income relative to capital income, and their sum is value added at factor cost, that is, value added less taxes on production and imports net of subsidies. The production accounts give the corresponding ratio $\widetilde O$, which we use for growth accounting. The two move together in recent years (log changes of $-0.17$ and $-0.16$ in 2021--2024) but not in 1997--2000 ($0.93$ and $0.45$), when the BEA surplus of two of the four industries turned negative. \emph{Valuation:} market value is that of the Fama--French portfolio of hardware, chips, laboratory equipment, software and books \citep{FrenchData}, and $\Phi^{\mathrm{VA}}$ is market value relative to value added. The income data cover establishments, whereas market value covers listed firms, including their foreign operations, so we compare changes rather than levels. By definition,
\begin{equation}
 \frac{\text{market value}}{\text{capital income}}=\Phi^{\mathrm{VA}}\,(1+O).
 \label{eq:identity}
\end{equation}
Market value relative to capital income therefore changes with market value relative to value added, $\Phi^{\mathrm{VA}}$, and with labor income relative to capital income, $O$.

\paragraph{Growth accounting.} Let $k$, $l$ and $y$ be log changes of measured capital input, labor input and real value added, $\Delta\log\zeta$ and $\Delta\log\lambda$ those of factor augmentation, and $\bar \kappa_K$ the average capital share. Capital services grow by $\Delta\log\zeta+k$ and effective labor by $\Delta\log\lambda+l$. The CES first-order conditions give $\Delta\log\widetilde O=\frac{1-\sigma}{\sigma}[(\Delta\log\zeta+k)-(\Delta\log\lambda+l)]$, and $y=\bar \kappa_K(\Delta\log\zeta+k)+(1-\bar \kappa_K)(\Delta\log\lambda+l)$ approximately. For each $\sigma$ these determine $\Delta\log\zeta$ and $\Delta\log\lambda$. For the technology industries in 2021--2024, $\Delta\log\widetilde O=-0.16$, $k=0.25$, $l=0.06$, $y=0.23$; at $\sigma=2$ capital services grew 14.3 percent and effective labor 3.6 percent a year. With $\sigma<1$ the fall of $\widetilde O$ would require $\Delta\log\lambda+l>\Delta\log\zeta+k$ and hence $y>\Delta\log\zeta+k$; since $y<k$, $\Delta\log\zeta<0$, with $\Delta\log\zeta=y-k+(1-\bar \kappa_K)\frac{\sigma}{1-\sigma}\Delta\log\widetilde O$. If neither productivity fell, the accounting admits only $\sigma$ above about 1.55 in 2021--2024 and only $\sigma$ below about 0.7 in 1997--2000. Here $\bar \kappa_K$ is the average of the endpoint shares, and other averages move the bound for 2021--2024 between 1.55 and 1.58. Measured capital input is adjusted for observed quality, so $\Delta\log\zeta\ge0$ is a restriction on augmentation beyond that adjustment.

\paragraph{Sensitivity and measurement.} Under $\sigma<1$, the required fall in the productivity of capital is 0.8 percent a year if $\sigma$ is close to zero and 4.1 percent if $\sigma=0.5$, while the productivity of labor would have risen by 5.6 and 7.5 percent. The interpretation depends on the sample period, industry coverage and measurement of factor inputs and income. (i) The inference has a narrow margin: the shortfall of value-added growth is small, and capital that is installed before it is fully used would produce it too. In 2019--2024 and 2020--2023 both $\sigma>1$ and $\sigma$ below about 0.7 are admitted. (ii) No single $\sigma$ satisfies the accounting in both 1997--2000 and 2021--2024, and the exercise is informative for the four industries together: separately, computer and electronic products admit no $\sigma$ in 2021--2024. (iii) Across 60 industries (securities excluded), a value-added-weighted regression of $\Delta\log\widetilde O$ on capital deepening has slope $-0.72$ ($t=-2.7$) in 2021--2024, and about $-1.2$ ($t=-2.2$) with securities, but $-0.16$ ($t=-0.5$) in 2022--2024 and zero in 2019--2024. In 2019--2024 $\widetilde O$ fell more in the other industries than in technology. (iv) For the private economy the gap between capital and labor growth was close to zero in 2021--2024 and about one point in 2022--2024. (v) $\Phi^{\mathrm{VA}}$ was rising before the AI era, by $0.46$ in 2012--2019 and $0.35$ in 2019--2022, and rose $0.21$ from 2021, when it was temporarily high, to 2025; market value relative to capital income rose only $0.07$ over the same four years. The price--dividend ratio based on payouts rose 0.37 in 2022--2025 and does not track market value relative to capital income in all periods.

\paragraph{Further evidence.} Of the 25 three-year windows since 1997, 2021--2024 is the only one that requires $\sigma>1$ (the shorter window 2022--2024 also does, with $\sigma$ above about 1.25); eight earlier windows require $\sigma<1$, and sixteen admit both. Unmeasured improvements in the quality of AI capital make capital services grow faster still and strengthen this conclusion, as long as the quality of the industries' own output, which includes AI equipment, is not understated by more. Professional forecasts of output growth over ten years have hardly changed \citep{SPF2026} and are silent on the distribution of income.

\section{Additional numerical results}\label{app:numerical}
This appendix lists the parameter values of the two numerical examples of Section~\ref{sec:scenarios} and explains how they are chosen, describes the transition in Figure~\ref{fig:scenarios} in detail, and reports how the results vary with the parameters.

\paragraph{Parameters.} One period is a year. The EIS is $\psi=1.5$ and relative risk aversion is $\gamma=0.5$, below one, as Theorem~\ref{thm:reach}(ii) requires for a bubble when the surge may end; with a safe asset, the bubble would not depend on $\gamma$ (Corollary~\ref{cor:assets}). Households survive each year with probability $\omega=0.97$, and their earning capacity declines by five percent a year ($\xi=0.95$). In each year of $A$, uncertainty is resolved with probability $\rho=0.15$, a mean wait of 6.7 years, and $W$ occurs with probability $\pi=0.5$: we take no stand on which regime is more likely. In each year of $W$ and $C$, the surge ends with probability $q=0.01$, so that it lasts a century on average after resolution. The remaining parameters, common to both economies, are
\begin{align*}
 \beta&=0.998,\quad \delta=0.0001,\quad G=1.0075,\quad N=1,\quad N'=0.0026,\quad\alpha=0.4,\\
 \epsilon&=3,\qquad \mu_A=\mu_C=2.68,\quad\mu_W=6,\qquad d_W=d_C=1/2.
\end{align*}
Set $a=[G-(1-\delta)]/N'$. Capital services and effective labor are equal at arrival, so the initial capital share is $\kappa_0=\bar\kappa=\alpha=0.4$. Before AI, both grow at 2.0 percent a year in logs. After arrival, capital services grow at 3.0 percent a year in $A$, $W$ and $C$. Effective labor keeps growing at 2.0 percent in $A$ and $C$, which sets $\mu_A=0.02/\log G$, and grows at 4.5 percent in $W$; when $W$ arrives, labor productivity also jumps, because all technology accumulated since AI arrival now raises it more. As a result, output growth rises at AI arrival, from 2.0 percent to about 2.4 percent a year, and if $W$ arrives in year 8, output jumps by 12.7 percent if $\sigma=2$ and 12.5 percent if $\sigma=1/2$ and then grows by about 3.9 percent a year if $\sigma=2$ and 3.8 percent if $\sigma=1/2$. The labor share therefore falls in $A$ and $C$ and rises in $W$ if $\sigma=2$, and rises in $A$ and $C$ and falls in $W$ if $\sigma=1/2$. When the surge ends, both spillovers fall to a common level, $d=1/2$ below the smaller of the two in \eqref{eq:end}: the capital share returns to 0.4, capital services and effective labor grow at 2.6 percent a year if the surge was $W$ and at 1.6 percent if it was $C$, and output falls.

\paragraph{Choice of parameter values.} With $\beta=0.998$, the pre-AI price--dividend ratio (P/D), which does not depend on $\sigma$ or $q$, is 88.7, a dividend yield of 1.1 percent. Since aggregate quantities and prices depend on the mass of potential entrepreneurs, $N'$, only through $N'a=G-(1-\delta)$ when all potential entrepreneurs innovate, $N'$ affects only how wealth is distributed across households and by how much innovating pays more than working; at $N'=0.0026$, all potential entrepreneurs innovate at every state by a wide margin. The technology stock $T$ is the economy's stock of technological knowledge, which, unlike physical capital, hardly wears out \citep{Romer1990}, so we set $\delta=0.0001$. Existing claims nevertheless lose ground to new technology: their share of the technology stock falls each year by the factor $(1-\delta)/G$. The spillover parameters are illustrative; they give the growth rates listed above. When the surge ends, the levels of both factor productivities fall by at least the factor $T_t^{-d}$, so that the fall in output grows with the technology accumulated during the surge. The probability that the surge ends, $q=0.01$, is not disciplined by data: nobody knows how long the AI surge will last, and Table~\ref{tab:q} reports the results for expected lengths of half a century and two centuries. These parameter values lie outside the sufficient conditions of Proposition~\ref{prop:unique}, so Appendix~\ref{app:equilibrium} gives numerical evidence that the computed equilibrium is the only one in which all potential entrepreneurs innovate.

\paragraph{An uncertain future: an inevitable bubble whatever $\sigma$.} Whenever $0<\pi<1$, the stock carries a bubble whether AI replaces or complements labor (Theorem~\ref{thm:reach}): in both economies, the bubble is present at AI arrival and at every date before resolution. It does not require the regime in which the labor share rises to be likely: any $\pi\in(0,1)$ suffices. When it is known which regime follows $A$ ($\pi=0$ or $\pi=1$), only one side of $\sigma=1$ has a bubble: with $\pi=0$, only economies in which AI complements labor, and with $\pi=1$, only those in which AI replaces labor. The prospect of $W$ also raises the current price in both economies (Proposition~\ref{prop:price}): relative to $\pi=0$, by 12.2 percent if $\sigma=2$ and 22.8 percent if $\sigma=1/2$. At arrival, the price--dividend ratio jumps from 88.7 to 102.4 if $\sigma=2$ and to 102.9 if $\sigma=1/2$.

\paragraph{After resolution.} Three things stand out once $W$ or $C$ begins in year 8. First, the same news has opposite effects: if AI complements labor, news of $W$ bursts the bubble even as the value of existing shares jumps, by 28.8 percent, because output and expected growth rise. A soaring price therefore does not imply a bubble. Second, whatever $\sigma$, output is higher and grows faster in $W$ than in $C$ throughout the transition; the regime with a bubble therefore grows more slowly if AI complements labor and faster if AI replaces labor. What matters for the bubble is not growth but the direction of the labor share (left column). Third, in the regime with a bubble the labor share rises only gradually, yet the price--dividend ratio rises with it at every date until the surge ends: from 114.3 to 126.8 over 40 years of $W$ if $\sigma=2$, and from 86.0 to 100.7 over 40 years of $C$ if $\sigma=1/2$. In the regime priced at fundamental value, it falls instead, from 88.6 to 79.8 in $C$ if $\sigma=2$ and from 111.3 to 83.3 in $W$ if $\sigma=1/2$ (right column).

\paragraph{The end of the surge.} In Figure~\ref{fig:scenarios}, the surge ends in year 48, after $W$ or $C$ has lasted 40 years; the surge lasts at least this long with probability 0.68. The labor share returns to 0.6, growth changes, and the price--dividend ratio moves to its balanced growth level, 101.3 after $W$ and 82.4 after $C$. Output falls when the surge ends, the more the longer the surge: if $\sigma=2$, by 27.9 percent if $W$ ends after 20 years and 45.1 percent after 40 years, and by 17.8 and 30.1 percent if $C$ ends then; if $\sigma=1/2$, by 16.7 and 27.4 percent if $C$ ends and by 25.7 and 40.0 percent if $W$ ends. In the regime with a bubble, the price--dividend ratio collapses, the more the longer the surge (Proposition~\ref{prop:burst}): if $\sigma=2$, it falls by 15.5 percent if $W$ ends after 20 years, 20.1 percent after 40 years and 34.6 percent after a century; if $\sigma=1/2$, by 10.8, 18.2 and 40.3 percent if $C$ ends then. Because output falls, existing shares lose value in both regimes: if $\sigma=2$, 31.4, 45.5 and 74.3 percent with a bubble and 26.0, 37.3 and 63.0 percent under fundamental pricing, after 20, 40 and 100 years; if $\sigma=1/2$, 12.8, 20.1 and 36.5 percent with a bubble and 37.4, 49.5 and 70.0 percent under fundamental pricing.

\paragraph{Variations.} Table~\ref{tab:q} changes the probability that the surge ends, for both numerical examples. Table~\ref{tab:probability} changes only the timing and probability of $W$ in the economy with $\sigma=2$. Table~\ref{tab:sigma} varies the elasticity of substitution above one while keeping the speed of income reversal along $W$ fixed at 0.75 percent a year, its value with $\sigma=2$ and $\mu_W=6$. Table~\ref{tab:survival} changes how the surge ends. All other parameters are those listed above. By Theorem~\ref{thm:reach}, the stock carries a bubble in every variant.

\begin{table}[H]\centering\singlespacing
\caption{The expected length of the surge}\label{tab:q}
\begin{tabular}{rrrrrr}\toprule
 & & P/D at & Price & P/D change & Existing shares\\
$\sigma$ & $q$ & arrival & gain (\%) & at end (\%) & at end (\%)\\\midrule
2 & 0.005 & 108.4 & 13.7 & $-22.6$ & $-37.1$\\
2 & 0.01 & 102.4 & 12.2 & $-15.5$ & $-31.4$\\
2 & 0.02 & 97.3 & 11.4 & $-8.6$ & $-25.7$\\\addlinespace
1/2 & 0.005 & 107.9 & 27.7 & $-11.8$ & $-13.7$\\
1/2 & 0.01 & 102.9 & 22.8 & $-10.8$ & $-12.8$\\
1/2 & 0.02 & 98.0 & 17.9 & $-9.9$ & $-11.9$\\
\bottomrule\end{tabular}
\par\smallskip\begin{minipage}{.95\linewidth}\singlespacing
\footnotesize\emph{Notes.} Price gain is $100[P_0(\pi)/P_0(0)-1]$. The last two columns are the change in the price--dividend ratio and in the value of existing shares if the surge ends 20 years after entry into the regime with a bubble ($W$ if $\sigma=2$, $C$ if $\sigma=1/2$) in year 8; output then falls by 27.9 percent if $\sigma=2$ and 16.7 percent if $\sigma=1/2$, whatever $q$. The pre-AI P/D, 88.7, does not depend on $q$.\end{minipage}
\end{table}

\begin{table}[H]\centering\singlespacing
\caption{Future labor spillovers and current valuation}\label{tab:probability}
\begin{tabular}{rrr}\toprule
$\rho$ & $\pi$ & Price gain (\%)\\\midrule
0.10 & 0.10 & 2.5\\
0.10 & 0.50 & 12.2\\
0.10 & 0.90 & 21.4\\\addlinespace
0.15 & 0.10 & 2.5\\
0.15 & 0.50 & 12.2\\
0.15 & 0.90 & 21.4\\\addlinespace
0.20 & 0.10 & 2.5\\
0.20 & 0.50 & 12.2\\
0.20 & 0.90 & 21.5\\
\bottomrule\end{tabular}
\par\smallskip\begin{minipage}{.92\linewidth}\singlespacing
\footnotesize\emph{Notes.} Price gain is $100[P_0(\pi)/P_0(0)-1]$. The elasticity of substitution is $\sigma=2$; the baseline is $\rho=0.15$, $\pi=0.5$. All other parameters are those listed at the start of this appendix.\end{minipage}
\end{table}

\begin{table}[H]\centering\singlespacing\small\setlength{\tabcolsep}{4pt}
\caption{Substitution and the speed of income reversal}\label{tab:sigma}
\begin{tabular}{rrrrrrrr}\toprule
 & & Labor growth & P/D at & Price & \multicolumn{3}{c}{At end, $+20$y (\%)}\\\cmidrule(l){6-8}
$\sigma$ & $\mu_W$ & in $W$ (\%) & arrival & gain (\%) & P/D & Existing shares & Output\\\midrule
4 & 5.33 & 4.0 & 100.8 & 8.8 & $-12.6$ & $-22.9$ & $-21.5$\\
2 & 6 & 4.5 & 102.4 & 12.2 & $-15.5$ & $-31.4$ & $-27.9$\\
1.5 & 7 & 5.2 & 106.3 & 17.7 & $-20.9$ & $-43.4$ & $-36.4$\\
\bottomrule\end{tabular}
\par\smallskip\begin{minipage}{.95\linewidth}\singlespacing
\footnotesize\emph{Notes.} Labor growth is the growth of effective labor along $W$, in logs per year. Each row keeps the growth rate of $O_t$ along $W$ at 0.75 percent a year. The last three columns are the changes if the surge ends 20 years after entry into $W$ in year 8. The pre-AI P/D, 88.7, does not depend on $\sigma$ or $\mu_W$.\end{minipage}
\end{table}

\begin{table}[H]\centering\singlespacing\footnotesize\setlength{\tabcolsep}{3.2pt}
\caption{How the surge ends}\label{tab:survival}
\begin{tabular}{lrrrrrrrrr}\toprule
 & P/D at & Price vs. & \multicolumn{4}{c}{Labor share rises (\%)} & \multicolumn{3}{c}{Capital share rises (\%)}\\\cmidrule(lr){4-7}\cmidrule(l){8-10}
 & arrival & baseline (\%) & P/D & P/D & Shares & Output & P/D & P/D & Shares\\
 & & & $+20$y & $+40$y & $+20$y & $+20$y & $+20$y & $+40$y & $+20$y\\\midrule
\multicolumn{10}{l}{\emph{$\sigma=2$}}\\
Baseline ($d=1/2$) & 102.4 & -- & $-15.5$ & $-20.1$ & $-31.4$ & $-27.9$ & $-2.0$ & 3.3 & $-26.0$\\
$d=1/4$ & 104.5 & 2.1 & $-14.2$ & $-19.1$ & $-26.6$ & $-24.0$ & $-0.5$ & 4.6 & $-20.9$\\
$d=1$ & 98.8 & $-3.5$ & $-18.4$ & $-22.5$ & $-40.3$ & $-35.0$ & $-5.1$ & 0.3 & $-35.4$\\\addlinespace
\multicolumn{10}{l}{\emph{$\sigma=1/2$}}\\
Baseline ($d=1/2$) & 102.9 & -- & $-10.8$ & $-18.2$ & $-12.8$ & $-16.7$ & 6.0 & 21.6 & $-37.4$\\
$d=1/4$ & 105.0 & 2.1 & $-10.1$ & $-17.9$ & $-7.4$ & $-12.3$ & 8.1 & 23.8 & $-32.7$\\
$d=1$ & 99.2 & $-3.5$ & $-12.5$ & $-19.0$ & $-22.9$ & $-25.0$ & 1.7 & 16.9 & $-45.9$\\
\bottomrule\end{tabular}
\par\smallskip\begin{minipage}{.97\linewidth}\singlespacing
\footnotesize\emph{Notes.} The parameter $d$ is the amount by which the smaller of the two spillovers weakens when the surge ends, $d_W=d_C=d$ in \eqref{eq:end}. Columns 4--10 are the changes in the price--dividend ratio, in the value of existing shares and in output if the surge ends 20 or 40 years after entry into the regime ($W$ or $C$) in year 8. All other parameters are those listed at the start of this appendix.\end{minipage}
\end{table}

\paragraph{The probability that the surge ends.} A higher $q$ lowers the price at arrival and the price gain from the prospect of $W$, and it makes the run-up of the price--dividend ratio in the regime with a bubble, and hence its collapse when the surge ends, smaller (Table~\ref{tab:q}). The fall in output when the surge ends does not depend on $q$: under full participation, technology and output along each history do not depend on prices.

\paragraph{Timing and probability of $W$.} The price gain rises with the probability of $W$, $\pi$, and hardly depends on the speed of resolution, $\rho$ (Table~\ref{tab:probability}). With spillovers that act on the level of technology, the value of $W$ at a given date does not depend on when it began: when $W$ arrives, all technology accumulated since AI arrival raises labor productivity at once, so the gain from $W$ is not lost by waiting for it.

\paragraph{Substitution and the speed of income reversal.} The bubble is present for every $\sigma\neq1$ (Lemma~\ref{lem:reach} in Appendix~\ref{app:variable}); $\sigma$ determines in which regime the labor share rises. With $\sigma>1$, the labor-to-capital income ratio $O_t$ grows along $W$ at the rate $[(\sigma-1)/\sigma](\mu_W-1-\epsilon)\log G$, 0.75 percent a year with $\sigma=2$; with $\sigma<1$, it grows along $C$ at the rate $[(1-\sigma)/\sigma](1+\epsilon-\mu_C)\log G$, 1.0 percent a year with $\sigma=1/2$. At a given speed of reversal, a lower elasticity above one requires faster growth of effective labor along $W$, which raises current valuations: as $\sigma$ falls from 4 to 1.5, with the growth of $O_t$ along $W$ kept at 0.75 percent a year, the price--dividend ratio at arrival rises from 100.8 to 106.3 and the price gain from the prospect of $W$ from 8.8 to 17.7 percent; existing shares lose 22.9 percent of their value if the surge ends 20 years after $W$ begins with $\sigma=4$, and 43.4 percent with $\sigma=1.5$ (Table~\ref{tab:sigma}).

\paragraph{How the surge ends.} Table~\ref{tab:survival} changes how much spillovers weaken when the surge ends, $d$. A larger $d$ lowers growth after the surge and deepens the fall in output when it ends. It lowers the price at arrival by a few percent, because saving pins down the price, whereas the loss of existing shares and the collapse of the price--dividend ratio when the surge ends change much more.

\paragraph{Equilibria with safe capital.} Corollary~\ref{cor:assets} describes every equilibrium with safe capital in which innovation continues. We compute such equilibria for $\gamma=1$ and $\gamma=2$, values at which no equilibrium in which innovation continues exists without safe capital (Theorem~\ref{thm:reach}(ii)). Safe capital returns $\bar R=1.02$, the elasticity of substitution is $\sigma=2$, the probability that the surge ends is $q=0.005$ if $\gamma=1$ and $q=0.003$ if $\gamma=2$, and all other parameters are those listed at the start of this appendix. Aggregate safe capital $K_t\ge0$ adds one state variable, its payoff relative to output, $x_t=\bar RK_{t-1}/Y_t$. Resources satisfy $C_t+K_t=Y_t+\bar RK_{t-1}$, total wealth includes $x_tY_t$, and households consume the fraction $1/(1+u_t)$ of it, so that they save $u_tC_t$. Since $C_t$ differs from $Y_t$ in general, they price payoffs as in \eqref{eq:total-sdf} with $u_tC_t$ in place of $u_tY_t$, and the maps in \eqref{eq:age-map} become $u_t=\tilde\beta(C_t/Y_t)^{-\varphi}\CE_t(\Omega_{t+1})^{\varphi}$ and $\Phi_t=u_t(C_t/Y_t)\E_t^Q[f_{t+1}/Z_{t+1}]$. Safe capital is held only if $\bar R$ times the price of a sure unit of goods equals one. After the surge the economy is deterministic, and we solve for its equilibrium as a function of $x$; since $\bar R$ exceeds $\iota G^{\mu_E}$, market value relative to output there stays bounded, as Corollary~\ref{cor:assets} requires, and the stock carries no bubble. Before AI, safe capital is not held, since $\bar R-1$ is below the riskless rate, 2.4 percent a year, so $x_0=0$. We solve by backward recursion on a grid of $x$ at every date of each regime, starting from its long-run limit, and check every equilibrium condition at every grid point. Along each path, we solve each period's choice of safe capital at the realized state, so that resources balance exactly. A finer grid and a longer horizon change the results reported here by less than one percent. In both equilibria, all potential entrepreneurs innovate at every grid point, date and regime: the value of new technology relative to the wage it requires, $a\Phi_t/[G(1-\kappa_t)]$, is at least 19 if $\gamma=1$ and at least 2.0 if $\gamma=2$. The stock carries a bubble at every date before resolution and in $W$ before the surge ends, as Corollary~\ref{cor:assets} states, and none in $C$. Households hold no safe capital in the first decades of the surge, while the fall in output that its end would bring is small. As that fall grows, they build safe capital up to 10 times output if $\gamma=1$ and 18 times if $\gamma=2$, so that their consumption at the end of the surge would fall by far less than output.

\section{Additional results}\label{app:moved}
This appendix collects results and discussion that the main text summarizes.

\paragraph{Generality of Theorem~\ref{thm:reach}.} The result does not depend on the details of the regimes. In any equilibrium, a positive probability of reaching histories after which innovation continues and the labor share keeps rising makes the current stock price contain a bubble, and a capital share that stays bounded away from zero, with bounded valuations, rules one out (Lemmas~\ref{lem:reach} and~\ref{lem:nobubble} in Appendix~\ref{app:variable}). When the surge may end, the same holds if, in addition, the risk-adjusted probability that the surge ends is summable along the continuation in which it does not end, as when output at the end of the surge falls by more the longer the surge has lasted and risk aversion is below one, or when households can also save in a safe asset; a risk-adjusted probability bounded away from zero rules a bubble out, as when, without a safe asset, risk aversion is at least one, in which case innovation cannot continue in the regime in which the labor share rises (Lemma~\ref{lem:end} and Theorem~\ref{thm:reach}(ii)). Section~\ref{sec:assets} shows that the bubble does not rely on equity being the only saving asset.

\paragraph{Proof of Corollary~\ref{cor:sigma}.} Let the elasticity that governs production from resolution on depend on the state revealed at resolution, $\sigma_s\neq1$, as may the labor spillover, $\mu_s\neq1+\epsilon$, with the end of the surge as in the main text for every $s$, and write $\nu_s=(\sigma_s-1)/\sigma_s$, which has the sign of $\sigma_s-1$. Lemma~\ref{lem:reach} uses only competitive factor pricing from the reached history on, occupational choice and the equity-pricing equation, so it applies to any continuation along which the production function is CES with a fixed elasticity. Suppose that, with positive probability, the economy reaches a state in which innovation continues and $(\sigma_s-1)(\mu_s-1-\epsilon)>0$, that is, $\nu_s(\mu_s-1-\epsilon)>0$, for example $\sigma_s<1$ together with $\mu_s<1+\epsilon$, as in $C$, or $\sigma_s>1$ together with $\mu_s>1+\epsilon$, as in $W$. Then, as in \eqref{eq:growth-bound}, $\nu_sL_{\tau,k}$ grows linearly along the continuation in which the surge does not end; this continuation is the only one if $q=0$ and, under \eqref{eq:drop}, has positive $\widehat Q$ probability if risk aversion is below one or households can save in a safe asset (Lemma~\ref{lem:end}), Lemma~\ref{lem:reach} gives a bubble there, and positive state prices transmit it to every history before resolution. This holds however small the probability of such a state, and whatever the elasticity before resolution. Nor does it depend on how the production functions of different states are normalized relative to one another. With the normalization of the main text, under which capital services and effective labor are equal at arrival, output and income shares generally jump at resolution when $\sigma_s$ differs from the elasticity before resolution; Lemma~\ref{lem:reach} is applied from the reached history on, so the jump does not affect the argument. If production in each state is instead normalized at the inputs reached at resolution, as in the next paragraph, a change in the elasticity alone leaves output and income shares continuous there, and the conclusion is the same.

\paragraph{Existence of equilibrium when the elasticity is uncertain.} Equilibria that satisfy the conditions of Corollary~\ref{cor:sigma} exist. Let the elasticity before resolution be $\sigma_A\neq1$, write $\nu_A=(\sigma_A-1)/\sigma_A$, and let $F_A(x,z)=[\alpha x^{\nu_A}+(1-\alpha)z^{\nu_A}]^{1/\nu_A}$ be production \eqref{eq:production} as a function of capital services $x$ and effective labor $z$. Resolution reveals a state $s$ from a finite set, with probability $\pi_s>0$. State $s$ has elasticity $\sigma_s\neq1$ and labor spillover $\mu_s\ge\mu_A$, $\mu_s\neq1+\epsilon$; the capital spillover stays at $\epsilon$. If resolution occurs at date $\tau$, let $\bar x_\tau=\bar\zeta T_\tau^{1+\epsilon}$ and $\bar z_\tau=\bar\lambda T_\tau^{\mu_s}N$ be the inputs of state $s$ at that date when all potential entrepreneurs innovate, $\bar Y_\tau=F_A(\bar x_\tau,\bar z_\tau)$, and $\bar\kappa_\tau=\alpha(\bar x_\tau/\bar Y_\tau)^{\nu_A}$ the capital share of $F_A$ there. From $\tau$ until the surge ends, production is
\[
 F^\tau_s(x,z)=\bar Y_\tau\left[\bar\kappa_\tau\Bigl(\frac{x}{\bar x_\tau}\Bigr)^{\nu_s}+(1-\bar\kappa_\tau)\Bigl(\frac{z}{\bar z_\tau}\Bigr)^{\nu_s}\right]^{1/\nu_s},
\]
the CES function with elasticity $\sigma_s$ that has the same value and the same marginal products as $F_A$ at $(\bar x_\tau,\bar z_\tau)$. Learning $\sigma_s$ therefore changes neither output nor income shares at the date of resolution; it changes how they respond to the growth of inputs from then on, which is the usual way to compare CES functions with different elasticities. If $\sigma_s=\sigma_A$, then $F^\tau_s=F_A$, so with a single elasticity and the states $W$ and $C$ this is the economy of the main text. The surge ends with probability $q$ a period in every state, and $E$ is as in the main text: \eqref{eq:end} holds for every $s$, and production is \eqref{eq:production}, with any elasticity, because capital services and effective labor are equal in $E$ when all potential entrepreneurs innovate, so that output is $\bar\zeta T_t^{\mu_E}$ and the capital share is $\alpha$.

\begin{lemma}\label{lem:sigma-exist}
In this economy, let $\psi>1$ and $\gamma\in(0,1]$, with $\gamma<1$ if $q>0$, and suppose that the three conditions of Proposition~\ref{prop:unique} hold, with $\max_s\mu_s$ in place of $\mu_W$ in $\Gamma$ and $y_-$ and with $\lambda$ taken over all states. Then an equilibrium in which all potential entrepreneurs innovate at every age and history exists and is unique among such equilibria; if $\delta=0$, it is the only equilibrium. In it, technology grows by the factor $G>1$ a period, and $u_t$ and $\Phi_t$ are bounded away from zero and bounded above in every state $s$ and in $E$, so the conditions of Corollary~\ref{cor:sigma} hold. The three conditions hold for \eqref{eq:age-family} with $\mu_s\in\{\mu_C,\mu_W\}$ in every state, for every $\gamma\in(0,1]$, every $q\in[0,\bar q_\gamma]$ for some $\bar q_\gamma>0$ ($q=0$ if $\gamma=1$), all elasticities $\sigma_A,\sigma_s\ge1/2$ different from one, every $\rho\in(0,1)$ and all probabilities $\pi_s$.
\end{lemma}
\begin{proof}
The argument of Appendix~\ref{app:equilibrium} uses production only through the capital share and the growth of output at each history, and through four properties, which we verify here. The rest of that argument applies as stated, with a state $s$ entered at date $\tau$ in place of $W$ or $C$: the values in a state now depend on the date of entry as well as on the date, and the argument for $A$ uses only that the values at resolution are given and lie in $\mathcal D$.

(a) \emph{Growth of output.} $F_A$, $F^\tau_s$ and production in $E$ are increasing and homogeneous of degree one, so within $A$, within a state and within $E$ output grows by a factor between those of the two inputs: at least $y_-$, whatever the participation, and at most $\Gamma$ under full participation. At resolution, effective labor is at least $\bar z_\tau$, $F^\tau_s(\bar x_\tau,\bar z_\tau)=F_A(\bar x_\tau,\bar z_\tau)$, and neither input is lower than it would have been in $A$, since $\mu_s\ge\mu_A$ and $T_\tau\ge1$; output growth across resolution is therefore also at least $y_-$.

(b) \emph{The unresolved regime.} Let $\bar s$ be a state with the largest labor spillover, and let $\tilde J_t=F_A(\bar\zeta T_t^{1+\epsilon},\bar\lambda T_t^{\mu_{\bar s}}N)/Y^A_t\ge1$ be the factor by which output would rise if $\bar s$ arrived at $t$. Output in a state entered at $\tau$ starts from $F_A(\bar x_\tau,\bar z_\tau)$, which is at most the value of $F_A$ at the inputs of $\bar s$ at $\tau$, and this value grows by at most $\Gamma$ a period under full participation. With (a), output $k$ periods after a date-$t$ history in $A$ is at most $(1+N'/N)\Gamma^k\tilde J_tY^A_t$ along every continuation, so $u_t\le\bar u\tilde J_t^{\varphi}$ in $A$. The successor $\bar s$, whose output is $\tilde J_{t+1}$ times that of the successor $A$, takes the place of $W$ in the bound that keeps the weight on staying in $A$ away from one, $Q_A\le1-\rho\pi_{\bar s}K_A^{-(1-\gamma)}$. If $\mu_s=\mu_A$ in every state, $\tilde J_t=1$ and $u_t$ is bounded in $A$.

(c) \emph{The end of the surge.} A CES function whose weights sum to one is at least the smaller of its inputs, so $\bar Y_\tau\ge\bar\zeta T_\tau^{\min\{1+\epsilon,\mu_s\}}$, and from $\tau$ on each input of $F^\tau_s$ grows at least by the factor $(T_t/T_\tau)^{\min\{1+\epsilon,\mu_s\}}$. Under full participation, therefore, $Y^s_t\ge\bar\zeta T_t^{\min\{1+\epsilon,\mu_s\}}=T_t^{d_s}Y^E_t$: \eqref{eq:drop} holds, and the end of the surge only lowers output.

(d) \emph{Income shares.} By the first-order conditions of $F^\tau_s$, under full participation $O_t=O_\tau(T_t/T_\tau)^{\nu_s(\mu_s-1-\epsilon)}$ in a state entered at $\tau$, where $O_\tau$ is the ratio that $F_A$ gives at $(\bar x_\tau,\bar z_\tau)$. The capital share therefore converges geometrically, to zero if $\nu_s(\mu_s-1-\epsilon)>0$ and to one otherwise, and the rate $\lambda$ at which the a priori lower bound on $\theta_t$ can fall is finite and depends only on parameters.

For \eqref{eq:age-family} with $\mu_s\in\{\mu_C,\mu_W\}$, all growth rates lie in $[c-2\Delta,c+\Delta]$, as in Lemma~\ref{lem:age-global}, so $\Gamma$, $y_-$, $c_{\tilde\omega}$, $r_0$, $u_0\theta_0$, $\theta_-$, $\bar u$, $\Lambda$ and $K_\gamma$ are the same as there and do not depend on the elasticities. The elasticities enter only through $\lambda$: within $A$ and within a state the capital share falls at most at the rate $\max\{|\nu_A|,|\nu_s|\}\Delta$, the factor by which resolution changes it moves at most at the rate $|\nu_A|\cdot2\Delta$, and $\bar u_t$ grows at most at the rate $\Delta$, so $\lambda\le4\Delta$ when $\sigma_A,\sigma_s\ge1/2$. The conditions therefore hold at $q=0$ with the same strict inequalities, and for $q\in[0,\bar q_\gamma]$ by the paragraph \emph{The end of the surge} of Appendix~\ref{app:equilibrium}.
\end{proof}

In these examples the equilibrium is unique, and, by Corollary~\ref{cor:sigma}, the stock carries a bubble at every history before resolution whenever a state with $(\sigma_s-1)(\mu_s-1-\epsilon)>0$ has positive probability: for instance, when $\mu_s=\mu_C$ in every state, so that the path of technology is known, and $\sigma_s<1$ with positive probability, however small, or when $\mu_s=\mu_W$ in every state and $\sigma_s>1$ with positive probability.

Section~\ref{sec:discussion} summarizes the following result.

\begin{proposition}[Unemployment]\label{prop:unemp}
Suppose that in every state $s$ after resolution only the fraction $n_t=T_t^{-\chi_s}$ of labor is employed, with $0\le\chi_s\le\mu_s-\mu_A$, $\mu_s-\chi_s\neq1+\epsilon$ and, if $q>0$, $\chi_s<\mu_s-\mu_E$, where $\mu_E$ is the labor spillover in the regime $E$ that follows $s$; labor is fully employed in $A$ and $E$. Suppose also that at each date which households are employed is random, with the same probability $n_t$ for every household whatever its age and history, that households choose their occupation before employment is drawn, and that households can insure against their own unemployment, as they insure against mortality with annuities. Then the equilibria in which $T_t\ge1$ are those of the economy without unemployment in which the labor spillover in state $s$ is $\mu_s-\chi_s$, with $w_tn_t$ in place of its wage, whatever fraction of wages public unemployment insurance replaces, if any. Under the conditions of Corollary~\ref{cor:sigma}, the stock carries a bubble at every history before resolution if $(\sigma_s-1)(\mu_s-\chi_s-1-\epsilon)>0$ with positive probability.
\end{proposition}

\paragraph{Unemployment: proof of Proposition~\ref{prop:unemp}.} The economy is that of Corollary~\ref{cor:sigma} or of Lemma~\ref{lem:sigma-exist}; the fraction $n_t$ refers to labor in efficiency units, and no more can be employed whatever the wage. We consider equilibria in which $T_t\ge1$, so that $n_t\le1$; these include the equilibrium in which all potential entrepreneurs innovate and, if $\delta=0$, every equilibrium. Production is as in that economy, with employed effective labor $\lambda_tn_tM_t$ in place of effective labor $\lambda_tM_t$; in the economy of Lemma~\ref{lem:sigma-exist}, $F^\tau_s$ is normalized at the inputs of state $s$ with employed effective labor, $\bar z_\tau=\bar\lambda T_\tau^{\mu_s-\chi_s}N$, and $w_t$ is the marginal product of employed labor, so that labor income is $w_tn_tM_t$ and $w_tn_tM_t+D_tT_t=Y_t$. Households trade claims contingent on their own employment at actuarially fair prices. Public unemployment insurance may pay the unemployed any fraction of the wage, financed by contributions from wages with a balanced budget. Since employment risk is idiosyncratic, households insure it fully, so a household of age $j$ that supplies labor earns, on average over employment and unemployment, $\xi^jw_tn_t$, whatever the replacement rate: transfers within labor income change neither this average nor aggregate labor income $w_tn_tM_t$. A potential entrepreneur who chooses employment is treated in the same way. Whether a household is employed therefore does not affect its total wealth: the unemployed trade in all asset markets like every other household, consume the same fraction of total wealth and hold the same portfolio.

Since $\lambda_tn_t=\bar\lambda T_t^{\mu_s-\chi_s}$, employed effective labor is $\bar\lambda T_t^{\mu_s-\chi_s}M_t$, and $w_tn_t$ is the marginal product of $M_t$ in the economy without unemployment in which the labor spillover in state $s$ is $\mu_s-\chi_s$. Households' budget constraints, the occupational choice of potential entrepreneurs, who compare $\xi^jw_tn_t$ with $\xi^jaT_tP_t$, firms' first-order conditions and market clearing are those of that economy, with $w_tn_t$ in place of its wage. The two economies therefore have the same equilibria, with the same technology, output, income shares, consumption, stock prices and SDF. Because $\mu_s-\chi_s\ge\mu_A$, $\mu_s-\chi_s\neq1+\epsilon$ and, if $q>0$, $\mu_E<\min\{1+\epsilon,\mu_s-\chi_s\}$, so that \eqref{eq:end} holds with $\mu_s-\chi_s$ in place of $\mu_s$ and output still falls when the surge ends, the economy without unemployment satisfies the assumptions of Corollary~\ref{cor:sigma} and of Lemma~\ref{lem:sigma-exist}: the corollary gives the bubble, and the lemma, under its conditions with $\mu_s-\chi_s$ in place of $\mu_s$, gives existence. The labor share keeps rising in state $s$ exactly when $(\sigma_s-1)(\mu_s-\chi_s-1-\epsilon)>0$: if $\sigma_s>1$, when employed effective labor outgrows capital services.

\begingroup\singlespacing\setlength{\bibsep}{3pt}
\endgroup
\end{document}